\documentclass[%
 reprint,
superscriptaddress,
 amsmath,amssymb,
 aps,
 pre,
]{revtex4-2}
\usepackage{graphicx}
\usepackage{wrapfig}
\usepackage{enumitem}
\usepackage{amsmath,stackengine}
\usepackage{amssymb}
\usepackage{marginnote}
\usepackage{comment}
\usepackage[dvipsnames]{xcolor}
\usepackage[colorlinks, allcolors=NavyBlue]{hyperref}
\usepackage{url}
\usepackage{esint}
\usepackage{multirow}
\usepackage{tikz}
\usetikzlibrary{arrows.meta}

\usepackage{listings}
\usepackage{xcolor}
\usepackage{pgfplots}
\pgfplotsset{compat=1.9, , every axis/.append style={font=\footnotesize}}
\usepgfplotslibrary{external}
\usepackage{xspace}
\usepackage{tensor}
\usepackage{physics}
\usepackage{units}

\definecolor{codegray}{rgb}{0.5,0.5,0.5}
\definecolor{codered}{rgb}{0.75,0,0}
\definecolor{backcolour}{rgb}{0.95,0.95,0.92}
\lstdefinestyle{mystyle}{
    backgroundcolor=\color{backcolour},
    keywordstyle=\color{blue},
    numberstyle=\tiny\color{codegray},
    stringstyle=\color{codered},
    basicstyle=\ttfamily\footnotesize,
    breakatwhitespace=false,         
    captionpos=b,                    
    keepspaces=true,                 
    numbers=left,                    
    numbersep=5pt,                  
    showspaces=false,                
    showstringspaces=false,
    showtabs=false,                  
    tabsize=2
}
\newcommand{\mb}{\mathbf}

\newcommand{\R}{\mathbb{R}}

\newcommand{\Z}{\mathbb{Z}}

\newcommand{\eps}{\varepsilon}

\newcommand{\rmn}[1]{\mathrm{#1}}
\newcommand{\calG}{\mathcal{G}}

\DeclareMathOperator*{\argmin}{argmin}

\begin{document}

\title{Frustrated neurons: Biophysical realization of incompatible timing}

\author{Bennett Lamb}
\affiliation{Thomas Jefferson National Accelerator Facility, Newport News, Virginia 23606, USA}
\author{Brandon B. Le}
\email{sxh3qf@virginia.edu}
\affiliation{Department of Physics, University of Virginia, Charlottesville, Virginia 22904-4714, USA}

\date{\today}

\begin{abstract}
In this second paper in the frustrated neuron series, we investigate how neuronal dynamics and synaptic interactions generate timing preferences resulting in geometrical frustration. For FitzHugh--Nagumo neurons, phase reduction leads to effective interactions and pair potentials that produce multistable timing preferences from synaptic reversal potentials and delays. We use direct pair simulations to calibrate finite-coupling shifts in the preferred phase lags from the first-order effective interaction perturbation theory, providing a reference for triangular motifs. The dynamics on the triangle include frustrated phase locking, clustered states, and circulation of phase lags that repeatedly redistributes frustration among bonds. Decomposing the effective interaction into odd and even components shows that although the even component cancels from pair flow, it changes cluster stability and drives non-gradient dynamics. We extend this framework to reset-based Izhikevich neurons by matching the phase response across spike resets. Finally, for Rulkov neurons, the infinitesimal phase response vanishes, necessitating a direct measurement of preferred lags, while frequency matching constrains the allowed phase-locked configurations on a kagome lattice. These results connect biophysical mechanisms governing neuronal timing to geometrical frustration, demonstrating the utility and limits of an effective energy landscape description of collective dynamics.
\end{abstract}

\maketitle

\tableofcontents

\section{Introduction}

A common rule of thumb says that excitation synchronizes and inhibition alternates. Indeed, reciprocal inhibition is often associated with alternating activity in motor circuits~\cite{marder1996principles, wang1992alternating, skinner1994mechanisms}, but it can also support synchronous rhythms~\cite{van1994inhibition, whittington1995synchronized, wang1996gamma}. In fact, in dynamic-clamp experiments on pairs of lobster stomatogastric neurons, fast artificial inhibitory synapses produced alternating bursts, yet slowing the same synapses brought the bursts nearly into phase~\cite{elson2002inhibitory}. Even when two cells alternate, the mechanism can differ, with the active cell releasing its partner from inhibition in some circuits and the inhibited cell recovering and escaping in others~\cite{sharp1996mechanisms, morozova2022reciprocally}. The preferred timing of a pair of neurons therefore depends on the details of the coupling and on the cells themselves, not just on the sign of the synapse.

Whether such preferences can be satisfied all at once is a geometric problem. The simplest case where this fails is a triangle, where three neurons cannot all fire half a cycle apart. In the prequel to this work, hereafter referred to as Paper~I~\cite{paper1}, we studied this geometrical frustration in an idealized setting, where identical oscillators interacted through a repulsive sinusoidal coupling. In a reference frame rotating at their common frequency, the phase dynamics followed gradient descent in the energy landscape of an antiferromagnetic XY model. An isolated pair preferred to fire in antiphase, but on a triangle, the lowest energy compromise was a separation of one third of a cycle for each pair, with two possible chiralities. On the kagome lattice, a canonical system in frustrated magnetism, each neuron belongs to two triangles and must have a phase that suits both. Because the compromise on each triangle places its three neurons at equally spaced phases, the ground states were three-colorings, as in the planar kagome antiferromagnet~\cite{huse1992classical, chalker1992hidden, le2026phase, le2026energy}. However, relaxation from random phases typically ended in metastable states, not exact ground states. Frustrated phase configurations have also been observed experimentally, e.g., in ~\cite{yoshimoto1993coupling} and on a kagome array of lasers~\cite{nixon2013observing}. More generally, repulsive couplings often yield structured states with little global synchrony~\cite{tsimring2005repulsive, levnajic2011emergent}, where the selected state depends on network topology and delay~\cite{levnajic2012evolutionary, goldstein2015synchronization, thakur2017collective}. In Paper~I, however, the repulsive coupling imposed antiphase as the preferred lag, with no delay or synaptic dynamics. Here, we examine how much of the landscape picture survives when that lag must instead be derived from the neurons and their synapses.

Phase reduction is a canonical way to go from cells and synapses to a preferred lag. For weakly coupled, periodically firing neurons, phase reduction relates the interaction between cells to the response of each cell in isolation~\cite{hoppensteadt1997weakly, brown2004phase, park2017utility, ermentrout2019recent}. Specifically, a brief current pulse can advance or delay later spikes depending on when it arrives in the firing cycle, summarized by the phase response curve~\cite{smeal2010phase}. Averaging it over one cycle against the current delivered by a second neuron gives the effective interaction at each phase difference between the two cells~\cite{ermentrout1991multiple, izhikevich1999weakly}. A pair then locks at the lags where the resulting flow of that difference has a stable zero~\cite{ermentrout2010mathematical}. For a chemical synapse, receptor kinetics determine the conductance waveform~\cite{destexhe1994efficient, koch1998methods}, while the postsynaptic voltage relative to the reversal potential determines the driving force~\cite{gerstner2014neuronal}. The overlap of the resulting current with the phase response can favor or destabilize synchrony, even for synapses of the same sign~\cite{van1994inhibition, hansel1995synchrony, ermentrout1991multiple, dodla2017effect}, and a transmission delay shifts this overlap by changing when the current arrives~\cite{ermentrout2009delays, panchuk2013synchronization}. Electrical and inhibitory chemical synapses can also connect pairs of neurons~\cite{galarreta1999network, gibson, connors2004electrical}, and in models of such circuits, both intrinsic membrane currents and the relative strengths of the two connections influence synchrony~\cite{pfeuty2003electrical, lewis}. A theory of frustration for neurons therefore needs the lag, or set of lags, at which every coupled pair locks.

The lag at which a pair locks can be tested independently of the network. Phase responses have been estimated from recordings of repetitively firing neurons~\cite{galan2005}, and measurements made before coupling have predicted locking in hybrid circuits containing biological and model neurons~\cite{oprisan2004phase, netoff2005synchronization}. However, these predictions aren't exact, because an infinitesimal perturbation differs from a real synaptic input in several ways, e.g., responses to several inputs need not add linearly~\cite{ermentrout1991multiple, netoff2005synchronization, achuthan2009phase}, and a pulse can affect the interval following the next spike or burst as well as the interval in which it arrives~\cite{oprisan2004phase, canavier2009phase}. At finite coupling, motion away from the unperturbed firing cycle can also change the stability of a locked state~\cite{park2017utility, ermentrout2019recent, wilson2019}. A pair's lags should therefore be measured at the same coupling strength as the network's, otherwise a shift in the pair induced by coupling could be mistaken for a compromise imposed by the geometry.

A network's rhythm cannot stand in for this pair measurement, as neither determines the other. Indeed, in models of the crustacean pyloric circuit, very different combinations of cellular and synaptic conductances can produce nearly indistinguishable three-cell rhythms~\cite{prinz2004similar}, and conversely, a single model circuit with three reciprocally inhibitory cells can have rhythms in which two cells burst together as well as traveling waves in which all three burst in succession~\cite{wojcik2014key, collens2020dynamics}. Which rhythm appears also depends on how the circuit is driven, e.g., in three-cell silicon circuits, stimulation at different phases can select among as many as six firing sequences~\cite{zhao2015}, and both synaptic delay and external drive influence which rhythms are stable~\cite{chauhan2018dual}. Delay in particular also shifts the lags a pair prefers, and in models, it can produce phase slips or small persistent oscillations in the lags~\cite{thakur2017collective, qie2025synaptic}. Importantly, a rhythm doesn't reveal frustration by itself. In any phase-locked state, each bond has a fixed lag, and whether the state is frustrated depends on how those lags compare with the ones the pairs preferred in isolation. The preferences themselves are compatible if a preferred lag can be chosen on every edge such that the signed lags around each closed loop sum to zero modulo a full cycle~\cite{paper1}. Whether the cells can hold those lags at a common frequency, and whether the resulting state is stable, are further dynamical questions~\cite{canavier1999control, dror1999mathematical, ha2013formation, jadbabaie2004stability, manik2017cycle}.

The difference between pair and network timing is also apparent in cortical circuits. Two populations coupled through a relay can synchronize despite conduction delays~\cite{vicente2008dynamical, gollo2014mechanisms}. By contrast, in a closed triangle of cortical masses, competing antiphase tendencies can support several patterns of synchrony~\cite{gollo2014frustrated}. Meanwhile, in neural cultures exposed to slow periodic ATP stimulation, increasing connectivity can reduce the synchrony of the calcium response~\cite{li2025collective}. Reduced synchrony alone doesn't reveal whether any connection fails to attain its preferred phase lag, nor do the preferred lags alone determine how the network distributes any mismatch. In a pair of identical, reciprocally coupled neurons, interaction terms that shift both firing frequencies equally don't affect their relative phase, but in a larger network, inputs arriving at different phases can produce unequal frequency shifts, altering the relative timing~\cite{ashwin2016identical, chartrand2019synchronization}. A pair potential can therefore describe local timing preferences without determining how the network accommodates their incompatibility.

In this second paper in the frustrated neuron series, we build on Paper I by asking how neuronal and synaptic dynamics generate local timing preferences, when those preferences are incompatible, and how much of the collective dynamics can be understood from the pair potential. We consider three models of the firing cycle: the first follows voltage and recovery continuously~\cite{fitzhugh1961impulses, nagumo1962active}, the second resets the voltage at a spike~\cite{izhikevich2003simple} (so that the phase response must be matched across the reset~\cite{shirasaka2017, ermentrout2019recent}), and the third advances the neuronal state in discrete time steps~\cite{rulkov2002modeling}. Despite their simplicity, coupled neuronal maps support synchronized spiking and bursting~\cite{rulkov2001regularization, devries2001, rulkov2002modeling}, delay-dependent coordination~\cite{wang2009delays, franovic2011effects, sausedo2014synchronization, sausedo2017synchronization}, and coexisting in-phase and antiphase rhythms~\cite{bashkirtseva2023multistability}. Electrical coupling can also generate chaos and hyperchaos in rings and higher-dimensional lattices of neurons that spike regularly in isolation~\cite{le2025chaotic, le2026hyperchaos}, and fractal basin boundaries can make the final state highly sensitive to initial conditions~\cite{le2025asymmetric, le2025ubiquity, lamb2025final}. These complex behaviors motivate testing when a framework based on preferred firing lags is useful and when the collective dynamics require more than a phase variable.

The remainder of this paper is organized as follows. Section~\ref{sec:effective_interaction} develops the effective-interaction theory, then Sec.~\ref{sec:biophys_real} applies it to pairs of neurons, triangular motifs, and a kagome lattice. Section~\ref{sec:comparisons} compares the three realizations, and Sec.~\ref{sec:conclusions} concludes.

\section{Effective-interaction theory for biophysical timing frustration}
\label{sec:effective_interaction}

The minimal phase theory of Paper~I~\cite{paper1} identified the target structure needed for geometrical timing frustration: each edge must induce a preferred phase relation, and the geometry of the network must make those preferred relations mutually incompatible. The purpose of this section is to translate this criterion into a working analytical and numerical procedure for biophysical neuron models. Given a detailed biophysical description, we show how the dynamics induce an effective phase interaction $H_{ij}$, and then we construct the pair phase-difference flow $G_{ij}$ and identify the stable preferred lags $\psi^*_{ij}$. These lags are then used as the local timing constraints imposed on triangular motifs and extended networks. The discussion below is written first for smooth continuous-time oscillators, which will be the main analytical framework for the FitzHugh--Nagumo model in Sec.~\ref{sec:fhn}. Reset-based and map-based models required modified versions of the procedure, which will be discussed later in Secs.~\ref{sec:izh} and \ref{sec:rulkov}.

Paper~I introduced the broader biophysical ingredients that can enter a frustrated-timing realization, including voltage variables, intrinsic recovery and ionic gating variables, synaptic activation, electrical coupling, delays, and noise. Here, we adopt a compact notation suited to the phase-reduction calculation, separating the intrinsic state of each oscillator from edge variables associated with synaptic coupling. Let the intrinsic state of unit $i$ be
\begin{equation}
    \mb{X}_i = (V_i,\mb{w}_i),
\end{equation}
where $V_i$ is a voltage-like variable and $\mb{w}_i$ collects recovery, adaptation, or intrinsic gating variables. The uncoupled dynamics are
\begin{equation}
    \dot{\mb{X}}_i = \mb{F}_i(\mb{X}_i).
\end{equation}
We assume that the uncoupled unit has a stable limit cycle:
\begin{equation}
    \mb{X}_i^0(t) = \mb{X}_i^0(t+T_i),\quad \omega_i = \frac{2\pi}{T_i}.
\end{equation}
Equivalently, using the phase $\vartheta = \omega_i t$ as the coordinate along the orbit,
\begin{equation}
    \mb{X}_i^0(\vartheta + 2\pi) = \mb{X}_i^0(\vartheta),\quad\dot{\vartheta} = \omega_i.
\end{equation}

Let $\Theta_i$ be the asymptotic phase map of the uncoupled oscillator. Then, along the limit cycle,
\begin{equation}
    \theta_i = \Theta_i(\mb{X}_i),\quad \dot{\theta}_i = \omega_i.
\end{equation}
The infinitesimal phase response curve (PRC) is
\begin{equation}
    \mb{Z}_i(\vartheta) = \nabla_{\mb{X}_i}\Theta_i\Big|_{\mb{X}_i = \mb{X}_i^0(\vartheta)},
    \label{eq:Z_def}
\end{equation}
which gives the first-order phase shift produced by a small perturbation to the state of oscillator $i$ at phase $\vartheta$. Instead of constructing the full asymptotic phase function $\Theta_i$, which would require determining how off-cycle states return to the limit cycle, we compute only its gradient on the limit cycle via the adjoint equation~\cite{brown2004phase, ermentrout2010mathematical}. Differentiating the identity
\begin{equation}
    \nabla_{\mb{X}_i}\Theta_i\cdot\mb{F}_i(\mb{X}_i) = \omega_i
\end{equation}
along the periodic orbit gives
\begin{equation}\label{eq:periodic Z}
    \omega_i\dv{\mb{Z}_i}{\vartheta} = -\qty[D\mb{F}_i(\mb{X}_i^0(\vartheta))]^\intercal\mb{Z}_i(\vartheta),
\end{equation}
with periodic boundary conditions
\begin{equation}
    \mb{Z}_i(\vartheta + 2\pi) = \mb{Z}_i(\vartheta).
\end{equation}
The normalization is
\begin{equation}
    \mb{Z}_i(\vartheta)\cdot\dv{\mb{X}_i^0}{\vartheta} = 1,
    \label{eq:Z_norm}
\end{equation}
or equivalently,
\begin{equation}\label{eq:Z normalization}
    \mb{Z}_i(\vartheta)\cdot\mb{F}_i(\mb{X}_i^0(\vartheta)) = \omega_i.
\end{equation}
In practice, $\mb{Z}_i$ is obtained by first computing the stable limit cycle $\mb{X}_i^0(\vartheta)$ then solving the adjoint equation along this periodic orbit. Numerically, this can be done either by integrating the adjoint equation backward in time over many periods with repeated normalization, or by solving it directly as a periodic boundary-value problem.

We now introduce weak coupling on a graph $G=(V,\mathcal{E})$ with adjacency matrix $A_{ij}$. The coupled dynamics are written as
\begin{equation}
    \dot{\mb{X}}_i = \mb{F}_i(\mb{X}_i) + \eps\sum_jA_{ij}\mb{P}_{ij}[\mb{X}_i(t),\mb{X}_j(t-\tau_{ij});\mb{p}_{ij}],
    \label{eq:general_biophysical_network}
\end{equation}
where $\eps$ is the weak-coupling scale, $\mb{P}_{ij}$ is the perturbation to unit $i$ caused by unit $j$, $\tau_{ij}$ is a conduction or synaptic delay, and $\mb{p}_{ij}$ collects edge parameters such as conductances, reversal potentials, synaptic time constants, thresholds, and delay times (see Paper~I~\cite{paper1}). The weak-coupling assumption means that the leading effect of the interaction is to shift the oscillator phase, while amplitude deviations from the limit cycle relax rapidly.

Synaptic variables are most naturally treated as edge variables rather than intrinsic variables of the isolated oscillator. For example, a synaptic gate $s_{ij}$ associated with the connection $j\to i$ could obey
\begin{equation}
    \dot{s}_{ij} = Q_{ij}[s_{ij},\mb{X}_j(t-\tau_{ij});\mb{p}_{ij}].
\end{equation}
A first-order activation-decay gate has the form
\begin{equation}
    \dot{s}_{ij} = \alpha_{ij}S_{ij}(V_j(t-\tau_{ij}))(1-s_{ij}) - \beta_{ij}s_{ij}.
    \label{eq:general_first_order_gate}
\end{equation}
The corresponding conductance-based chemical perturbation is schematically
\begin{equation}
    \mb{P}_{ij}^{\rm chem} = \mqty(g_{ij}^{\rm chem} s_{ij}(E_{ij}^{\rm syn} - V_i) \\ \mb{0}),
    \label{eq:Pchem}
\end{equation}
while electrical coupling usually enters through a voltage difference
\begin{equation}
    \mb{P}_{ij}^{\rm gap} = \mqty(g_{ij}^{\rm gap}\qty[V_j(t-\tau_{ij}) - V_i(t)] \\ \mb{0}).
\end{equation}

When the coupling contains a synaptic gate, the presynaptic signal entering $\mb{P}_{ij}$ is represented in the averaged theory by the periodic waveform generated by the presynaptic limit cycle. For a periodic presynaptic orbit, the gate has a periodic solution $s_{ij}^0(\vartheta)$ satisfying
\begin{equation}
    \omega_j\dv{s_{ij}^0}{\vartheta} = Q_{ij}\qty[s_{ij}^0(\vartheta),\mb{X}_j^0(\vartheta);\mb{p}_{ij}],\quad s_{ij}^0(\vartheta + 2\pi) = s_{ij}^0(\vartheta).
\end{equation}
For the first-order gate, this becomes
\begin{equation}
    \omega_j\dv{s_{ij}^0}{\vartheta} = \alpha_{ij}S_{ij}\qty(V_j^0(\vartheta))\qty(1-s_{ij}^0(\vartheta)) - \beta_{ij}s_{ij}^0(\vartheta).
\end{equation}
The delay shifts the phase at which the presynaptic signal is sampled~\cite{ermentrout2009delays}:
\begin{equation}
    s_{ij}(t)\approx s_{ij}^0\qty(\theta_j(t) - \omega_j\tau_{ij}).
\end{equation}
The formal reduction can therefore retain $\tau_{ij}$ even when the corresponding voltage-level model containing $V_j(t-\tau_{ij})$ requires a delay differential equation. This waveform step is important because the effective interaction is determined by the overlap between the presynaptic signal and the postsynaptic phase response over one cycle. The synaptic waveform specifies when input arrives during the postsynaptic rhythm, while $\mb{Z}_i(\vartheta)$ determines whether input at that phase advances or delays the oscillator. For the chemical perturbation above, the gate variable $s_{ij}$ entering $\mb{P}_{ij}^{\rm chem}$ is therefore replaced in the averaged interaction by the shifted periodic waveform $s_{ij}^0(\theta_j-\omega_j\tau_{ij})$.

Applying the phase map to Eq.~\eqref{eq:general_biophysical_network} gives
\begin{multline}
    \dot{\theta}_i = \omega_i + \eps\sum_jA_{ij}\mb{Z}_i(\theta_i) \\ \cdot\mb{P}_{ij}[\mb{X}_i^0(\theta_i),\mb{X}_j^0(\theta_j - \omega_j\tau_{ij});\mb{p}_{ij}] + \mathcal{O}(\eps^2).
\end{multline}
to first order. Averaging over one cycle of oscillator $i$ gives
\begin{equation}
    \dot{\theta}_i = \omega_i + \sum_jA_{ij}H_{ij}(\theta_j - \theta_i) + \mathcal{O}(\eps^2),
    \label{eq:phase_reduced_network}
\end{equation}
where the effective interaction is the cycle average
\begin{multline}
    H_{ij}(\varphi) = \frac{\eps}{2\pi}\int_0^{2\pi}\mb{Z}_i(\vartheta)\cdot\mb{P}_{ij}\big[\mb{X}_i^0(\vartheta), \\ \mb{X}_j^0(\vartheta+\varphi-\omega_j\tau_{ij});\mb{p}_{ij}\big]\dd{\vartheta}.
    \label{eq:effective_phase_interaction}
\end{multline}
Numerically, the effective interaction can be evaluated by sampling the limit cycle and phase response curve on a uniform phase grid
\begin{equation}
    \vartheta_m = \frac{2\pi m}{M},\quad m = 0,\hdots,M-1.
\end{equation}
For each trial phase difference $\varphi$, the presynaptic orbit or synaptic waveform is shifted by $\varphi - \omega_j\tau_{ij}$, interpolated on the same periodic grid, and the cycle average is approximated by a discrete sum
\begin{multline}
    H_{ij}(\varphi) = \frac{\eps}{M}\sum_{m=0}^{M-1}\mb{Z}_i(\vartheta_m)\cdot\mb{P}_{ij}\big[\mb{X}_i^0(\vartheta_m),\\ \mb{X}_j^0(\vartheta_m + \varphi - \omega_j\tau_{ij});\mb{p}_{ij}\big].
\end{multline}
Repeating this calculation for $\varphi\in[0,2\pi)$ gives the effective interaction curve to predict pairwise phase locking. In Sec.~\ref{sec:fhn}, this procedure is carried out explicitly for delayed chemical synapses.

The effective interaction becomes a local timing constraint once the two-neuron phase-difference dynamics are analyzed. For an oriented pair, we define the relative phase
\begin{equation}
    \psi_{ij} = \theta_i - \theta_j.
\end{equation}
Since the argument of $H_{ij}$ is $\theta_j - \theta_i$, the interaction from $j$ to $i$ is evaluated at $-\psi_{ij}$. Using Eq.~\eqref{eq:phase_reduced_network}, the pair dynamics reduce to
\begin{equation}
    \dot{\psi}_{ij} = G_{ij}(\psi_{ij}),
    \label{eq:pair_dynamics}
\end{equation}
with
\begin{equation}
    G_{ij}(\psi) = \Delta\omega_{ij} + H_{ij}(-\psi) - H_{ji}(\psi),\quad\Delta\omega_{ij} = \omega_i-\omega_j.
\end{equation}
A stable preferred phase lag is therefore a stable zero of this one-dimensional flow:
\begin{equation}
    G_{ij}(\psi_{ij}^*) = 0,\quad G_{ij}'(\psi_{ij}^*)<0.
\end{equation}
In general, $G_{ij}$ has more than one stable zero, in which case the pair interaction defines multiple locally preferred lags separated by unstable basin boundaries. We denote the corresponding set of locally preferred lags by
\begin{equation}
    \mathcal{S}_{ij} = \qty{\psi^*\in(-\pi,\pi]:\: G_{ij}(\psi^*)=0,\,G_{ij}'(\psi^*)<0}.
\end{equation}
Equivalently, for the pair problem, we can define an effective potential
\begin{equation}
    U_{ij}(\psi) = -\int^\psi G_{ij}(\psi')\dd{\psi'},
\end{equation}
up to an arbitrary additive constant. Then, Eq.~\eqref{eq:pair_dynamics} becomes $\dot{\psi}_{ij}=-U_{ij}'(\psi_{ij})$, so stable preferred lags are local minima of $U_{ij}$ and unstable zeros of $G_{ij}$ are local maxima separating their basins of attraction. This provides a useful pair-level visualization of the timing landscape without assuming that the full network dynamics are globally gradient. The predicted phase lags can then be checked against direct simulations of the corresponding coupled pair to test whether the weak-coupling prediction remains accurate at the coupling strengths used in the motif and network simulations.

The general formulation developed above allows for directed coupling, unequal intrinsic frequencies, and edge-dependent delay. However, the central goal of the present work is to isolate geometrical incompatibility within explicit biophysical models, rather than to study disorder in the timing rules. We therefore specialize, unless stated otherwise, to the homogeneous reciprocal limit, leaving disorder in intrinsic frequencies, coupling strengths, delays, and preferred lags for a subsequent paper~\cite{paper3}. In this limit,
\begin{equation}
    \mb{F}_i = \mb{F},\quad \omega_i = \omega,\quad H_{ij} = H_{ji} = H.
\end{equation}
In this case,
\begin{equation}
    G(\psi) = H(-\psi) - H(\psi),
\end{equation}
and if $H(\varphi)\simeq-K\sin\varphi$ with $K>0$, this reduces to the repulsive phase interaction of Paper~I and selects antiphase locking $\psi^* = \pi$. More generally, the biophysical interaction may select different stable lags, and these values of $\psi^*$ are the local timing rules to be tested on motifs.

When the biophysical interactions select stable lags beyond $0$ and $\pi$, the fact that the above theory is only to first order becomes important. Defining the coupling-independent coefficient
\begin{equation}
    G^{(1)}(\psi) \equiv \frac{G(\psi)}{\varepsilon} = \frac{H(-\psi)-H(\psi)}{\varepsilon},
\end{equation}
the finite-coupling phase-difference flow can then be expanded in powers of the coupling strength~\cite{gengel2021high}:
\begin{equation}\label{eq:psi dot expansion in G}
    \dot\psi = \varepsilon G^{(1)}(\psi) + \varepsilon^2G^{(2)}(\psi)+\mathcal{O}(\varepsilon^3).
\end{equation}
If $\psi_0^*$ satisfies $G^{(1)}(\psi_0^*)=0$ and $G^{(1)\prime}(\psi_0^*)<0$, then the corresponding finite-coupling root can be expanded as
\begin{equation}
    \psi^*(\varepsilon) = \psi_0^* + \varepsilon\psi_1^* + \mathcal{O}(\varepsilon^2).
\end{equation}
Substituting the $\psi^*$ expansion into Eq.~\eqref{eq:psi dot expansion in G}, we find that the first order correction to the preferred lag is
\begin{equation}
    \psi_1^* = -\frac{G^{(2)}(\psi_0^*)}{G^{(1)\prime}(\psi_0^*)}.
\end{equation}
This form of $\psi_1^*$ has a direct interpretation. The quantity $-G^{(1)\prime}(\psi_0^*)$ measures the first-order restoring strength (per unit coupling strength), so a steeper first-order attractor has a smaller correction for a given $G^{(2)}(\psi_0^*)$. The quantity $G^{(2)}(\psi_0^*)$ is the residual second-order drift at the first-order fixed point. Its magnitude controls the size of the correction, while its sign determines the direction.

The reason this finite coupling does not arise in Paper~I is because those oscillators were strictly antiphase-selecting. To first order, $G(\psi)$ is proportional to the odd part of $H(\psi)$, so of course $G(\psi)$ itself is odd. Moreover, each $G^{(n)}(\psi)$ is odd because the full system $\dot{\mb{X}}_1 = \mb{F}(\mb{X}_1)+\varepsilon\mb{P}(\mb{X}_1,\mb{X}_2)$ is symmetric under $\mb{X}_1\leftrightarrow\mb{X}_2$, and is therefore invariant under global $\Z_2$ symmetries $\psi\leftrightarrow-\psi$ and $\dot\psi\leftrightarrow -\dot\psi$. Making the substitution $\psi\to -\psi$ and $\dot\psi\to-\dot\psi$ in Eq.~\eqref{eq:psi dot expansion in G}, we see that $G^{(n)}$ is odd for all $n$. An odd and $2\pi$ period function must preserve the points at which $\psi\equiv-\psi\pmod{2\pi}$, which are the points $0$ and $\pi$. Specifically,
\begin{equation}
    G^{(n)}(0)=G^{(n)}(\pi)=0\quad \text{for all }n,
\end{equation}
so there is no second-order correction to the synchronous- and antiphase-selecting coupling. For this reason the oscillators in Paper~I behaved without correction, but when $U(\psi)$ predicts a multistable landscape $\mathcal{S}$ with roots $\psi^*\in \mathcal{S}$ such that $\psi^*\not\in\{0,\pi\}$, there will be a finite-coupling correction to those roots.

In the pair case, the first-order theory can be amended by expanding in orders of the coupling coefficient. Once the geometries have three or more neurons, it becomes more important to note that $G(\psi)$ is built on the odd part of $H(\psi)$. More specifically, for the first-order theory, we have
\begin{equation}
    \dot\theta_i = \omega_i + \sum_j A_{ij}H(\theta_j-\theta_i).
\end{equation}
In the $N=3$ case for neurons $i,j,k$,
\begin{equation}
\begin{split}
    \dot\theta_i&=\omega_i+H(\theta_j-\theta_i) + H(\theta_k-\theta_i) \\
    &= \omega_i + H(-\psi_{ij}) + H(\psi_{ki}).
\end{split}
\end{equation}
This changes the pair flow from the two-oscillator case:
\begin{equation}
\begin{split}
    \dot\psi_{ij} &= H(-\psi_{ij}) + H(\psi_{ki}) - H(\psi_{ij}) - H(-\psi_{jk}) \\
    &= G(\psi_{ij}) + H(\psi_{ki}) - H(-\psi_{jk}).
\end{split}
\end{equation}
The two extra terms encode the influence of neuron $k$ on the $ij$ bond. Therefore, when we define the interaction landscape,
\begin{equation}
    E_\triangle(\psi_{ij},\psi_{jk},\psi_{ki}) = \sum_{\ev{ij}}U(\psi_{ij}),
\end{equation}
this intrinsically relies only on the odd part of $H(\psi)$, since
\begin{equation}
    U(\psi)=-\int^\psi G(\psi')\dd{\psi'} = 2\int^\psi H_o(\psi')\dd{\psi'},
\end{equation}
where $H_o(\psi)$ is the odd part of $H(\psi)$, and $G(\psi)=H(-\psi)-H(\psi)=-2H_o(\psi)$. We can rewrite $\dot\theta_i$ by splitting $H(\psi)$ into its even and odd components
\begin{equation}
    \dot\theta_i = \omega_i - \sum_j H_o(\psi_{ij}) + \underbrace{\sum_j H_e(\psi_{ij})}_{\equiv e_i}.
\end{equation}
For the triangular energy landscape as a function of $\theta$, it follows that
\begin{equation}\label{eq:theta dot even H expansion}
    \begin{pmatrix}
        \dot\theta_i \\
        \dot\theta_j \\
        \dot\theta_k
    \end{pmatrix} = \begin{pmatrix}
        \omega_i \\ \omega_j \\ \omega_k
    \end{pmatrix} - \frac{1}{2}\nabla_\theta[E_\triangle(\theta_i)] + \begin{pmatrix}
        e_i \\ e_j \\ e_k
    \end{pmatrix}.
\end{equation}
Because the phase lags in the $N=3$ case satisfy
\begin{equation}
    \sum_{\ev{ij}}\psi_{ij} = (\theta_i-\theta_j) + (\theta_j-\theta_k)+(\theta_k-\theta_i)\equiv 0\pmod{2\pi},
\end{equation}
one degree of freedom is lost. As such, when building the theory on the triangle it becomes convenient to transfer to relative coordinates
\begin{equation}
    x = \psi_{ki},\quad y=\psi_{jk},
\end{equation}
and $x+y=-\psi_{ij}$. Transferring Eq.~\eqref{eq:theta dot even H expansion} to $x$ and $y$ coordinates and defining $\xi = \begin{pmatrix}x & y \end{pmatrix}^T$, we have
\begin{equation}
    \dot\xi = \mathsf{M}\dot\theta,\quad \nabla_\theta E_\triangle(\theta_i) = \mathsf{M}^T\nabla_\xi E_\triangle(x,y),
\end{equation}
where $\mathsf{M}$ is the $2\times 3$ Jacobian of the transformation from $\theta\to x,y$:
\begin{equation}
    \mathsf{M}=\begin{pmatrix}
        -1 & 0 & 1 \\
        0 & 1 & -1
    \end{pmatrix}.
\end{equation}
Therefore,
\begin{equation}\label{eq:xy flow}
\begin{split}
    \dot\xi = &-\frac{1}{2}\mathsf{M}\mathsf{M}^T\nabla_\xi [E_\triangle(x,y)]+\mathsf{M}\mb{e}, \\
    &\text{with }\mathsf{M}\mathsf{M}^T=\begin{pmatrix}
        2 & -1 \\
        -1 & 2
    \end{pmatrix},
\end{split}
\end{equation}
where $\mb{e}=\begin{pmatrix}e_i & e_j & e_k \end{pmatrix}^T$. In the two oscillator case, $e_i$ and $e_j$ only differ by $\psi_{ij}\to \psi_{ji}=-\psi_{ij}$, and since $H_e(\psi)$ is even the difference cancels in $\dot\psi_{ij}=\dot\theta_i-\dot\theta_j$. In the pair case, the dynamics are therefore exactly described by a gradient flow on the landscape $U(\psi)$~\cite{ashwin2016identical}. Conversely, in the three oscillator case, both neurons $i$ and $j$ receive inputs from neuron $k$, and they do not necessarily cancel~\cite{chartrand2019synchronization}. There is a residual part of $\dot\psi$ that is not described by the gradient flow $\nabla E_\triangle$---its magnitude depends on the contribution from $\mathsf M\mb{e}$. As these contributions begin to dominate, we see the emergence of states that do not settle into a static state; they move indefinitely. These states will be discussed in more detail in Sec.~\ref{sec:biophys_real}. 

The above corrections to the theory depict where the predictions from Paper~I differ from the observed behavior of the phase lags. These effects are separate from frustration, which arises because of geometry. If each edge has a single selected lag, compatibility on a closed cycle $C$ requires
\begin{equation}
    \sum_{\ev{ij}\in C}\sigma_{ij}^{(C)}\psi_{ij}^* = 0\pmod{2\pi},
\end{equation}
where $\sigma_{ij}^{(C)}=+1$ if the cycle traverses the edge in the orientation used to define $\psi_{ij}^\ast$, and $\sigma_{ij}^{(C)}=-1$ if it traverses the edge in the opposite orientation. More generally, when the pair interaction is multistable, each edge has a set $\mathcal{S}_{ij}$ of stable preferred lags, and the cycle is locally compatible only if there exists a choice $\psi_{ij}^*\in\mathcal{S}_{ij}$ for each edge such that the same oriented sum vanishes modulo $2\pi$. If this condition fails, the local preferences cannot all be satisfied simultaneously. The simulations below proceed by first determining the preferred lags in a coupled pair, then placing the same biophysically generated interaction on a triangle, and finally extending the construction to a larger kagome lattice. The diagnostic quantities introduced in Paper~I are then evaluated after phases have been extracted from the corresponding biophysical variables.

\section{Biophysical realizations of timing frustration}
\label{sec:biophys_real}

Here we explore the applications and limits of the minimal phase theory on three mathematical neurons. We start in Sec.~\ref{sec:fhn} with a FitzHugh--Nagumo neuron, which is a continuous-time model with a smooth limit cycle. First we explore the intrinsic dynamics, then move to a system of two coupled neurons, and finally consider the triangle as a minimally frustrated motif. Next, in Sec.~\ref{sec:izh}, we look at the Izhikevich model, a reset-based, continuous-time model, which is also considered as a system of two neurons and as a frustrated three-neuron configuration on the triangle. Finally, Sec.~\ref{sec:rulkov} explores the extension of the theory to a discrete-time model, the Rulkov model, and observes the behaviors on the kagome lattice, which propagates frustrated timing on a triangle outward.

\subsection{Smooth voltage-recovery dynamics: FitzHugh--Nagumo}
\label{sec:fhn}

We first realize the timing-frustration mechanism in a smooth voltage-recovery model. The goal of this section is to use a minimal continuous system in which voltage and recovery dynamics, synaptic activation, reversal potentials, and delays all enter explicitly. The FitzHugh--Nagumo (FHN) model provides a natural first setting for this purpose, as it is low-dimensional enough that the induced phase interaction can be computed transparently, while still retaining the distinction between fast voltage motion and slower recovery dynamics~\cite{fitzhugh1961impulses, nagumo1962active}. In this sense, it provides the smooth continuous-time starting point for embedding the abstract phase-oscillator construction of Paper~I into explicit neural dynamics.

In the notation of Sec.~\ref{sec:effective_interaction}, the intrinsic state of each FHN unit is 
\begin{equation} 
    \mb{X}_i = \qty(v_i,w_i).
\end{equation}
The voltage-recovery dynamics are
\begin{subequations}
\begin{align}
    \dot v_i &= v_i-\frac{v_i^3}{3} - w_i + I_i + I_i^{\rm chem}, \\
    \dot w_i &= \epsilon_i(v_i+a_i-b_iw_i).
\end{align}
\end{subequations}
Here, $I_i$ is a constant applied current that sets the baseline excitability, $\eps_i$ sets the recovery timescale, and $a_i$ and $b_i$ determine the recovery nullcline. For the parameter regimes considered in this paper, the uncoupled system has a stable limit cycle
\begin{equation}
    \mb{X}^0(\vartheta) = \qty(v^0(\vartheta),w^0(\vartheta)),\quad\mb{X}^0(\vartheta + 2\pi) = \mb{X}^0(\vartheta),
\end{equation}
where $\vartheta = \omega t$ is the phase along the orbit.

Coupling is introduced through a delayed conductance-based chemical current
\begin{equation}
    I_i^{\rm chem} = \sum_j A_{ij}g_{ij}^{\rm chem} s_{ij}(E_{ij}^{\rm syn} - v_i),
\end{equation}
where the adjacency matrix $A_{ij}$ specifies the directed edge $j\to i$. Aligning with Eq.~\eqref{eq:Pchem}, the FHN chemical synapse corresponds to the perturbation
\begin{equation}
    \mb{P}_{ij}^{\rm FHN} = \mqty(g_{ij}^{\rm chem}s_{ij}(E_{ij}^{\rm syn} - v_i) \\ 0).
\end{equation}
The coupling strength is controlled by the conductance $g_{ij}^{\rm chem}$, which is taken to be small enough that the weak-coupling phase approximation is appropriate. In this notation, the bookkeeping parameter $\eps$ in Eq.~\eqref{eq:general_biophysical_network} is absorbed into the conductance scale $g_{ij}^{\rm chem}$. The reversal potential $E_{ij}^{\rm syn}$ determines whether the synaptic current tends to depolarize or hyperpolarize the postsynaptic voltage at a given phase. The resulting timing rule is therefore generated by the interaction between the synaptic waveform, the postsynaptic voltage trajectory, and the phase sensitivity of the oscillator.

The synaptic gate is the first-order activation-decay edge variable introduced in Eq.~\eqref{eq:general_first_order_gate}, specialized here to the FHN presynaptic voltage:
\begin{equation}
    \dot{s}_{ij} = \alpha_{ij}S_{ij}(v_j(t-\tau_{ij}))(1-s_{ij}) - \beta_{ij}s_{ij},
    \label{eq:fhn_edge}
\end{equation}
where we choose a sigmoid activation function
\begin{equation}
    S_{ij}(v) = \frac{1}{1+\exp[-(v-\theta_{ij}^{\rm syn})/\kappa_{ij}]}.
\end{equation}
The parameters $\alpha_{ij}$ and $\beta_{ij}$ set the activation and decay rates, $\theta_{ij}^{\rm syn}$ is the activation threshold, $\kappa_{ij}$ controls its sharpness, and $\tau_{ij}$ is the transmission delay. At the voltage level, the appearance of $v_j(t-\tau_{ij})$ makes the network a delay differential equation when $\tau_{ij}\neq 0$. As discussed in Sec.~\ref{sec:effective_interaction}, in the phase-reduced description, this delay appears as a shift in the phase at which the presynaptic waveform is sampled.

Here, we specialize to the homogeneous reciprocal case; for the intrinsic parameters:
\begin{equation}
    I_i = I,\quad \eps_i = \eps,\quad a_i = a,\quad b_i = b,
\end{equation}
and for the coupling parameters,
\begin{equation}
\begin{gathered}
    g_{ij}^{\rm chem} = g,\quad E_{ij}^{\rm syn} = E_{\rm syn},\quad \tau_{ij} = \tau, \\
    \alpha_{ij} = \alpha,\quad \beta_{ij} = \beta,\quad \theta_{ij}^{\rm syn} = \theta_{\rm syn},\quad \kappa_{ij} = \kappa.
\end{gathered}
\end{equation}
Because the FHN variables are dimensionless, the parameters $E_{\rm syn}$ and $\tau$ should be interpreted through dimensionless voltage and time scales. We regard $E_{\rm syn}$ as a reversal level measured relative to the voltage range of the uncoupled oscillation and $\tau$ as a delay measured relative to the intrinsic period $T$. Later, we will map the FHN voltage range affinely onto a representative membrane voltage interval and one FHN period onto a representative oscillation period. This gives an order-of-magnitude biological interpretation of parameter scans.

The analysis in this section proceeds in three steps. First, in Subsec.~\ref{subsec:fhn_effective}, we compute the uncoupled limit cycle, the infinitesimal phase response curve $\mb{Z}(\vartheta) = (Z_v(\vartheta),Z_w(\vartheta))$, and the periodic synaptic waveform $s^0(\vartheta)$ generated by the presynaptic orbit. These determine the effective interaction $H(\varphi)$ and the stable pairwise phase lags selected by the FHN synapse. In Subsec.~\ref{subsec:fhn_two}, we compare the predicted pairwise timing landscape with direct simulations of two delayed chemically coupled FHN oscillators. Finally, in Subsec.~\ref{subsec:fhn_triangle}, we place the same homogeneous interaction on a triangular motif and test whether the locally preferred lags can be satisfied around a closed cycle. This final step is the direct voltage-recovery realization of the timing-frustration mechanism identified in Paper~I.

\begin{figure}[tbp!]
    \centering
    \includegraphics[width=1\linewidth]{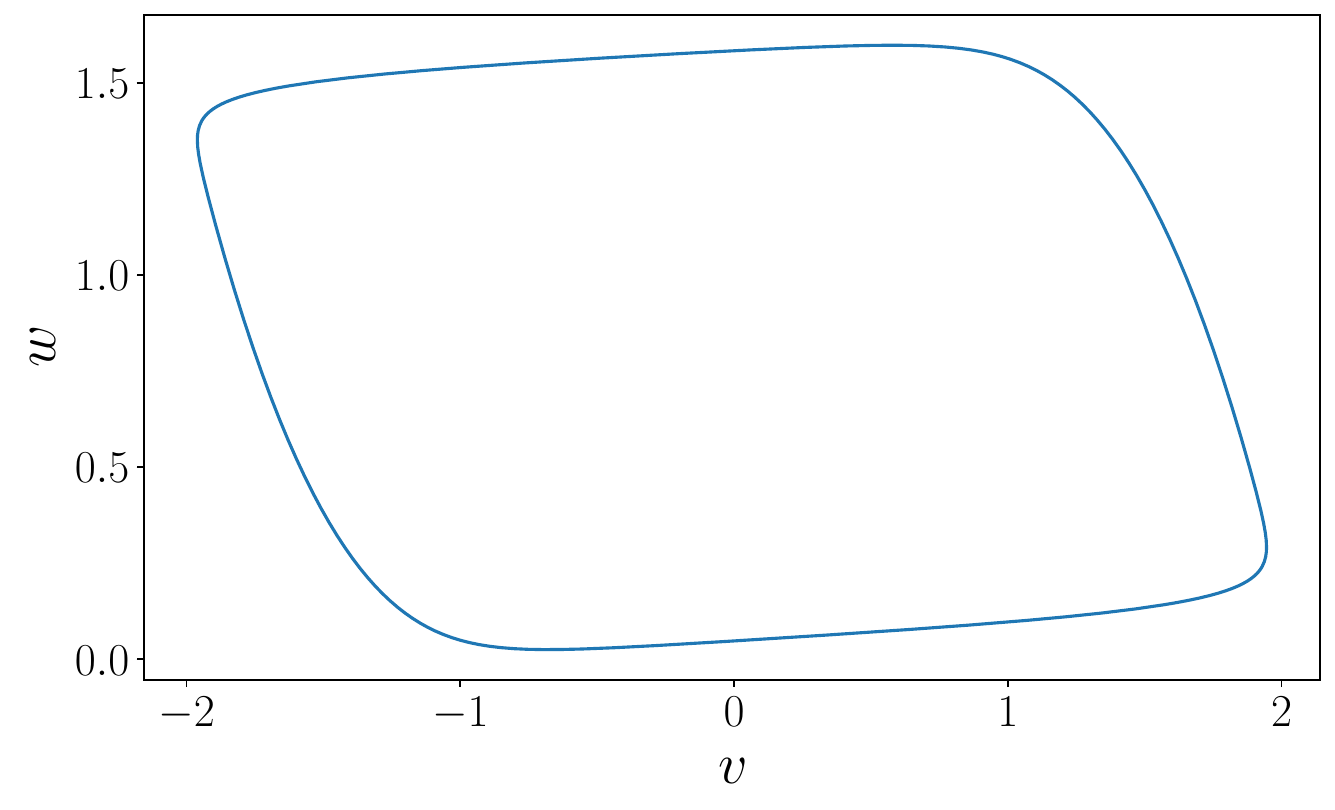}
    \caption{Stable FHN limit cycle in the $(v,w)$-plane for $a=0.7$, $b=0.8$, $\eps=0.05$, $I=0.8$. The closed orbit defines the periodic waveform $\mb{X}^0(\vartheta) = \qty(v^0(\vartheta),w^0(\vartheta))$. Its voltage range and period provide the dimensionless scales used below to interpret the reversal potential $E_{\rm syn}$ and delay $\tau$.}
    \label{fig:fhn_limit_cycle}
\end{figure}

\subsubsection{Effective interactions and phase lag selection}
\label{subsec:fhn_effective}

\begin{figure}[tbp!]
    \centering
    \includegraphics[width=1\linewidth]{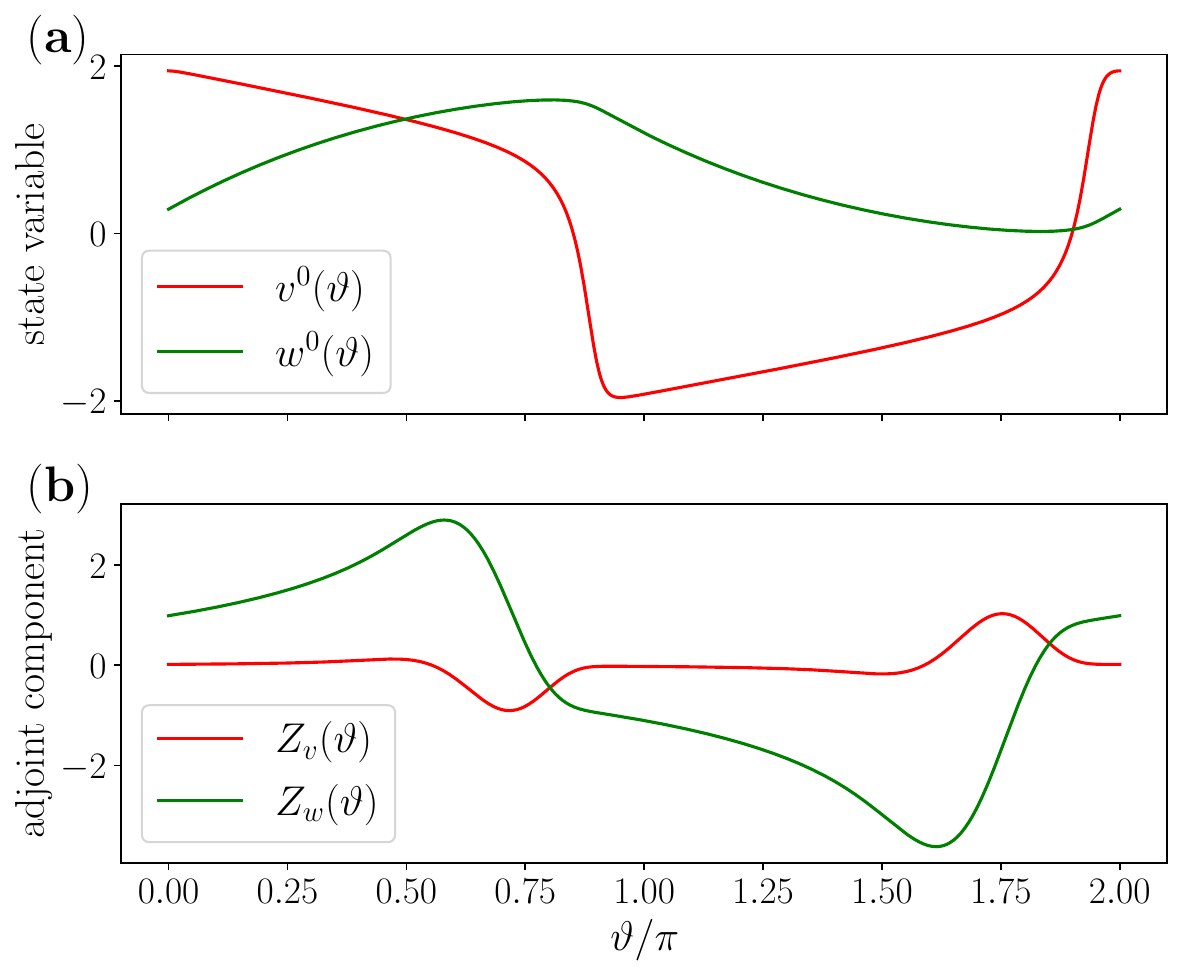}
    \caption{Uncoupled FHN waveform and PRC for the parameter set used throughout Sec.~\ref{sec:fhn}. (a)~Voltage and recovery components of the stable limit cycle, shown as functions of the phase coordinate $\vartheta/\pi$. (b)~Components of the infinitesimal PRC $\mb{Z}(\vartheta)=\left(Z_v(\vartheta),Z_w(\vartheta)\right)$, computed from the adjoint equation along the same orbit and normalized so that $\mb{Z}(\vartheta)\cdot \mathrm{d}\mb{X}^0/\mathrm{d}\vartheta=1$. The voltage component $Z_v$ is the component that enters directly into the chemical-coupling interaction, while $Z_w$ records the phase sensitivity to perturbations of the recovery variable.}
    \label{fig:fhn_lc_and_prc}
\end{figure}

We now apply the effective-interaction procedure of Sec.~\ref{sec:effective_interaction} to the delayed chemical FHN model. The goal is to extract the local timing rule generated by one homogeneous reciprocal FHN edge before testing that rule in the direct pair and triangle motif. For the numerical simulations in this section, we use a representative FHN parameter set: $a=0.7$, $b=0.8$, $\eps=0.05$, and $I=0.8$. The values $a=0.7$ and $b=0.8$ are standard in numerical studies of the FHN model, while the small value of $\epsilon$ gives a clear separation between fast voltage motion and slower recovery. The applied current $I=0.8$ places the isolated unit robustly on a stable limit cycle $\mb{X}^0(\vartheta) = \qty(v^0(\vartheta),w^0(\vartheta))$. The uncoupled system is integrated for a long transient, successive voltage peaks are used to identify the asymptotic period, and the resulting orbit is resampled on a uniform phase grid. For our chosen parameters, this gives a period of $T\approx 52.6$, a frequency of $\omega\approx0.119$, and a voltage range of $-1.95\lesssim v\lesssim 1.95$. The resulting closed orbit in the $(v,w)$ plane is shown in Fig.~\ref{fig:fhn_limit_cycle}, while the phase-parametrized voltage and recovery waveforms are shown in Fig.~\ref{fig:fhn_lc_and_prc}(a). The voltage variable $v^0(\vartheta)$ undergoes a rapid transition between the active and silent portions of the cycle, while the recovery variable $w^0(\vartheta)$ evolves more slowly. This is the expected voltage-recovery structure of the isolated system.

The infinitesimal phase response curve (PRC) $\mb{Z}(\vartheta) = \qty(Z_v(\vartheta),Z_w(\vartheta))$ [Eq.~\eqref{eq:Z_def}] is then computed along the same orbit. Numerically, we integrate the adjoint equation backward over many periods, interpolate the FHN Jacobian along the periodic orbit, and repeatedly enforce the normalization $\mb{Z}(\vartheta)\cdot \mathrm{d}\mb{X}^0/\mathrm{d}\vartheta=1$ [Eq.~\eqref{eq:Z_norm}]. The resulting PRC is shown in Fig.~\ref{fig:fhn_lc_and_prc}(b) on the same phase axis as the limit-cycle waveforms in Fig.~\ref{fig:fhn_lc_and_prc}(a). This comparison shows which parts of the voltage-recovery cycle are most phase-sensitive. The voltage component $Z_v(\vartheta)$ is small over much of the slow motion but develops pronounced positive or negative structure near the rapid voltage transitions, where a voltage perturbation can most strongly advance or delay the next cycle. The recovery component $Z_w(\vartheta)$ shows broad variation over
the cycle, reflecting the fact that recovery perturbations affect the slow
motion along the voltage-recovery orbit. Because the chemical synapse acts directly through the voltage equation, the voltage component $Z_v(\vartheta)$ is the PRC component that enters the FHN effective interaction. In the interaction integral, this phase sensitivity is combined with the shifted synaptic waveform and the conductance driving force $E_{\rm syn}-v^0(\vartheta)$.

\begin{figure}[tbp!]
    \centering
    \includegraphics[width=1.0\linewidth]{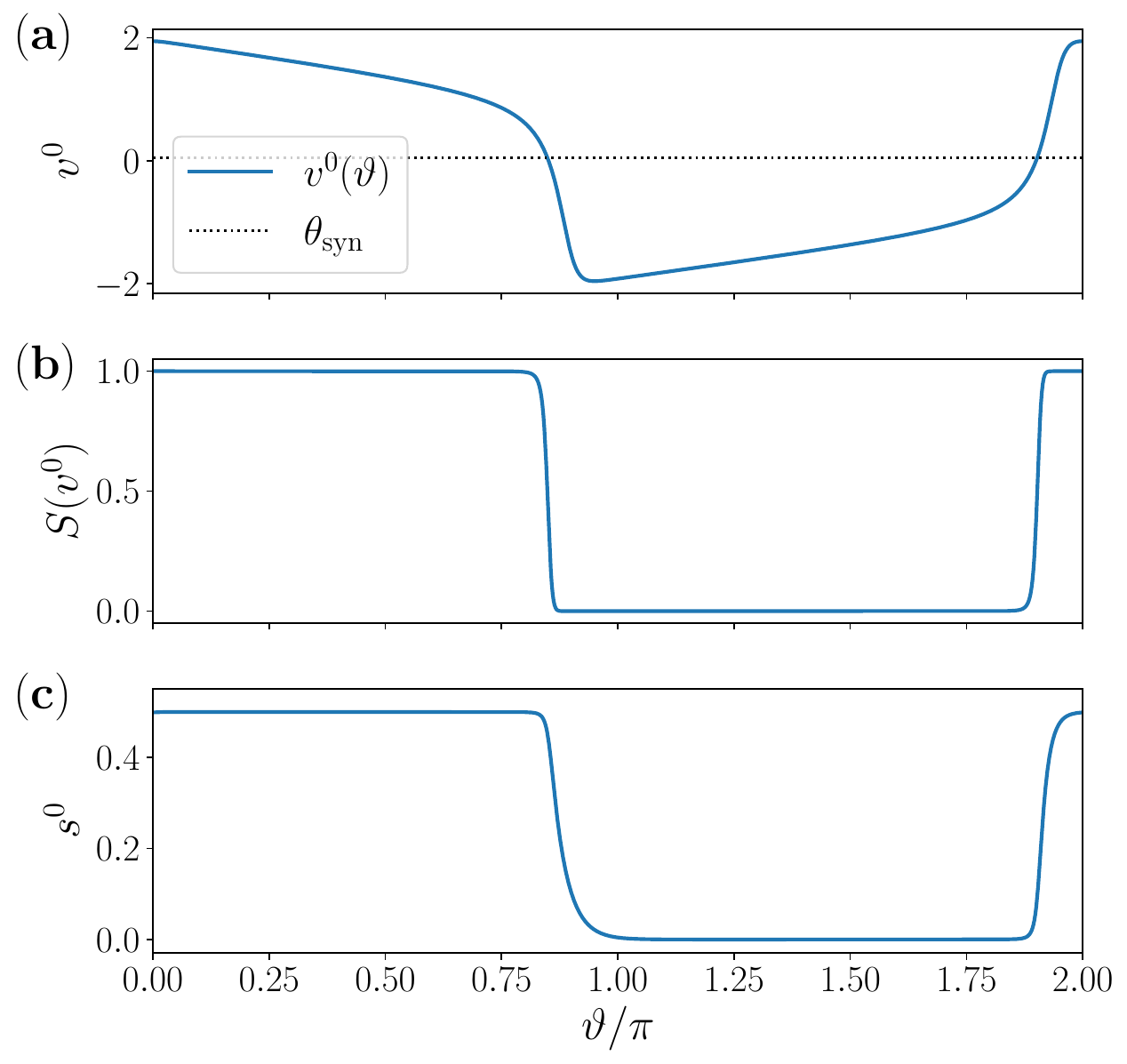}
    \caption{Periodic synaptic waveform generated by the uncoupled FHN orbit. (a)~Voltage waveform $v^0(\vartheta)$ together with the synaptic activation threshold $\theta_{\rm syn}$. (b)~Instantaneous sigmoid drive $S(v^0(\vartheta))$ produced by the presynaptic voltage. (c)~Relaxed periodic gate $s^0(\vartheta)$ obtained from the activation-decay equation. The finite gate follows the thresholded presynaptic drive but is shaped by the synaptic activation and decay rates.}
    \label{fig:fhn_gate}
\end{figure}

The synaptic parameters used as our baseline are $g=0.1$, $\alpha=\beta=1.2$, $\theta_{\rm syn}=0.05$, and $\kappa = 0.1$, while $E_{\rm syn}$ and $\tau$ are varied. The periodic gate driven by the presynaptic limit cycle is obtained by relaxing Eq.~\eqref{eq:fhn_edge} over many cycles until the periodic solution is reached. The resulting waveform is shown in Fig.~\ref{fig:fhn_gate}. Figure~\ref{fig:fhn_gate}(a) shows the presynaptic voltage waveform $v^0(\vartheta)$ together with the activation threshold $\theta_{\rm syn}$, and Fig.~\ref{fig:fhn_gate}(b) shows the corresponding sigmoid drive $S(v^0(\vartheta))$. Because the activation function is sharp on the scale of the FHN voltage range, the drive is close to one during the active, above-threshold part of the cycle and close to zero during the low-voltage portion. Figure~\ref{fig:fhn_gate}(c) shows the relaxed gate $s^0(\vartheta)$ produced by the finite activation-decay dynamics. The gate follows the thresholded presynaptic drive but is not identical to it, as its amplitude and shape are set by the rates $\alpha$ and $\beta$. For the baseline choice $\alpha=\beta$, the strongly activated value is near $\alpha/(\alpha+\beta)=1/2$, so $0\lesssim s^0(\vartheta)\lesssim 0.5$. This periodic gate is the waveform that is shifted by the delay and inserted into the effective interaction.

The homogeneous FHN chemical interaction is
\begin{equation}
    H(\varphi) = \frac{g}{2\pi}\int_0^{2\pi}Z_v(\vartheta)s^0\qty(\vartheta+\varphi-\omega\tau)\qty(E_{\rm syn}-v^0(\vartheta)) \dd{\vartheta},
    \label{eq:fhn_H}
\end{equation}
which is the explicit FHN version of the effective interaction in Eq.~\eqref{eq:effective_phase_interaction}. Only $Z_v$ appears because the chemical current directly perturbs the voltage equation. In the numerical calculation, Eq.~\eqref{eq:fhn_H} is evaluated on the same uniform phase grid used for the orbit, PRC, and periodic gate. The shifted argument of $s^0$ is handled by periodic interpolation, so changing $\varphi$ or $\tau$ corresponds to sliding the presynaptic gate waveform relative to the postsynaptic PRC and voltage trajectory. Equation~\eqref{eq:fhn_H} also shows why the preferred lag is sensitive to both the reversal potential and the delay. The factor $s^0(\vartheta+\varphi-\omega\tau)$ determines when the presynaptic chemical input arrives relative to the postsynaptic phase; the factor $E_{\rm syn}-v^0(\vartheta)$ determines the instantaneous driving force of the conductance-based current; and $Z_v(\vartheta)$ determines whether voltage input at that postsynaptic phase advances or delays the oscillator. The selected phase lag is therefore an overlap effect among three phase-aligned factors: the shifted synaptic waveform, the voltage-dependent driving force, and the voltage component of the PRC. The second factor can affect synchrony even when the PRC is held fixed, as Dodla and Wilson showed by varying the synaptic reversal potential~\cite{dodla2017effect}.

\begin{figure*}[tbp!]
    \centering
    \includegraphics[width=0.9\linewidth]{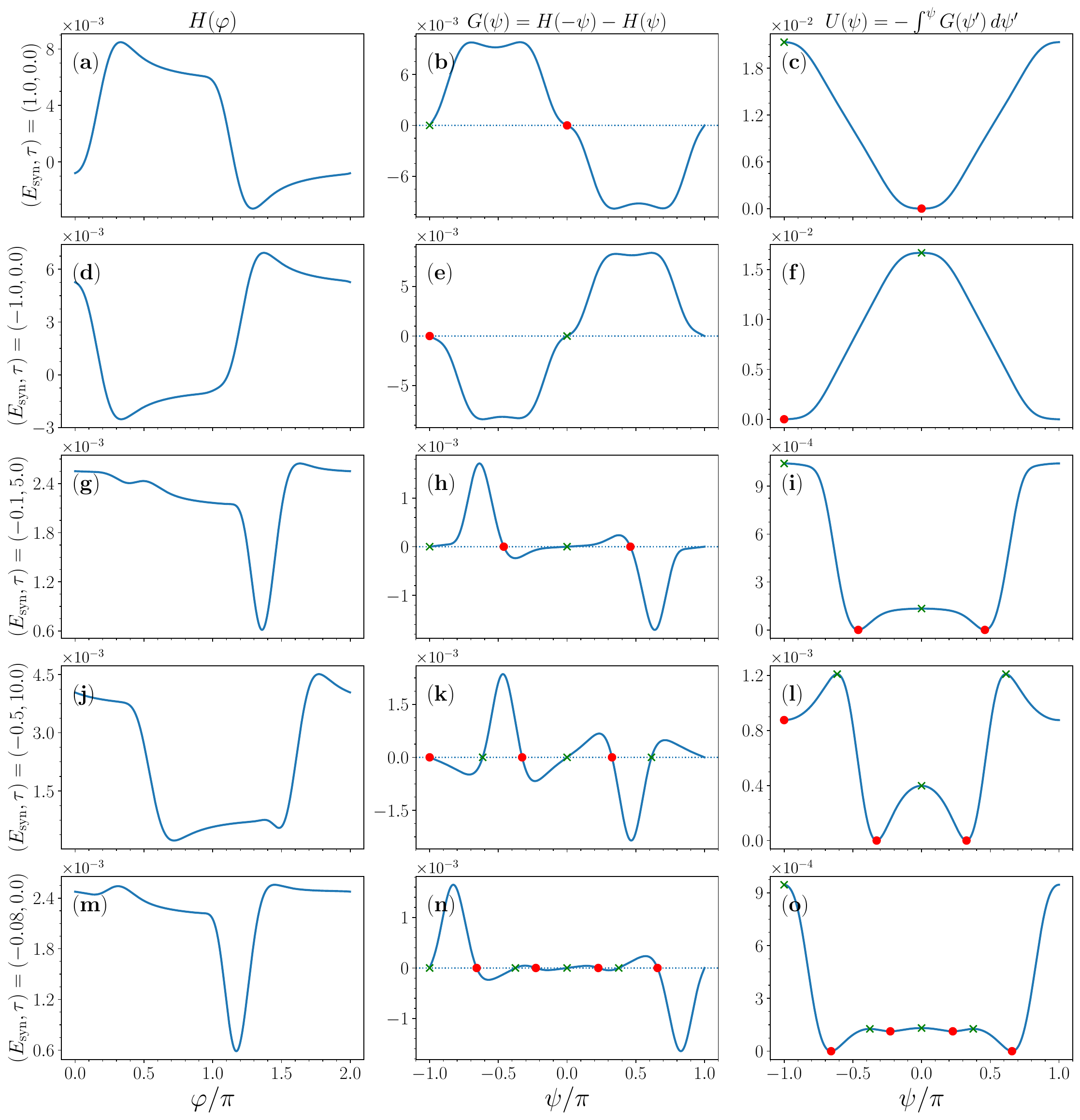}
    \caption{Representative pairwise timing landscapes induced by delayed chemical FHN coupling. Each row corresponds to the value of $(E_{\rm syn},\tau)$ indicated on the left. The columns show the effective interaction $H(\varphi)$, the homogeneous pair flow $G(\psi)=H(-\psi)-H(\psi)$, and the pair potential $U(\psi)=-\int^\psi G(\psi')\dd{\psi'}$, shifted so that its minimum is zero. Red circles mark stable roots of $G$, and green crosses mark unstable roots. The same stable roots appear as minima of $U$, while unstable roots appear as maxima or basin boundaries. Across the rows, changing only the reversal potential and delay moves the pair from synchrony to antiphase, intermediate nonzero lags, coexistence of nonzero lags with antiphase, and multiple competing nonzero lag pairs.}
    \label{fig:fhn_HGU_examples}
\end{figure*}

For each computed interaction $H$, we form the odd homogeneous pair flow 
\begin{equation} 
    G(\psi)=H(-\psi)-H(\psi), 
\end{equation} 
with $\psi=\theta_i-\theta_j$. In the numerical implementation, $G$ is sampled on a dense grid over $(-\pi,\pi]$, sign changes are refined to locate roots, and the local slope is used to classify each root as stable or unstable. We also compute the one-dimensional pair potential 
\begin{equation} 
    U(\psi)=-\int^\psi G(\psi')\dd{\psi'}, 
\end{equation} 
by cumulative quadrature and shift it so that its minimum value is zero. This potential is used only to visualize the pair problem: stable roots of $G$ appear as minima of $U$, while unstable roots appear as maxima or basin boundaries.

The root structure changes strongly as $E_{\rm syn}$ and $\tau$ are varied. The synchronizing root $\psi=0$ is the ferromagnetic timing analogue, in which neighboring oscillators prefer the same phase. The antiphase root $\psi=\pi$ is the antiferromagnetic timing analogue used in Paper~I, where the local preference $\psi^*=\pi$ generated frustration on odd cycles. The FHN interaction generalizes this situation by allowing the stable lag to move away from both $\psi=0$ and $\psi=\pi$, and by allowing more than one stable lag to coexist. 

For each parameter choice, we collect all stable pair lags into the set
\begin{multline}
    \mathcal{S}(E_{\rm syn},\tau) = \big\{\psi^*\in(-\pi,\pi]: \\ G_{ij}(\psi^*;E_{\rm syn},\tau)=0,\,G_{ij}'(\psi^*;E_{\rm syn},\tau)<0\big\}.
\end{multline}
This set includes synchrony if $\psi^*=0$ is stable. Since synchrony is geometrically compatible on any graph and does not by itself generate frustration, we also define the nonsynchronous subset
\begin{equation} 
    \mathcal{S}_{\rm nz}(E_{\rm syn},\tau) = \mathcal{S}(E_{\rm syn},\tau)\setminus\{0\}, \quad N_{\rm nz} = \left|\mathcal{S}_{\rm nz}\right|. 
    \label{eq:fhn_nonzero_lag_set} 
\end{equation}
When $\mathcal{S}$ contains more than one stable lag, we define 
\begin{equation} 
    \psi_{\rm str}^*(E_{\rm syn},\tau) \in \operatorname*{arg\,min}_{\psi^*\in\mathcal{S}(E_{\rm syn},\tau)} G'(\psi^*;E_{\rm syn},\tau). 
    \label{eq:fhn_strongest_lag} 
\end{equation}
$\psi_{\rm str}^*$ is the locally steepest pair attractor, while $N_{\rm nz}$ records how many nonsynchronous timing constraints are available. These are complementary diagnostics. For example, a point may have $\psi_{\rm str}^* = 0$, so that synchrony is the strongest local attractor, while still having $N_{\rm nz}>0$.

In the homogeneous reciprocal setting, nonzero stable roots occur as symmetry-related pairs $\pm\psi^*$, while $\psi=\pi$ is its own symmetry partner. Therefore, $N_{\rm nz} = 0$ means that no stable nonsynchronous timing rule is present; $N_{\rm nz} = 1$ corresponds to a stable antiphase root; $N_{\rm nz} = 2$ corresponds to one stable pair $\pm\psi^*$; $N_{\rm nz} = 3$ corresponds to one stable pair together with antiphase; and $N_{\rm nz} = 4$ corresponds to two distinct stable pairs. We note that this count is not a mutually exclusive phase label, as the stable synchronous root may coexist with any of these nonsynchronous possibilities.

Figure~\ref{fig:fhn_HGU_examples} shows representative examples of these possibilities. For zero delay and a depolarizing reversal potential, $E_{\rm syn}=1.0$, the stable root is synchronous, $\psi^*=0$. For zero delay and a strongly hyperpolarizing reversal potential, $E_{\rm syn}=-1.0$, the stable root is antiphase, $\psi^*=\pi$. Other choices of reversal potential and delay move the stable roots away from both synchrony and antiphase. One example is $E_{\rm syn}=-0.1$ and $\tau=5$, for which 
\begin{equation} 
    \psi^*\approx \pm 0.461\pi. 
\end{equation} A different point in parameter space, $E_{\rm syn}=-0.5$ and $\tau=10$, shows coexistence between a stable nonzero lag pair and a stable antiphase state: 
\begin{equation} 
    \psi^*\approx \pm 0.327\pi, \quad \psi^*=\pi. 
\end{equation} 
The interaction can also support two distinct stable nonzero lag pairs; for example, at $E_{\rm syn}=-0.08$ and $\tau=0$, the stable roots are approximately \begin{equation} 
    \psi^*\approx \pm 0.227\pi, \quad \psi^*\approx \pm 0.658\pi. 
\end{equation}
These examples show that the same delayed chemical FHN mechanism can realize several qualitatively different pairwise timing landscapes, including synchrony, antiphase, single-lag-pair locking, coexistence between antiphase and nonzero lags, and multistability between distinct nonzero lag pairs. Analysis in Sec.~\ref{subsec:izh two-oscillator} will examine the extent to which finite-coupling corrections shift these predicted phase lags.

Although the representative cases in Fig.~\ref{fig:fhn_HGU_examples} show the different timing landscapes the FHN synapse can realize, they don't show how these regimes are organized in parameter space. We therefore scan the two interaction parameters that most directly reshape Eq.~\eqref{eq:fhn_H}: the synaptic reversal potential $E_{\rm syn}$ and delay $\tau$. The result is a phase-lag diagram that records, at each point in the $(E_{\rm syn},\tau)$ plane, both the strongest stable lag $\psi_{\rm str}^*$ and the number $N_{\rm nz}$ of stable nonsynchronous roots.

\begin{figure*}[tbp!]
    \centering
    \includegraphics[width=1\linewidth]{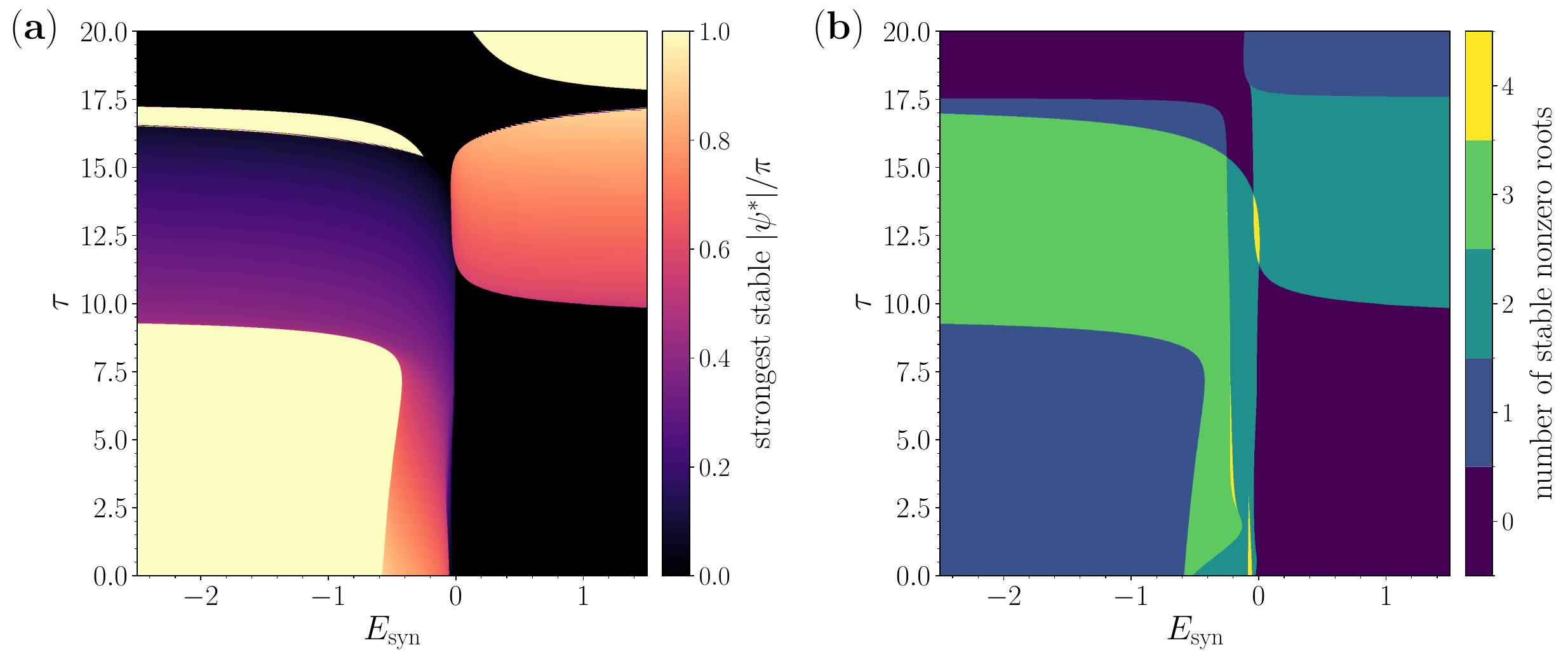}
    \caption{Phase-lag diagram for the delayed chemical FHN interaction in the $(E_{\rm syn},\tau)$ plane. (a)~Magnitude of the strongest linearly stable lag, $|\psi_{\rm str}^*|/\pi$, selected from the stable roots of the homogeneous pair flow $G(\psi)=H(-\psi)-H(\psi)$. $\psi_{\rm str}^*$ denotes the stable root with the most negative local slope $G'(\psi^*)$. (b)~Number $N_{\rm nz}$ of stable nonzero roots of $G$ at each point in the same parameter plane. This count records the available nonsynchronous timing constraints: antiphase, one nonzero-lag pair, coexistence between a nonzero-lag pair and antiphase, or two distinct nonzero-lag pairs. A very small set of points $(<0.01\%)$ with more than four stable nonzero roots is clipped to the top color bin.}
    \label{fig:fhn_Esyn_tau}
\end{figure*}

Before interpreting the scan, we relate the dimensionless FHN  parameters to physical voltage and time scales. We use the uncoupled FHN orbit itself as the reference. If $v_{\rm min}$ and $v_{\rm max}$ are the minimum and maximum voltages along the isolated limit cycle, an affine map from the FHN voltage to a representative membrane-voltage interval is
\begin{equation}
    V_{\rm phys}(v) = V_{\rm min}^{\rm phys} + \frac{v-v_{\rm min}}{v_{\rm max} - v_{\rm min}}\qty(V_{\rm max}^{\rm phys} - V_{\rm min}^{\rm phys}).
\end{equation}
The inverse relation sends a physical reversal potential to
\begin{equation}
    E_{\rm syn}^{\rm FHN} = v_{\rm min} + \frac{E_{\rm syn}^{\rm phys} - V_{\rm min}^{\rm phys}}{V_{\rm max}^{\rm phys} - V_{\rm min}^{\rm phys}}(v_{\rm max} - v_{\rm min}).
\end{equation}
Similarly, identifying one FHN period with a representative physical oscillation period $T_{\rm phys}$ gives
\begin{equation}
    \frac{\tau_{\rm FHN}}{\tau_{\rm phys}} = \frac{T_{\rm FHN}}{T_{\rm phys}}.
\end{equation}
The purpose of these conversions is to identify the physically relevant regions of the dimensionless $(E_{\rm syn},\tau)$ plane. For example, mapping the FHN voltage range $[-1.95,1.95]$ to a representative membrane-voltage interval $[-80,40]$~mV places a synaptic reversal potential near $\unit[0]{mV}$ at $E_{\rm syn}^{\rm FHN}\approx 0.64$, while a hyperpolarizing potential near $\unit[-70]{mV}$ maps to $E_{\rm syn}^{\rm FHN}\approx-1.63$. These values are consistent with the usual conductance-based distinction between excitatory synapses, whose effective reversal potentials are often near $\unit[0]{mV}$, and inhibitory GABAergic synapses, whose reversal potentials are typically below spike threshold and often modeled near $-70$ to $\unit[-75]{mV}$~\cite{gerstner2014neuronal}. The scan over $E_{\rm syn}$ therefore includes depolarizing, weakly depolarizing, inhibitory-like, and strongly hyperpolarizing driving forces relative to the FHN voltage range. Physiological conduction and synaptic delays vary substantially with circuit scale, axon length, and conduction velocity, with measured or modeled delays ranging from a few milliseconds to tens of milliseconds in many central pathways~\cite{vicente2008dynamical, stoelzel2017axonal, lemarechal2022brain}. The scan over $\tau$ therefore spans nearly instantaneous coupling to delays that represent a substantial fraction of the oscillation period $T_{\rm FHN}\approx 52.6$. This allows the phase-lag diagram below to be read as a map of the local timing rules available to physically plausible chemical synapses within the dimensionless FHN realization.

To perform the scan, we use the fact that Eq.~\eqref{eq:fhn_H} is linear in $E_{\rm syn}$. Namely, for each delay, the shifted gate waveform is fixed, and the interaction can be written as
\begin{equation}
    H(\varphi;E_{\rm syn},\tau) = E_{\rm syn}H_1(\varphi;\tau) - H_2(\varphi;\tau),
\end{equation}
where
\begin{equation}
\begin{split}
    H_1(\varphi;\tau) &= \frac{g}{2\pi}\int_0^{2\pi}Z_v(\vartheta)s^0(\vartheta + \varphi - \omega \tau)\dd{\vartheta} \\
    H_2(\varphi;\tau) &= \frac{g}{2\pi}\int_0^{2\pi}Z_v(\vartheta)s^0(\vartheta + \varphi - \omega \tau)v^0(\vartheta)\dd{\vartheta}.
\end{split}
\end{equation}
The phase averages are therefore computed once for each delay, and the dependence on $E_{\rm syn}$ is obtained by linear recombination. For each point in the scan, the roots of $G(\psi)$ are located and classified by stability. Figure~\ref{fig:fhn_Esyn_tau}(a) shows the strongest stable lag, while Fig.~\ref{fig:fhn_Esyn_tau}(b) shows the corresponding inventory of stable nonsynchronous roots. Together, these two diagnostics show that the representative timing landscapes in Fig.~\ref{fig:fhn_HGU_examples} occupy extended regions of the $(E_{\rm syn},\tau)$ plane.

The dominant organization is set by the delay. At fixed reversal potential, moving vertically through the diagram can move the strongest pair attractor from antiphase-like timing, through intermediate phase lags, into synchrony- dominated regions, and then back into nonsynchronous timing at larger delays. This structure follows directly from Eq.~\eqref{eq:fhn_H}: changing $\tau$ shifts the presynaptic gate relative to the postsynaptic PRC and the voltage-dependent driving force. Since the sign and magnitude of the phase shift depend on this overlap, a delay change can alter both the value of the preferred lag and the number of stable roots available to the pair.

The reversal potential controls a complementary deformation of the same overlap. Low or hyperpolarizing reversal levels occupy broad regions where the strongest stable lag is antiphase-like or intermediate, and where multiple stable nonsynchronous roots are common. These regions are the most direct continuation of the frustrated antiphase timing rule studied in Paper~I, but with the important difference that the preferred lag need not remain fixed at $\pi$. In contrast, depolarizing reversal levels contain large synchrony-dominant regions, especially at shorter delays, but they are not uniformly synchronizing. At intermediate and large delays, even positive $E_{\rm syn}$ can support stable nonsynchronous roots, showing that delay can convert an otherwise synchronizing conductance into a nonzero-lag timing constraint.

The two panels also show why the strongest lag alone is not enough to characterize the local rule. A dark region in Fig.~\ref{fig:fhn_Esyn_tau}(a) means that $\psi_{\rm str}^*=0$, so synchrony is the steepest local attractor. However, if the same region has $N_{\rm nz}>0$ in Fig.~\ref{fig:fhn_Esyn_tau}(b), then synchrony coexists with one or more stable nonsynchronous states. Conversely, regions with $|\psi_{\rm str}^*|/\pi$ far from zero are those in which the dominant attractor itself imposes a nonsynchronous phase lag. The vertical bands and narrow transition regions near $E_{\rm syn}\approx 0$ therefore mark parameter ranges where the identity of the dominant attractor and the set of available nonsynchronous lags can change rapidly.

Taken together, the scan converts the explicit FHN synaptic parameters into a phase-level map of local timing rules. Its outputs are the stable-lag set $\mathcal{S}$, the strongest stable element $\psi_{\rm str}^*$, and the nonsynchronous inventory $N_{\rm nz}$. The nonsynchronous elements of $\mathcal{S}$ are the edge-level constraints that can become incompatible on closed motifs, providing the route from delayed chemical coupling to timing frustration in a FHN network.

\subsubsection{Two-oscillator calibration and timing landscapes}
\label{subsec:fhn_two}

With the construction of the one-dimensional pair potential $U(\psi)$, the location and stability of the stable lags for the two-oscillator case can be found from the $U(\psi)$ extrema. The maxima are the basin boundaries, themselves representing unstable equilibria, while the minima are the stable phase lags $\psi^*$. This section aims to validate the timing landscapes given by $U(\psi)$ for different $(E_{\rm syn},\tau)$ pairs and to observe the interactions between two coupled FHN neurons as the phase lag shifts towards its preferred state. We also examine the limit of the first-order theory in predicting the stable phase lags.

In the uncoupled cycle, the phase is extracted in an event-based manner via the voltage trace. After allowing the uncoupled oscillator to reach a stable limit cycle, the time between two successive peaks, $T_0$, is divided evenly into $2\pi$, with the phase origin $\theta=0$ being defined by the spike peak. The phase advances at a constant rate $\omega_0 = 2\pi/T_0$; it is not defined by arclength or angle in the $(v,w)$ plane, as the orbit is non-circular. For $t_0$ the time of the first spike peak and $\mb{X}^0$ the full uncoupled limit cycle, the stored orbit $\{(\theta^0_k, \mb{X}_k^0)\}$ is defined by
\begin{equation}
    \theta_k^0 = \frac{2\pi k}{N},\qquad (v_k,w_k)=\mb{X}_k^0 = \mb{X}^0\left(t_0 + \frac{\theta^0_k}{\omega_0}\right).
\end{equation}
In the coupled case, this event-based map is repeated for every neuron spike throughout the cycle. However, coupling alters the common frequency, and we must adjust $\omega_0$ to reflect this change. Let $t_i^{(n)}$ be the time of the $n$th spike peak of the $i$th neuron. Then the instantaneous phase can be defined as
\begin{equation}
    \theta_i(t)=2\pi\frac{t-t_i^{(n)}}{t_i^{(n+1)}-t_i^{(n)}},\quad t\in\left[t_i^{(n)},t_i^{(n+1)}\right).
\end{equation}
The phase lag between two neurons is then
\begin{equation}
    \psi_{ij}=\theta_i(\mb{X}_i)-\theta_j(\mb{X}_j),
\end{equation}
and at a stable phase lag we obtain $\psi_{ij}=\omega_c(t_j^{(n)}-t_i^{(n)})$ for $\omega_c=2\pi/T_c$, where $T_c$ is the period of the stable coupled configuration. Numerically, $\psi_{ij}$ is wrapped to $[-\pi,\pi)$.

\begin{figure*}
    \centering
    \includegraphics[width=1.0\linewidth]{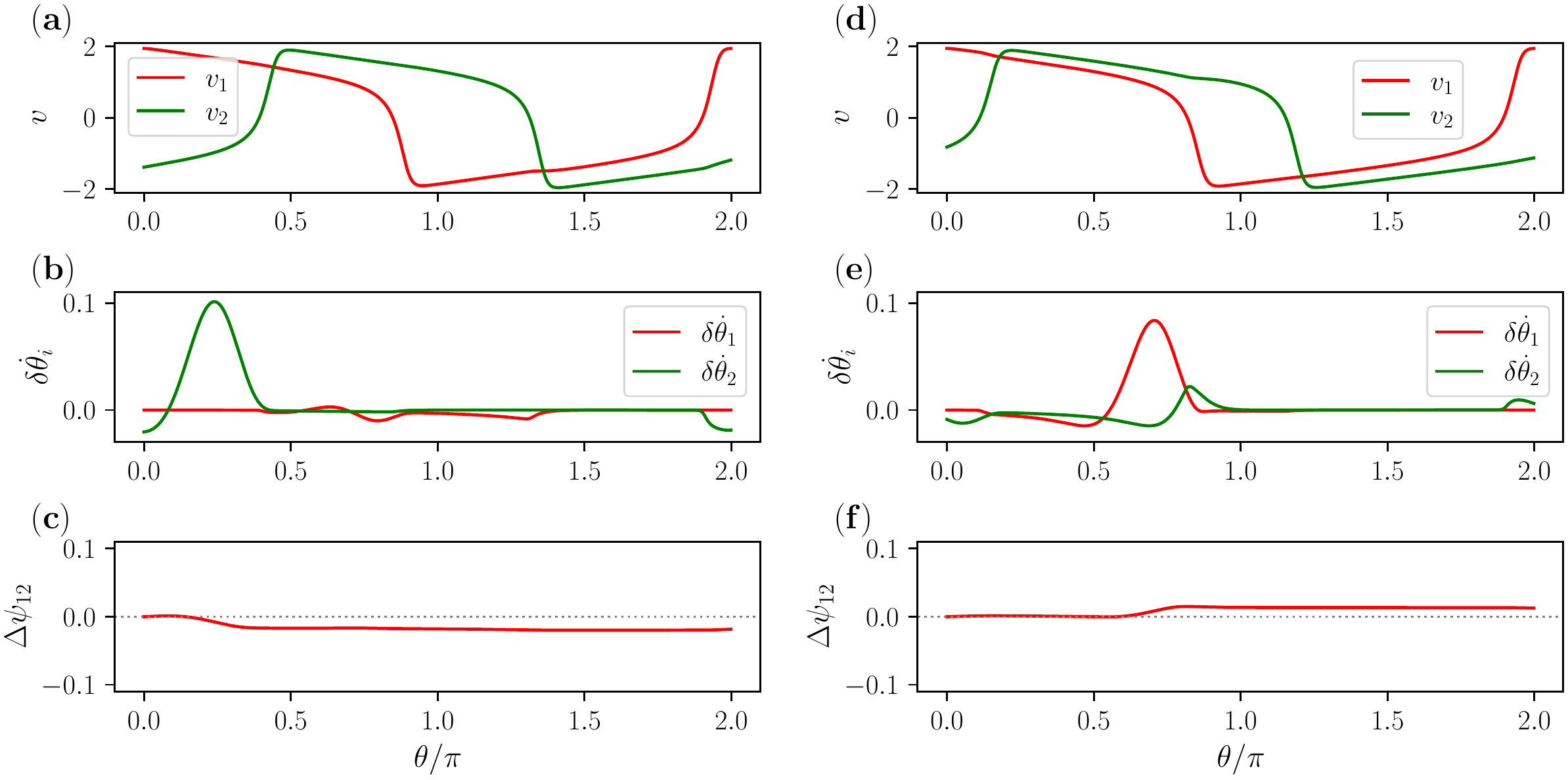}
    \caption{Basic synchrony- and antiphase-selecting attractors of the two-oscillator FHN system. (a), (b), and (c) are the synchrony-selecting case, where the only stable phase lag is $\psi^*=0$, and the neurons begin out of phase, $\psi\approx \pi$. (a) shows the voltage variables $v_1,v_2$ over one period of $v_1$, and (b) shows the perturbation $\delta\dot\theta_1$ and $\delta\dot\theta_2$. The theory predicts that the phase lag will roll downward on $U(\psi)$ toward zero, accumulating negative phase lag corrections, which is observed in (c). Similarly in (d), (e), and (f), we have the simplest antiphase-selecting case, with stable lag $\psi^*=\pi$. The neurons begin at $\psi\approx 0^+$, and roll upwards along $U(\psi)$ toward antiphase by accumulating positive phase corrections, shown in (f).}
    \label{fig:sync and antiphase}
\end{figure*}

One of the main predictions of the one-dimensional pair potential is the relaxation dynamics of a pair of neurons. For a pair of coupled neurons, we have
\begin{equation}
    \dot\theta_i = \omega_i + \sum_j A_{ij}\textbf{Z}_i(\theta_i)\cdot \textbf{P}_{ij} + \mathcal{O}(g^2),
\end{equation}
so the perturbation to $\dot\theta$ to first order in $g$ is
\begin{equation}
\delta\dot\theta_i = Z_v(\theta_i)I^{\rm chem}_i.
\end{equation}
Therefore,
\begin{equation}
\Delta\theta_i(t_a,t_b) =\int_{t_a}^{t_b} Z_v(\theta_i)I^{\rm chem}_i \dd{t},
\end{equation}
so
\begin{equation}
\Delta\psi_{ij}(t_a,t_b) = \int_{t_a}^{t_b} [Z_v(\theta_i)I^{\rm chem}_i - Z_v(\theta_j)I^{\rm chem}_j]\dd{t}.
\end{equation}
We can thus observe how the phase lag changes over the limit cycle, with $\Delta\theta_i$ showing how the phase of each unit is affected, and $\Delta\psi_{ij}$ showing the change to the accumulated phase lag. 

First, we will investigate the two cases of coupling where finite-coupling corrections vanish: zero-delay synchrony-selecting and antiphase-selecting coupling, given by $(E_{\rm syn},\tau)=(1.0,0.0)$ and $(E_{\rm syn},\tau) = (-1.0, 0.0)$, respectively. The antiphase case most effectively mirrors the antiphase oscillators considered in Paper I, while the synchronous case shows how the neurons re-phase when their current phase lag is larger than the stable lag.

\begin{figure*}
    \centering
    \includegraphics[width=1.0\linewidth]{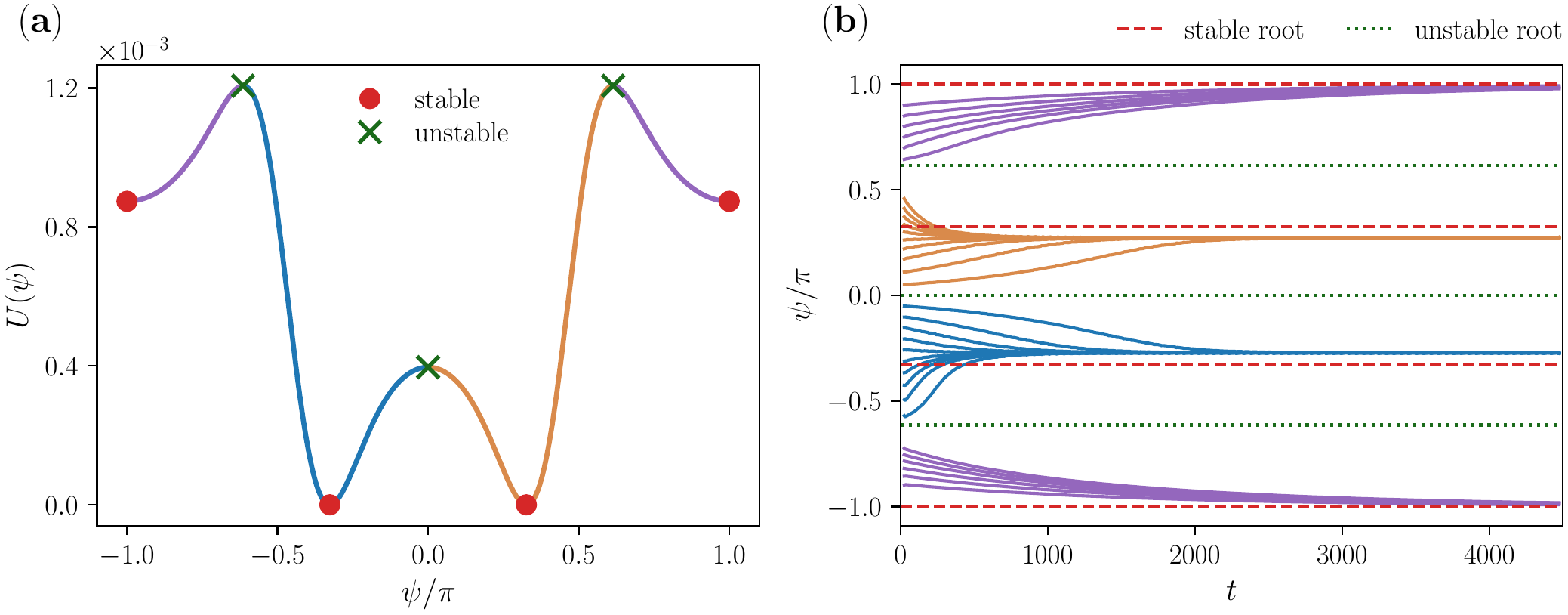}
    \caption{Multistable relaxation test for $(E_{\rm syn},\tau)=(-0.5,10.0)$. (a) The basins are colored according to the theoretical basin boundaries: the maxima of $U(\psi)$. (b) An initial phase lag sweep is run and plotted against the predicted stable lags and basin boundaries from $U(\psi)$ in (a). It is noted that the achieved stable lags of the neurons do not precisely correspond to the predictions because $U(\psi)$ is computed from the first-order theory, and $\mathcal{O}(g^2)$ corrections change the location of the preferred lag for the coupled system.}
    \label{fig:basin coloring and init phase}
\end{figure*}

We begin with the synchrony-selecting case. For $(E_{\rm syn},\tau) = (1.0,0.0)$, the only stable phase lag is $\psi^*=0$. Suppose our initial state is $\psi_{ij}\approx \pi>0$. A positive phase lag indicates that neuron $i$ is spiking first, which we will denote neuron 1. By the structure of $U(\psi)$ for this case, the phase lag should roll from $\pi\to 0$; that is, accumulating negative corrections. A negative perturbation to the phase lag $\psi_{12}$ indicates $\Delta\theta_2 > \Delta\theta_1$, or 
\begin{equation}
\delta\dot\theta_2 > \delta\dot\theta_1,
\end{equation}
so the lagging neuron is advanced. In Fig.~\ref{fig:sync and antiphase}(a), (b), (c), an oscillator with $\psi_{ij}\approx \pi$ rolls downward on $U(\psi)$ towards $\psi_0^*=0$. Figure~\ref{fig:sync and antiphase}(a) shows the voltage variables $v_1,v_2$ over one period as defined by the time between successive $v_1$ spikes. In Fig.~\ref{fig:sync and antiphase}(b), we see that
\begin{equation}
    \begin{split}
    \Delta\theta_1(0,T) = \int_0^T Z_v(\theta_1)I^{\rm chem}_1 \dd{t} \approx  0, \\ \Delta\theta_2(0,T) = \int_0^T Z_v(\theta_2)I^{\rm chem}_2 \dd{t} > 0.
    \end{split}
\end{equation}
The period of neuron 1 stays approximately constant, while the period of neuron 2 is shortened. As further evidenced by Fig~\ref{fig:sync and antiphase}(c), which shows $\Delta\psi_{12}(t) = \Delta\theta_1(0,t)-\Delta\theta_2(0,t)$, the accumulated phase lag over the period is negative, $\Delta\psi_{ij}(0,T) < 0$, and the phase lag rolls down $U(\psi)$ towards zero. 

The antiphase-selecting case $(E_{\rm syn},\tau)=(-1.0,0.0)$ is the opposing case, where the only stable phase lag is $\psi^* = \pi$. Again, the neurons begin with a phase lag near zero but positive, $\psi_{ij}\approx 0^+$, so neuron $i$ is spiking first, which we will denote neuron 1. The form of $U(\psi)$ predicts that $\psi$ rolls from $0^+\to \pi$, accumulating positive phase corrections.

Figures~\ref{fig:sync and antiphase}(d), (e), and (f) show this in simulation. $\delta\dot\theta_1$ has a large positive spike when $v_1$ is on its downward trajectory toward the quiescent state, while $\delta\dot\theta_2$ remains mostly still. The accumulated phase lag $\Delta\psi_{ij}(0,T)$ is positive, and $\psi_{ij}$ rolls from $0^+\to \pi$. 

Aside from the simple synchrony- and antiphase-selecting coupling, $U(\psi)$ predicts various multistable timing landscapes for different values of $E_{\rm syn}$ and $\tau$. The local minima of $U(\psi)$ define the set of stable phase lags $\psi^*$ for the coupled neurons, while the maxima are the basin boundaries. Schematically, the basins are expected to be as colored in Fig.~\ref{fig:basin coloring and init phase}(a).

To validate the general structure of $U(\psi)$, an initial phase sweep was conducted as shown in Fig.~\ref{fig:basin coloring and init phase}(b). Since this landscape has stable lags that are not $0$ or $\pi$, a finite-coupling correction---in this case, a finite-$g$ correction---was expected. Indeed, across the landscape, the phase lags settled near, but not on, the predicted phase lags. 

\begin{figure}[b]
    \centering
    \includegraphics[width=1.0\linewidth]{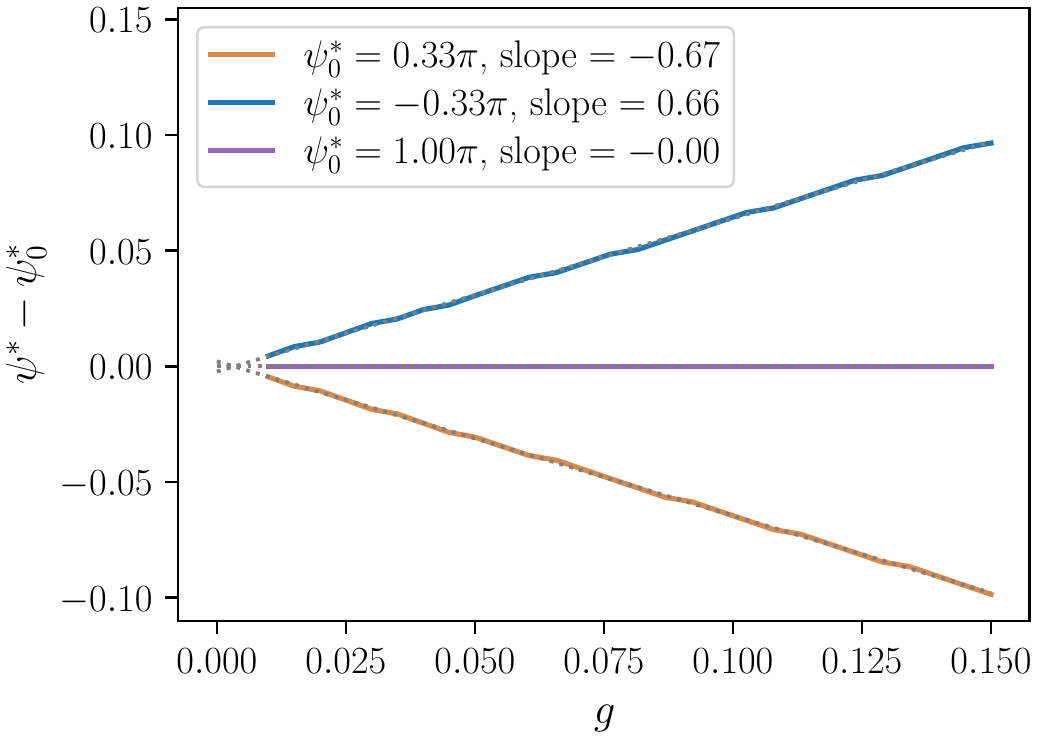}
    \caption{Due to finite-$g$ corrections, the difference between the first-order predicted stable phase lag $\psi_0^*$ and the achieved stable phase lag $\psi^*$ grows as $g$ increases. Shown are the results for $\psi^*-\psi_0^*$ vs $g$ for $(E_{\rm syn},\tau) = (-0.5, 10.0)$. By the expansion of $\psi^*$ in powers of $g$, it is expected that the correction approaches zero as $g\to 0$. Indeed, this is true for both the positive and negative root in this case, with symmetry enforcing that the shifts are equal and opposite.}
    \label{fig:phase lag correction}
\end{figure}

To further validate the finite-$g$ correction, a sweep of $g$ was run for $(E_{\rm syn},\tau) = (-0.5, 10.0)$, whose first order roots form the set $\{-0.33\pi , 0.33\pi,\pi\}$ for $g=0.1$. For each value of $g$, the phase lag was allowed to settle over a 6000 time-step run, and the achieved lag was calculated as the median lag over the last 1000 steps. This was compared to the first-order calculation, and the results are shown in Fig.~\ref{fig:phase lag correction}. The difference from $\psi_0^*$ linearly approaches zero for both roots, with symmetry enforcing that the shift be equal and opposite for the positive and negative root. 

As we move to geometries where frustration arises, it becomes necessary to quantify the circular distance of a lag from its preferred state. In order to do this accurately, we can define a calibrated stable lag set. The set of stable lags predicted by the first-order theory is
\begin{equation}
    \mathcal{S}_0 = \{ \psi_0^*\in [-\pi,\pi) : G^{(1)}(\psi_0^*)=0, G^{(1)\prime}(\psi_0^*) < 0\}
\end{equation}
Letting
\begin{equation}
    F_g(\psi) = gG^{(1)}(\psi) + g^2G^{(2)}(\psi) + \cdots,
\end{equation}
we can similarly define
\begin{equation}
    \mathcal{S}_g = \{ \psi^* \in [-\pi,\pi) : F_g(\psi^*)=0, F'_g(\psi^*) < 0\},
\end{equation}
which is the finite-coupling stable-lag set obtained numerically from full neuron-pair simulations. Following the bond-level frustration diagnostic introduced in Paper~I~\cite{paper1}, we generalize the single-preference cost to the finite-coupling set $\mathcal{S}_g$ by defining
\begin{equation}\label{eq:bond-frustcost}
    f_{ij}^{\mathcal{S}_g} = \min_{\psi^*\in \mathcal{S}_g} \frac{1}{2}[1-\cos(\psi_{ij} - \psi^*)].
\end{equation}
For a single preferred lag, this reduces to the frustration cost of Paper~I. When several stable lags coexist, it measures the circular distance to the nearest stable pairwise preference. With this, we can accurately describe frustration in the triangle configuration, where the preferred stable lags may not be achieved in all three neuron bonds simultaneously.

\subsubsection{Triangular motifs and timing frustration}
\label{subsec:fhn_triangle}

The frustrated configuration for the coupled FHN neurons is the triangle. Three FHN neurons are coupled with an adjacency matrix
\begin{equation}
    A_\triangle = \begin{pmatrix}
        0 & 1 & 1 \\
        1 & 0 & 1 \\
        1 & 1 & 0
    \end{pmatrix}.
\end{equation}

Frustration arises because each phase lag $\psi_{ij}$ cannot settle into its preferred state given the constraints of the system. The phase lags around any closed cycle must sum to zero modulo $2\pi$~\cite{manik2017cycle}. On the triangle, this gives
\begin{equation}\label{eq:phase lags equiv 0 requirement}
    \sum_{\ev{ij}} \psi_{ij} = (\theta_i-\theta_j) + (\theta_j - \theta_k) + (\theta_k-\theta_i) \equiv   0\pmod{2\pi},
\end{equation}
but if, for example, the preferred phase lag is antiphase, $\psi_0^*=\pi$, then
\begin{equation}
    \sum_{\ev{ij}}\psi_0^* = 3\pi \not\equiv 0\pmod{2\pi},
\end{equation}
so the state $\psi_{ij}=\pi$ for all $ij$ is not possible. Depending on the preferred phase lags of the unfrustrated system, the phases may become stationary without satisfying the bond's preference. This constitutes geometrical frustration. The minimal oscillators of Paper I always evolved into a static frustrated state; in contrast, because of the even part of $H(\psi)$ shifting the dynamics of $\dot\psi$ for lags that are neither $0$ nor $\pi$, both stable and oscillatory frustrated states exist for the considered neuronal systems. In these cases, it becomes necessary to distinguish between the oscillators' response to frustration and the failure of the odd theory to fully describe the phase lags' movement.

Imposing the constraint $\sum_{\ev{ij}}\psi_{ij}\equiv 0\pmod{2\pi}$, the two remaining degrees of freedom can be parametrized as
\begin{equation}
    x=\psi_{ki},\quad y=\psi_{jk},
\end{equation}
which forces $\psi_{ij}=-(x+y)$. This gives the following form for the odd interaction landscape:
\begin{equation}\label{eq:E_triangle U}
    E_\triangle(x,y)=U(x)+U(y)+U(x+y),
\end{equation}
where we used the fact that $U(-(x+y))=U(x+y)$ since $U(\psi)$ is even.

Because the contribution from $H_e$ to $\dot\psi$ can cause the phase lags to move against the gradient flow, the minima of $E_\triangle$ only describe stationary state phase lags insofar as the dynamics obey $\nabla E_\triangle$. The minima of $E_\triangle$ are simply the points $(x,y)$ at which $E'(x,y)=0$. These are points at which
\begin{equation}
    \begin{split}
        \frac{\partial E_\triangle}{\partial x} &= U'(x)+U'(x+y)=0,\\\\
        \frac{\partial E_\triangle}{\partial y} &= U'(y)+U'(x+y)=0.
    \end{split}
\end{equation}
This gives the coordinates of a critical point of $E_\triangle$:
\begin{equation}\label{eq:critical point energy}
\begin{split}
    U'(x)&=U'(y)=-U'(x+y) \\ &\qquad\iff G(x)=G(y)=G(-(x+y)).
\end{split}
\end{equation}
Intuitively, this is when the ``forces'' on each phase lag are balanced. 

In cases with one basin of attraction, like $(E_{\rmn{syn}},\tau)=(-1.0,0.0)$, these points $(x,y)$ and the corresponding phases can be characterized by a ground-state manifold; that is, by a group structure on which the energy is minimized. For more complicated, multistable configurations, the set of solutions to Eq.~\eqref{eq:critical point energy} grows; moreover, we begin to see failures in the odd-only theory to describe the dynamics. In these cases, the phase lags do not relax into minimal energy states, and the concept of a ground state is less clear.

Nonetheless, $E_\triangle(x,y)$ still contains useful structure. Because it is built on phase lags $x$ and $y$, which are invariant under a global shift $\theta_i\to \theta_i+\Phi$ for $\Phi\in \R$ corresponding to the neurons traversing their phase map, the set of minima of $E_\triangle(x,y)$ must reflect the full minimum energy set without the global phase. If $\calG_\triangle$ is the ground-state manifold for the three phases on the triangle, we expect
\begin{equation}\label{eq:E_triangle_G_mod_U(1)}
    \argmin_{(x,y)}(E_\triangle(x,y))\cong \mathcal{G}_\triangle/U(1).
\end{equation}

\begin{figure}
    \centering
    \includegraphics[width=\linewidth]{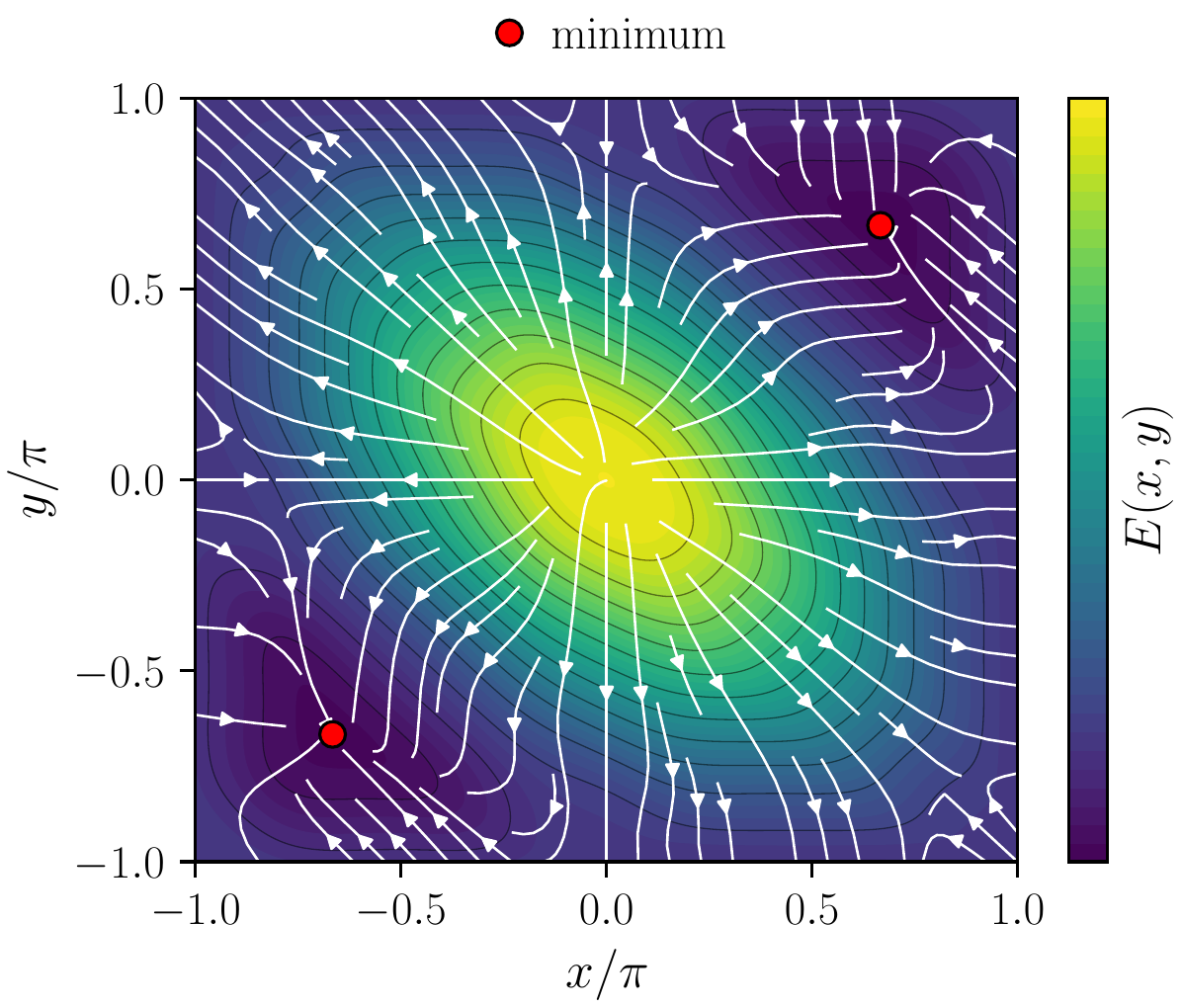}
    \caption{The energy landscape $E_\triangle(x,y)$ for $(E_{\rmn{syn}},\tau)=(-1.0,0.0)$, the antiphase-selecting case, using only the odd part of $H$. The red dots show stable roots, and the arrows mark the direction of the true flow. Here, the even part of $H$ is small $(\rho=0.52$ from Table~\ref{tab:rho values for H}), so the true flow and the gradient flow closely coincide. The two minima at $(x,y) \approx (\pm2\pi/3,\pm2\pi/3)$ mark the stable ground states that were derived. The ground-state manifold $\mathcal{G}_\triangle$ is isomorphic to $\Z_2\times U(1)$, and $E_\triangle(x,y)$ shows $\mathcal{G}_\triangle$ without the $U(1)$. The $(x,y)\to (-x,-y)$ symmetry reflects the remaining $\Z_2$.}
    \label{fig:antiphase energy landscape}
\end{figure}

As a representative example, we can consider the antiphase case $(E_{\rmn{syn}},\tau)=(-1.0,0.0)$. We consider this case both because it most directly mirrors the minimal phase oscillators and because it can be described well by a gradient flow on $E_\triangle$. (Quantitative evidence that this case can be described by a gradient flow will be discussed shortly.) Assuming that the odd-only theory fully describes the dynamics, the phase lags will move downhill on the energy landscape until Eq.~\eqref{eq:critical point energy} is satisfied. This occurs when the phase lags are equally separated, $\psi_{ij}=\psi_{jk}=\psi_{ki}=\pm 2\pi/3$. The plus-minus represents a discrete choice: the minimal energy manifold $\calG_\triangle$ can be split into $\calG_\triangle = \calG_+\cup\calG_-$, where $\calG_\sigma$ is the three-tuple of phase lags $(\psi_{ij},\psi_{jk},\psi_{ki})$ satisfying
\begin{equation}
    \calG_\sigma = \left\{ \left(\Phi+\sigma\frac{2\pi}{3},\Phi-\sigma\frac{2\pi}{3},\Phi\right)\mathrm{mod}\ 2\pi: \Phi\in [0,2\pi)\right\},
\end{equation}
for $\sigma=\pm 1$. Each $\calG_\sigma$ is a continuous circle, while the choice between plus and minus is a $\Z_2$ symmetry. Therefore,
\begin{equation}
    \calG_\triangle \cong U(1)\times \Z_2.
\end{equation}
Appealing to Eq.~\eqref{eq:E_triangle_G_mod_U(1)}, we expect $E_\triangle(x,y)$ for $(E_{\rmn{syn}},\tau)=(-1.0,0.0)$ to maintain $(U(1)\times \Z_2)/U(1)\cong \Z_2$ symmetry. Indeed, as shown in Fig.~\ref{fig:antiphase energy landscape}, the invariance under $(x,y)\to (-x,-y)$ reflects the $\Z_2$.

\begin{figure}[b]
    \centering
    \includegraphics[width=1.0\linewidth]{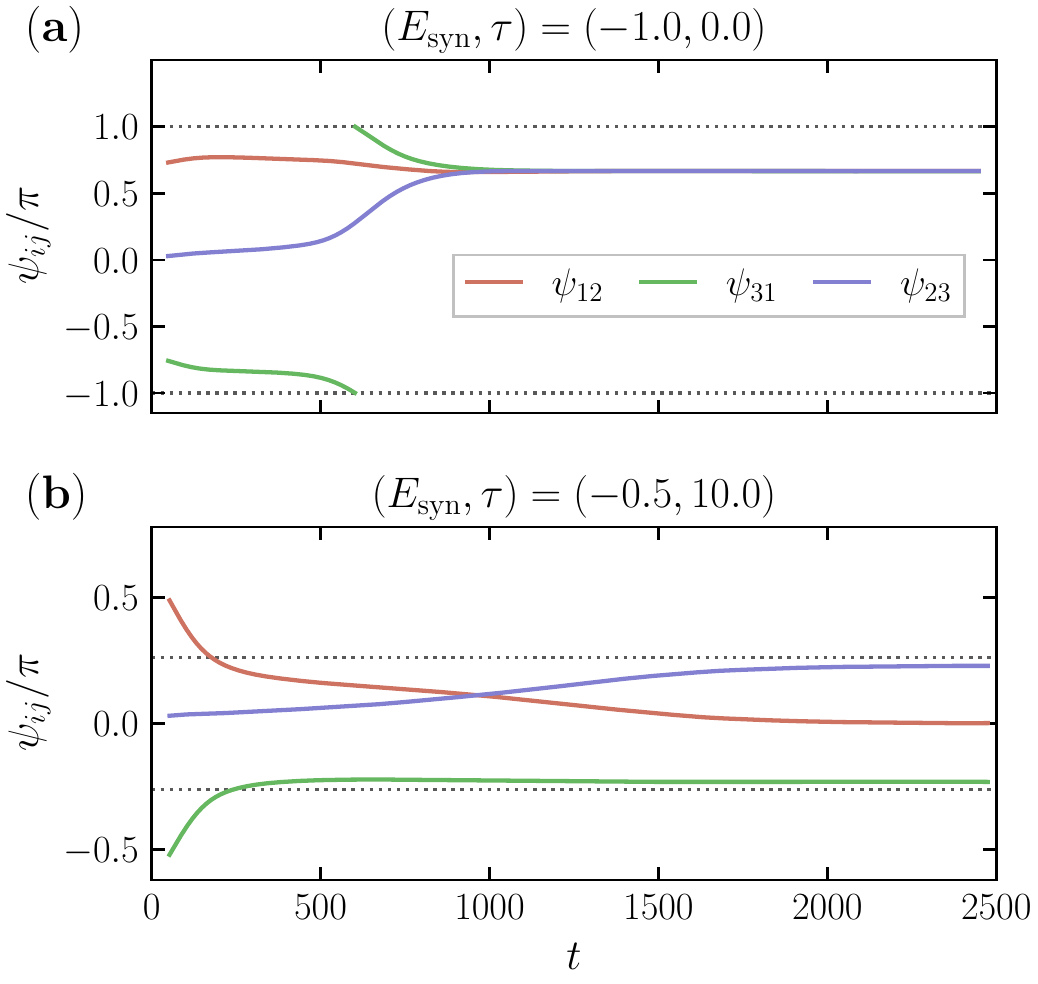}
    \caption{Examples of unstable cluster state behavior in frustrated FHN neurons. The solid lines are the indicated phase lags, while the dotted lines are the two-oscillator calibrated stable phase lags. (a) shows that the simple antiphase-selecting coupling prefers to split frustration equally among all bonds, analogous to the oscillators described in Paper I. (b) depicts a preferred chirality, where the even part of $H$ induces an instability to $\psi_{23}=0$.}
    \label{fig:unstable sync state}
\end{figure}

Since the antiphase coupling only has one stable lag and each bond is at the same phase lag, the stable state can be characterized as distributing frustration cost equally over all the bonds. Our set of stable states is $\mathcal{S}=\mathcal{S}_g=\{\pi\}$, so
\begin{equation}
    f_{ij}^{\mathcal{S}_g} =  \frac{1}{2}[1-\cos(\psi_{ij}-\pi)].
\end{equation}
At $\psi_{ij}=\psi_{jk}=\psi_{ki}=2\pi/3$, each bond has the same frustration cost
\begin{equation}
    f_{ij}^{\mathcal{S}_g}=\frac{1}{2}[1-\cos(2\pi/3-\pi)]=\frac{1}{4}.
\end{equation}
All of the above behaviors are observed in simulation. Figure~\ref{fig:unstable sync state}(a) depicts how the lags move quickly towards $2\pi/3$ and become stationary.

This property of equally distributing frustration cost is not ubiquitous. As the timing landscapes become multistable and the effective interaction $H$ becomes more complicated, several competing effects begin to affect the flow. First is the second-order correction to the phase lags, which affects the accuracy of the frustration cost metric. However, this effect is mitigated by calibrating the stable lag set $\mathcal{S}_g$ through simulations of the pair dynamics and can largely be ignored. Second is the contribution from the even part of $H$, $H_e$. Lags that are predicted stable by the odd theory can have the sign of their Lyapunov exponent flipped when $H_e$ is included, which gives instability to a lag that was predicted to be stable. Third is geometrical frustration. A lag may move away from its stable value because of forces across the geometry. In general, one must be careful to separate these effects.

To begin to separate geometrical frustration and from even-$H$ contributions on frustrated geometries, we can define a metric in the following way. As described in Sec.~\ref{sec:effective_interaction}, a neuron's frequency $\dot\theta$ is influenced by the even part of $H$ as
\begin{equation}
    \dot\theta_i = \omega_i - \sum_j H_o(\psi_{ij}) + \sum_j H_e(\psi_{ij}),
\end{equation}
where the two contributions from $H_e$ cancel in the pair case but do not cancel in the triangle case. How much $\dot\theta$ is affected by $H_e$ depends on the extent to which $H$ is an even function. This in turn affects the construction of $G$, $U$, and $E_\triangle$. Quantifying the contribution from $H_e$ could predict the extent to which a parameter set $(E_{\rmn{syn}},\tau)$ can be described by a gradient flow $\nabla E_\triangle$. Define $\|H\|$ to be the de-meaned average over the phase cycle
\begin{equation}
    \|H\|=\sqrt{\frac{1}{2\pi}\int_0^{2\pi} \bigl(H(\psi)-\langle H(\psi)\rangle\bigr)^2 \dd{\psi}},
\end{equation}
where we square the function to ensure the odd integral is nonzero. The mean is removed because a constant shift in $H$ shifts every phase at the same rate; it does not affect the phase lags. Moreover, the shift in $H$ only contributes to $H_e$, and would inflate the ratio
\begin{equation}\label{eq:rho}
    \rho = \frac{\|H_e\|}{\|H_o\|},
\end{equation}
which we define to determine the relative dominance of $H_e$ vs $H_o$. A larger value of $\rho$ indicates dominance of the even part of $H$ and an inability for the system to be described by the energy landscape $E_\triangle$. For the given $(E_\mathrm{syn},\tau)$ pairs from Fig.~\ref{fig:fhn_HGU_examples}, the $\rho$ values are given in Table~\ref{tab:rho values for H}. While $\rho$ is not an absolute metric, we can put it in the context of the $\dot\xi = (\dot{x},\dot{y})$ flow from Eq.~\eqref{eq:xy flow}:
\begin{equation}
    \dot\xi = -\frac{1}{2}\mathsf{M}\mathsf{M}^T\nabla_\xi [E_\triangle(x,y)]+\mathsf{M}\mb{e},
\end{equation}
where $\mb{e}$ is a vector consisting of the even parts of $H$. The predictions from the odd-only theory use the first term; larger values of $\mb{e}$ would cause larger deviations in $\dot\xi$. 

\begin{table}[tbp]
    \centering
    \caption{\label{tab:rho values for H} Approximate $\rho=\|H_e\|/\|H_o\|$ values for various $(E_\mathrm{syn},\tau)$ pairs. The larger values of $\rho$ correspond to a dominance of $H_\mathrm{even}$ in the decomposition of the effective interaction $H$. For larger $\rho$ values, we expect to see a failure of $E_\triangle$ to describe the landscape.}
    \begin{ruledtabular}
    \begin{tabular}{cc}
        $(E_\mathrm{syn},\tau)$ & $\rho$ \\
    \hline
        $(1.0,0.0)$ & 0.40 \\
        $(-1.0,0.0)$ & 0.52 \\
        $(-0.1,5.0)$ & 1.08 \\
        $(-0.5,10.0)$ & 3.55 \\
        $(-0.08,0.0)$ & 1.17 \\
    \end{tabular}
    \end{ruledtabular}
\end{table}

\begin{figure}[tbp]
    \centering
    \includegraphics[width=1.0\linewidth]{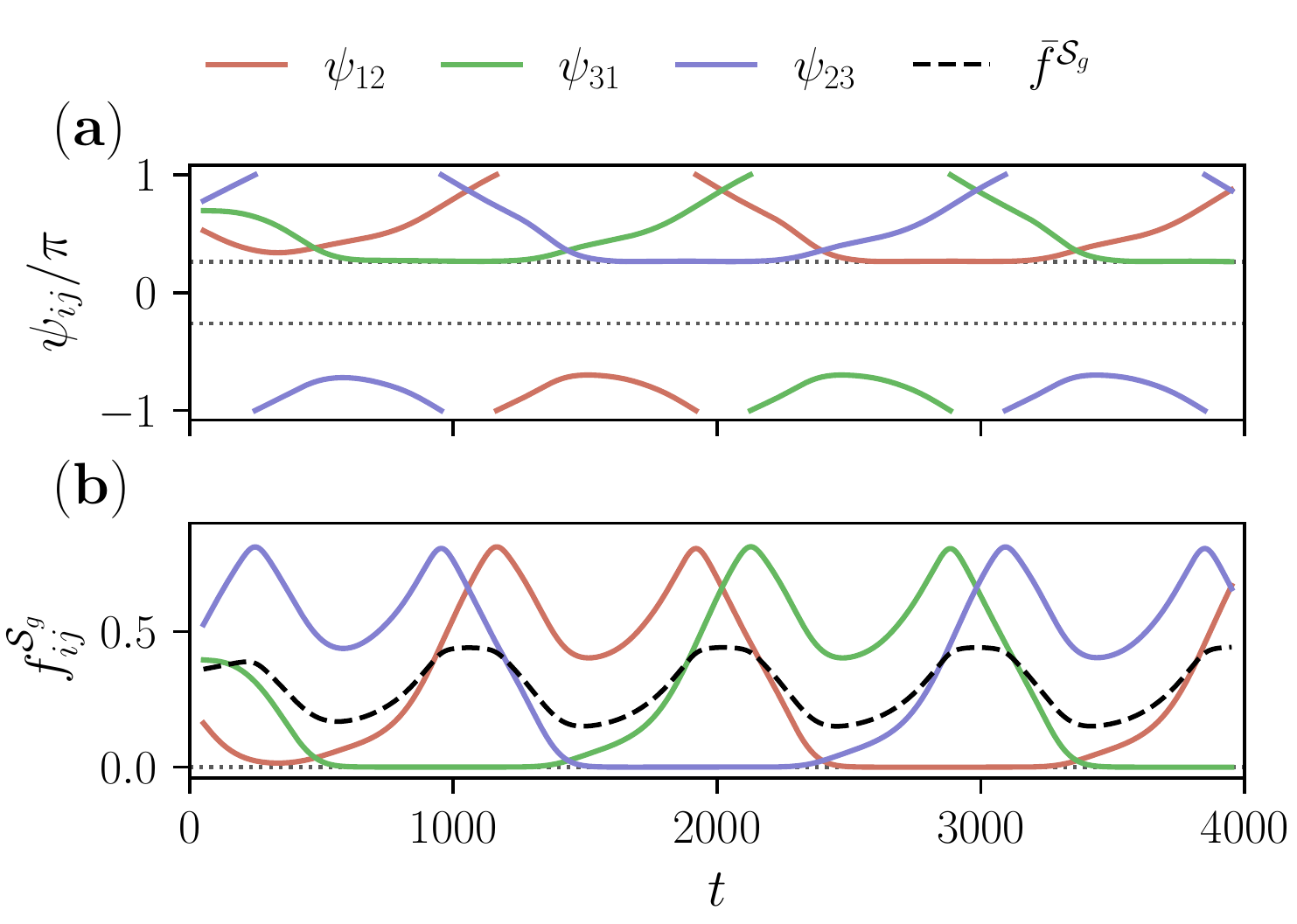}
    \caption{The phase lags and frustration for the rotational state of $(E_{\rmn{syn}},\tau)=(-0.5,10.0)$. (a) shows the phase lags over time, with the dotted line indicating the two-oscillator calibrated stable phase lag, and (b) shows the resulting frustration bond cost in each bond. Instead of settling to a minimally frustrated state, the phase lags climb uphill on the energy landscape $E_\triangle$, switching which bond carries the largest proportion of the frustration cost of the triangle.}
    \label{fig:frustration bobbing}
\end{figure}

\begin{figure}[tbp]
    \centering
    \includegraphics[width=1.0\linewidth]{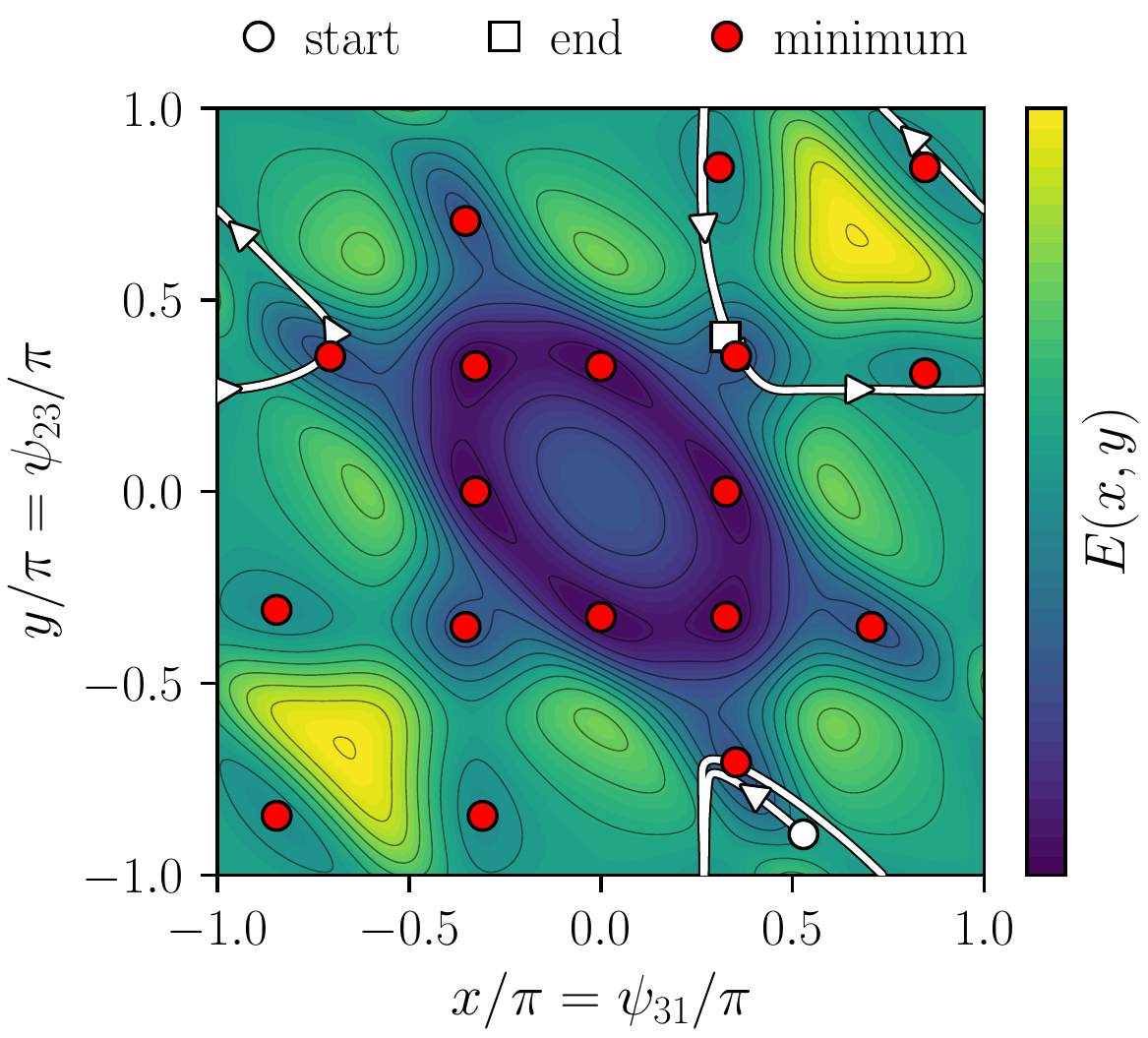}
    \caption{The $E_\triangle(x,y)$ landscape for $(E_{\rmn{syn}},\tau)=(-0.5,10.0)$ with the phase lag trajectory for the rotational state depicted. Although the initial state is near a minimum of $E_\triangle(x,y)$, the phase lag moves away and begins to rotate through the landscape indefinitely.}
    \label{fig:frustration oscillation landscape}
\end{figure}

Of the values in Table~\ref{tab:rho values for H}, the most likely candidate to exhibit behavior against predictions is $(E_{\rmn{syn}},\tau)=(-0.5,10.0)$, where the de-meaned average of $H_e$ is $3.55$ times larger than that of $H_o$. Indeed, this system largely does not obey a gradient flow. Shown in Fig.~\ref{fig:frustration bobbing} is one of these states: the phase lags take turns approaching their preferred state before being displaced. Instead of approaching a minimally frustrated state, the frustration oscillates. Figure~\ref{fig:frustration oscillation landscape} shows the odd interaction landscape $E_\triangle(x,y)$ for this case, with the trajectory of the state shown. Because it seems to ``rotate'' through the landscape, we will denote it a rotational state. Through this view it becomes clear that the lag is not obeying the gradient flow $\nabla E_\triangle$.

The even part of the interaction can alter phase locking in a three-cell network, as Chartrand et al. demonstrated by showing that it can eliminate a phase-locked fixed point~\cite{chartrand2019synchronization}. In Fig.~\ref{fig:frustration oscillation landscape}, the trajectory continues to move through the odd-interaction landscape as the bond frustration oscillates. As the phase lags approach a minimum of $E_\triangle$, the gradient term in $\dot{\xi}$ becomes small, and the contribution from the even part of $H$ can dominate. This pulls the phase lag away from its stable state until the forces reverse.

Another possible attractor is a ``cluster'' state, where two neurons cluster into a zero phase lag state, leaving the other two lags to take up equal and opposite positions in order to maintain $\sum\psi\equiv 0\pmod{2\pi}$, shown in Fig.~\ref{fig:unstable sync state}(b). Also evidenced in Fig.~\ref{fig:unstable sync state}(b) is a preferred chirality of the cluster state on the triangle. By looking at Fig.~\ref{fig:frustration oscillation landscape}, we can see that cluster states (states such that $x=0$, $y=0$, or $x+y=0$) are predicted by the odd theory; however, the chirality selection is not. To begin to dissect this problem, let us consider the description using the odd parts of $H$.

\begin{figure}[tbp]
    \centering
    \includegraphics[width=\linewidth]{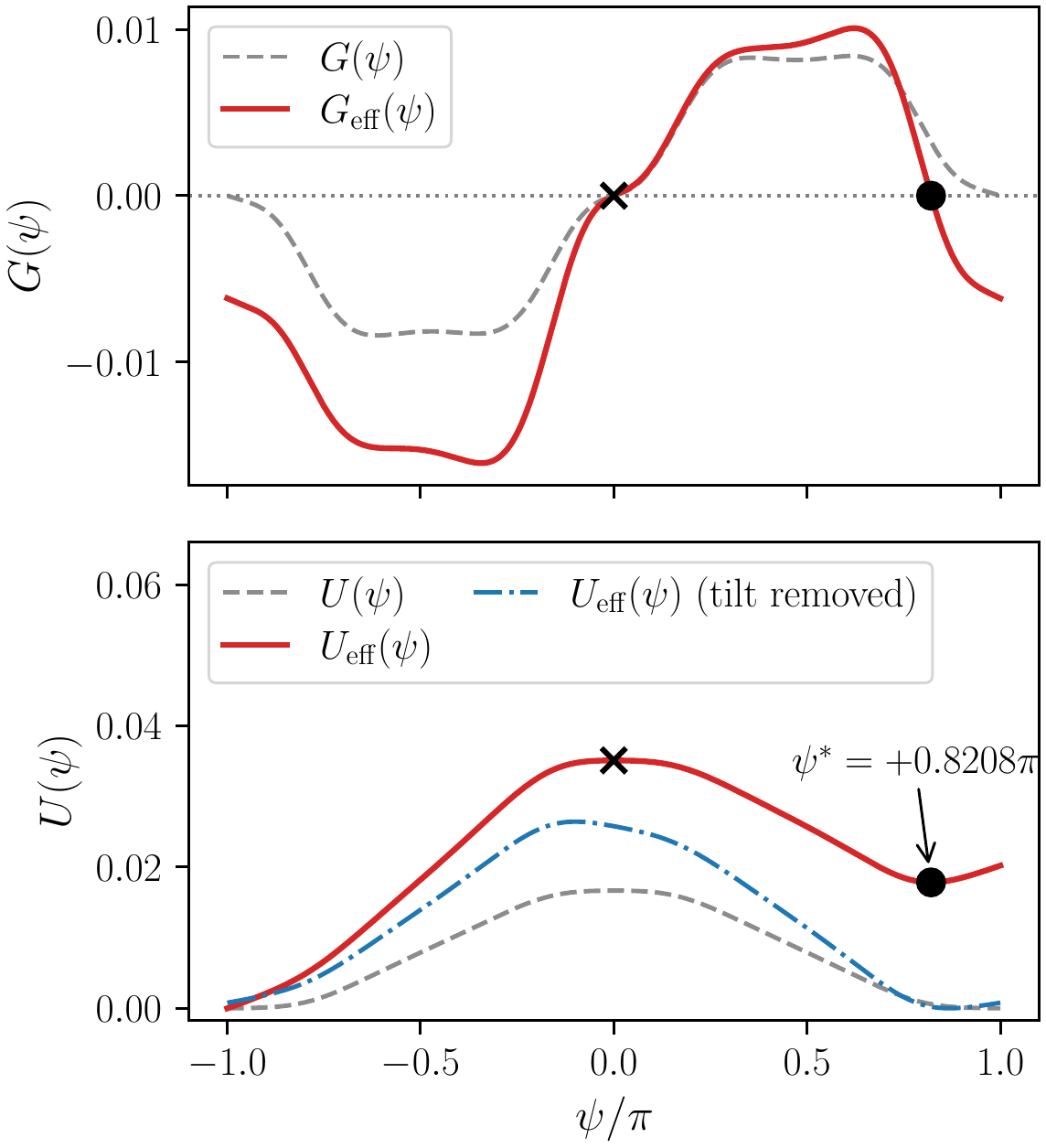}
    \caption{Effective homogeneous pair flow $G_\mathrm{eff}(\psi)$ and pair potential $U_\mathrm{eff}(\psi)$ for $(E_\mathrm{syn},\tau)=(-1.0,0.0)$, the antiphase-selecting coupling case. The first-order theory predicts a stable lag at $\psi^*=0.82\pi$, which is observed in simulation with a finite-$g$ correction as outlined in Sec.~\ref{subsec:fhn_two}.}
    \label{fig:effective pair flow and potential}
\end{figure}

Assuming the system is in a cluster state, either because it was initialized that way or because $\psi=0$ is an attractor on the triangle, the problem reduces to a two-oscillator problem with an effective homogeneous pair flow $G_{\rmn{eff}}(\psi)$. Suppose two neurons are clustered, $\theta_1=\theta_2=\theta_c$, so $|\psi_{3c}|=|\theta_3-\theta_c|$ for the phase lag between neuron 3 and either of the other neurons. Then, using $\dot\theta_i = \omega + \sum_j H(\theta_j-\theta_i)$
\begin{equation}
    \begin{split}
    \dot\theta_c &= \omega + H(0) + H(\psi_{3c}) \\
    \dot\theta_3 &=\omega + 2H(-\psi_{3c}),
    \end{split}
\end{equation}
so we can define an effective homogeneous pair flow $G_\mathrm{eff}$:
\begin{equation}
    \dot\psi_{3c} = 2H(-\psi_{3c}) - H(\psi_{3c}) - H(0)\equiv G_{\rmn{eff}}(\psi_{3c}).
\end{equation}
We can also construct an effective cluster potential
\begin{equation}\label{eq:effective_cluster_potential}
    U_{\rmn{eff}}(\psi) = -\int^\psi G_{\rmn{eff}}(\psi')\dd{\psi'},
\end{equation}
which is then subject to the same finite-$g$ correction outlined in Sec.~\ref{sec:effective_interaction}. As an example, we will consider the antiphase case. Initializing on one of the unstable cluster states puts the system on an unstable maximum. Without perturbation, the system remains there, and we can build its effective potential. The effective cluster potential, shown in Fig.~\ref{fig:effective pair flow and potential}, predicts a stable lag of $0.82\pi$. In simulation, the nonzero lag settles to $\approx 0.80\pi$, which is due to the finite-$g$ correction. The pair potential obtains a tilt, although it maintains its stable minimum at $\psi^*$. This tilt is because $G_{\rmn{eff}}$ has a nonzero mean corresponding to the difference between the cluster frequency and the uncoupled neuron frequency. When integrating to obtain $U_{\rmn{eff}}$, this term integrates to a term that is linear in $\psi$. The effective potential still has a locally stable minimum as long as the periodic part dominates the frequency offset. For all of the given parameter pairs, $U_{\rmn{eff}}$ maintains at least one stable minimum. 

Even for pairs $(E_{\rmn{syn}},\tau)$ where synchrony is not a stable lag in the two-neuron case, placing the neurons on a triangle can induce stability of the cluster state. The odd theory yields a generic criterion for the stability of the cluster state, which can be further amended by including $H_e$. In the following, we treat it as the $y=0$ state. By the current naming conventions, this is $\psi_{23}=0$. Of course, this treatment is equivalent to the $x=0$ state or the $x+y=0$ state under renaming of neuron bonds. In all treatments of the cluster state, the two nonzero lags must mirror each other, since a zero phase lag causes the other two to be equal and opposite: $\psi_{ij}=0$ implies
\begin{equation}
    \psi_{jk}\equiv -\psi_{ki}\pmod{2\pi}.
\end{equation}

To begin, we have the simplified two-dimensional flow without contribution from $\mathsf{M}\mb{e}$:
\begin{equation}
    \dot\xi = -\frac{1}{2}\mathsf{M}\mathsf{M}^T\nabla_\xi(E_\triangle(x,y)).
\end{equation}
Differentiating to obtain the Jacobian of the two-dimensional system $J_{ij}=\partial \dot{\xi}_i/\partial \xi_j$, the Hessian emerges:
\begin{equation}\label{eq:jacobian hessian}
    \mathsf{J} = -\frac{1}{2}\mathsf{M}\mathsf{M}^T\mathsf{H},
\end{equation}
where $\mathsf{H}=\operatorname{Hess}(E_\triangle(x,y))$. At the fixed point $(x^*,0)$, the Lyapunov exponents are the eigenvalues of the Jacobian. Computing the Hessian directly, we can derive a relationship between the Lyapunov exponents and the derivatives of $U$. To begin,
\begin{equation}
    \mathsf{H} 
    =\begin{pmatrix}
        U''(x)+U''(x+y) & U''(x+y) \\
        U''(x+y) & U''(y)+U''(x+y)
    \end{pmatrix}.
\end{equation}
Next, suppose $y=0$ and the $x$ variable settles to its stable lag $x^*$ where $U'(x^*)=0$. Defining $\mathsf{H}^*=\operatorname{Hess}(E_\triangle(x^*,0))$
\begin{equation}
    \mathsf{H}^* = \begin{pmatrix}
        2U''(x^*) & U''(x^*) \\ 
        U''(x^*) & U''(x^*)+U''(0)
    \end{pmatrix}.
\end{equation}
Referring to Eq.~\eqref{eq:jacobian hessian}, evaluate the Jacobian at the fixed point:
\begin{equation}
    \begin{split}
    \mathsf{J}^* &= -\frac{1}{2}\begin{pmatrix}
        2 & -1 \\
        -1 & 2
    \end{pmatrix}\begin{pmatrix}
        2U''(x^*) & U''(x^*) \\
        U''(x^*) & U''(x^*) + U''(0)
    \end{pmatrix} \\
    &= \begin{pmatrix}
        -\frac{3}{2}U''(x^*) & \frac{1}{2}(U''(0)-U''(x^*)) \\
        0 & -\frac{1}{2}(U''(x^*) + 2U''(0))
    \end{pmatrix}.
    \end{split}
\end{equation}
The $(2,1)$ entry being zero indicates that the $y=0$ state is invariant under perturbations in $x$, which is expected. Perturbations can change the remaining phase lag while preserving the cluster, or they can separate the two neurons in the cluster~\cite{orosz2009designing}. The corresponding longitudinal and transverse growth rates are the diagonal entries of the upper-triangular Jacobian:
\begin{equation}\label{eq:cluster state lyap exponents}
    \lambda_\parallel = -\frac{3}{2}U''(x^*),\quad \lambda_\perp = -\frac{1}{2}(U''(x^*) + 2U''(0)).
\end{equation}
By the assumption that $x^*$ is a stable lag, we assume $U''(x^*)>0$ and therefore $\lambda_\parallel<0$. Thus, stability is encoded in whether or not $\lambda_\perp < 0$. This gives the condition
\begin{equation}\label{eq:sync_state_criterion}
    \begin{split}
        \lambda_\perp < 0 &\iff U''(x^*) + 2U''(0) > 0 \\
        &\iff G'(x^*) + 2G'(0) < 0,
    \end{split}
\end{equation}
where we use $G'=-U''$. Since, by assumption, $G'(x^*)<0$, the criterion only fails when $G'(0) > 0$; i.e., when the pair potential has an unstable maximum at zero. Clearly, if the two-oscillator state contains a stable minimum at zero, the cluster state is stable. Now we can see that the cluster state is stable on the triangle (in the odd-$H$ theory) if $G'(0)<-\frac{1}{2}G'(x^*)$. In this case, the restoring force at $x^*$ is stronger than the repulsion in the zero-lag bond, so the zero-lag state becomes stable. 

Notice that Eq.~\eqref{eq:sync_state_criterion} relies on $x^*$ through $G'(x^*)$. Since $G'$ is an even function, the criterion should be unaffected by $x^*\to -x^*$. The odd theory therefore predicts that, in the cluster state, both $x^*$ and $-x^*$ are stable roots; however, this is not observed in simulation. (Figure~\ref{fig:effective pair flow and potential} also does not show this symmetry. This is because $G_\mathrm{eff}(\psi)=2H(-\psi)-H(\psi)-H(0)$, which contains contributions from the even parts of $H$.) The following is a more direct route to the Lyapunov exponent that describes where the odd theory fails. Perturbing the cluster state by $\varepsilon$, $\theta_1=\theta_c+\eps/2$, $\theta_2=\theta_c-\eps/2$, and writing $\varphi=\theta_3-\theta_c$ as the remaining phase lag, we have, to first order in $\varepsilon$,
\begin{equation}
\begin{split}
    \dot\varepsilon &= G(\varepsilon) + H(\varphi - \varepsilon/2) - H(\varphi + \varepsilon/2) \\
    &\approx G'(0)\varepsilon - H'(\varphi)\varepsilon \\
    &= \left[G'(0)+\frac{1}{2}G'(\varphi) - H'_e(\varphi) \right]\varepsilon,
\end{split}
\end{equation}
where we use $H=H_e+H_o$ with $H_o=-G/2$ so $-H'=\frac{1}{2}G'-H_e'$. The term in the brackets satisfies the definition of the transverse Lyapunov exponent $\varepsilon(t)\sim e^{\lambda_\perp t}$, so
\begin{equation}\label{eq:lambda perp with H'_e}
    \lambda_\perp(\pm x^*) = G'(0)+\frac{1}{2}G'(x^*) \mp H'_e(x^*)
\end{equation}
because $G'$ is even and $H'_e$ is odd. 

The first two terms reproduce Eq.~\eqref{eq:sync_state_criterion}, but the third term is what leads to the failure of the odd theory to predict cluster stability. For example, for two stable phase lags $\pm x^*$, $G'(\pm x^*)+2G'(0)=\text{const.}$, but $H'_e(x^*)=-H'_e(-x^*)$. Therefore, in the full expansion, the transverse Lyapunov exponent differs at $\pm x^*$. 

This criterion can be tested against simulation, as we can find $x^*$ using the effective potential of the cluster state. For all five $(E_\mathrm{syn},\tau)$ pairs considered in Fig.~\ref{fig:fhn_HGU_examples}, the cluster potential predicted stable roots by the Eq.~\eqref{eq:sync_state_criterion} criterion, i.e. using the odd theory. Of those predicted-stable roots, instability arose from a sign flip in $\lambda_\perp$ from adding $H'_e$. Including $H'_e$ successfully predicted cluster stability in all cases; however, the calculated $\lambda_\perp$ still differed from the measured one. Numerically, $\lambda_\perp$ was measured by fitting the exponential growth rate of $\delta(t)=\|(v_i-v_j,w_i-w_j)\|$, where neurons $i$ and $j$ are clustered, with an initial splitting of $\varepsilon=10^{-6}$. At $(E_{\rmn{syn}},\tau)=(-1.0,0.0)$, with the root of $G_\mathrm{eff}$ at $0.82\pi$, $\lambda_\perp$ in the odd theory is $-4.1\times 10^{-3}$, while including even-$H$ corrections flips it to $2.0\times 10^{-3}$, predicting instability. The true behavior was unstable, agreeing with the analytical $\lambda_\perp$ with $H'_e$ included, but the measured value of $\lambda_\perp$ was $2.4\times 10^{-3}$. Another unstable cluster state is at $(-0.5,10.0)$, where the roots of $G_\mathrm{eff}$ are $-0.34\pi$ and $0.32\pi$. For the positive root, $\lambda_\perp$ in the odd theory is $-1.4\times 10^{-3}$, and the even-$H$ corrections flip it to $1.0\times10^{-3}$, while the true value is $1.4\times 10^{-3}$. This instability manifests in multiple ways: for the $(-1.0,0.0)$ case, the cluster state is unstable because the bonds prefer to equally distribute frustration cost. For the $(-0.5,10.0)$ case, $x^*$ is stable, while $-x^*$ is not: this becomes the preferred chirality on the triangle. For the $(-0.08,0.0)$ case, $G_{\rmn{eff}}$ simply predicts two more stable lags than are present in the cluster state. The $(-1.0,0.0)$ and $(-0.5,10.0)$ cases are shown in Fig.~\ref{fig:unstable sync state}, where one phase lag was initialized close to zero but moved away because its transverse Lyapunov exponent was positive. 

In this section, we observed the finite-coupling and even-$H$ corrections that are necessary to move the minimal phase oscillator theory from Paper~I to a FitzHugh-Nagumo neuron. These corrections interacted with geometrical frustration in interesting ways, producing preferred chiralities on the triangle and states that never reach a static state. Next, we apply these ideas to neuron models whose limit cycles are not smooth. In particular, the Izhikevich model is reset-based and has a discontinuity in its limit cycle at the reset point. Afterwards we consider the Rulkov model, a discrete-time model, which therefore has discontinuities at each time point. 

\subsection{Reset-based spiking dynamics: Izhikevich}
\label{sec:izh}

The Izhikevich model~\cite{izhikevich2003simple} is another continuous-time neuron model whose dynamics follow differential equations. This model differs from the previous in that it is reset-based; that is, a $v_\mathrm{peak}$ is chosen so that if $v_i\ge v_\mathrm{peak}$, the current value of $v_i$ is replaced with a chosen constant $c_i$, and $u_i$ is replaced with $u_i+d_i$ for some constant $d_i$. More specifically, the dynamics are
\begin{subequations}
\begin{align}
    \dot{v}_i &= 0.04v_i^2 + 5v_i + 140 - u_i + I_i + I_i^{\rm syn}, \\
    \dot{u}_i &= a_i(b_iv_i - u_i),
\end{align}
with reset rule
\begin{equation}
    \text{if }v_i\geq v_{\rm peak},\quad v_i\leftarrow c_i,\quad u_i\leftarrow u_i + d_i.
\end{equation}
\end{subequations}
For this model, we use delayed spike-triggered current synapses
\begin{align}
    I_i^{\rm syn}(t) &= \sum_jA_{ij}J_{ij}s_{ij}, \\
    \dot{s}_{ij} &= -\frac{s_{ij}}{\tau_{ij}^s} + \sum_n\delta\qty(t - t_j^{(n)} - \tau_{ij}),
\end{align}
where $t_j^{(n)}$ is the $n$th spike of neuron $j$. Equivalently, $s_{ij}$ decays exponentially between spikes and is incremented at delayed presynaptic spike arrivals. For homogeneous neurons and coupling,
\begin{equation}
\begin{gathered}
    a_i = a,\quad b_i = b,\quad c_i = c,\quad d_i = d, \\
    I_i = I,\quad J_{ij} = J,\quad \tau_{ij}^s = \tau_s,\quad \tau_{ij} = \tau.
\end{gathered}
\end{equation}
We also use a regular-spiking parameter set
\begin{equation}
    \begin{gathered}
        a=0.02,\quad b=0.2,\quad c=-65\text{ mV}, \\
        d=8,\quad I=10,\quad v_{\rmn{peak}}=30\text{ mV}.
    \end{gathered}
\end{equation}

Many of the considerations from the previous section carry to this model. However, the fact that it is a reset-based model means we must account for the discontinuity in the limit cycle. To begin, the intrinsic dynamics of the uncoupled oscillator are
\begin{equation}
    \mb{F}(\mb{X})=\begin{pmatrix}
        \dot{v} \\
        \dot{u}
    \end{pmatrix}=\begin{pmatrix}
        0.04v^2 + 5v + 140 - u + I\\
        a(bv-u)
    \end{pmatrix},
\end{equation}
with Jacobian
\begin{equation}
    D\mb{F}(\mb{X})=\begin{pmatrix}
        0.08v+5 & -1 \\
        ab & -a
    \end{pmatrix}.
\end{equation}
The perturbation on the $i$th unit by the $j$th unit is simply
\begin{equation}
    \mb{P}_{ij}=\begin{pmatrix}
        J_{ij}s_{ij} \\
        0
    \end{pmatrix}.
\end{equation}
Notice that there is no postsynaptic term; the perturbation is driven purely by the presynaptic gate $s_{ij}$, with a size determined by the coupling parameter $J_{ij}$. This already creates a slight diversion from the FHN case, as the interaction is strictly linear in $J$ and the landscape is determined by the sign of $J$ and the delays $\tau_s$ and $\tau$. Thus, there is no relevant analog to $E_{\rmn{syn}}$ for this Izhikevich model.

The analysis here will be similar to that in the previous section. In Sec.~\ref{subsec:izh eff interactions}, we derive the phase response curve $\mb{Z}$ and the effective interaction $H$ for the Izhikevich model. In Sec.~\ref{subsec:izh two-oscillator}, we apply these findings to the two-oscillator case, where the results turn out similarly to those of the FHN model. Finally, in Sec.~\ref{subsec:izh triangle}, we observe the frustrated interactions of the Izhikevich model on a triangle. Overall, the approach from the FHN model can be translated to the reset-based Izhikevich model as long as one is careful about the discontinuities in the limit cycle and the resulting consequences.

\subsubsection{Effective interactions of the Izhikevich system}\label{subsec:izh eff interactions}

Because of the reset rule $v_i\leftarrow c$, $u_i \leftarrow u_i+d$ for $v\ge v_{\rmn{peak}}$, the phase response curve cannot be taken as lying on a smooth limit cycle; instead, we must introduce a saltation matrix based on the reset map. Define the threshold surface as $\Sigma = \{\mb{X} : h(\mb{X})=0\}$ for $h(\mb{X})=v-v_{\rmn{peak}}$, and the reset map
\begin{equation}
    \mb{R}(\mb{X})=\begin{pmatrix}
        c \\u+d
    \end{pmatrix},
\end{equation}
where $\mb{R}$ is defined on $\Sigma$. Using this, we can define the saltation matrix~\cite{zhu2022saltation}
\begin{equation}
    \delta\mb{X}^+=\mathsf{S}\delta\mb{X}^-,\quad \mathsf{S} = D\mb{R} + \frac{(\mb{F}(\mb{X}^+) -(D\mb{R})\mb{F}(\mb{X}^-))\mb{n}^T}{\mb{n}^T\mb{F}(\mb{X}^-)}
\end{equation}
where $D\mb{R}=\rmn{diag}(0,1)$ and $\mb{n}^T=\nabla h^T=(1\ 0)$. For this system, we have the closed form
\begin{equation}
    \mathsf{S}=\begin{pmatrix}
      \dot{v}^+/\dot{v}^- & 0 \\
      (\dot{u}^+-\dot{u}^-)/\dot{v}^- & 1
    \end{pmatrix},
\end{equation}
which is applicable for numerical calculations.

Along the smooth part of the trajectory, the phase response curve follows the same equations as the FHN system, 
\begin{equation}
    \begin{split}
        \omega\dv{\mb{Z}}{\vartheta} = -[D\mb{F}(\mb{X}^0(\vartheta))]^T\mb{Z}(\vartheta), \\
        \mb{Z}(\vartheta)\cdot\mb{F}(\mb{X}^0(\vartheta))=\omega.
    \end{split}
\end{equation}
However, across the reset, $\delta\mb{X}^+=\mathsf{S}\delta \mb{X}^-$, so in order to conserve $\mb{Z}\cdot\delta\mb{X}$, we must have
\begin{equation}
    \mb{Z}(0^+)\cdot \mathsf{S}\delta\mb{X}^- = \mb{Z}(2\pi^-)\cdot\delta\mb{X}^-
\end{equation}
for all $\delta\mb{X}^-$. Equivalently,
\begin{equation}
    \mb{Z}(2\pi^-)=\mathsf{S}^T\mb{Z}(0^+).
\end{equation}
This jump condition for the PRC follows from phase reduction for hybrid oscillators~\cite{shirasaka2017}, which has been applied explicitly to the Izhikevich model~\cite{ermentrout2019recent}. Integrating backwards over many cycles does not work numerically, as a perturbation of $\sim 10^{-8}$ returns to the limit cycle, meaning the backward flow can amplify by $\sim 10^8$. The saltation matrix $\mathsf S^T$ cancels this amplification across the reset, but to double-precision, the exact cancellation is lost. Instead, we can calculate $\mb{Z}$ directly as a gradient of the spike time. Suppose the system evolves under a flow $\Phi_s$, where the state $\Phi_s(\mb{X})$ is the state $\mb{X}$ after a short time $s$. Let $t_k(\mb{X})$ be the time from the state $\mb{X}$ to its $k$th reset. Under the flow,
\begin{equation}
    t_k(\Phi_s(\mb{X})) = t_k(\mb{X})-s,
\end{equation}
assuming no reset occurs in the time $[0,s]$. This implies that the time advances linearly $(d/dt)t_k(\mb{X}(t))=-1$, so for large enough $k$ we can define
\begin{equation}\label{eq:theta izh}
    \Theta(\mb{X})=\text{const}-\omega t_k(\mb{X}),
\end{equation}
and
\begin{equation}
    \mb{Z}(\vartheta)=-\omega\nabla_\mb{X}t_k\biggr|_{\mb{X}=\mb{X}^0(\vartheta)}.
\end{equation}
In Eq.~\eqref{eq:theta izh}, $k$ must be large enough for the perturbed trajectory to relax back toward the limit cycle, so that the shift in spike time measures the asymptotic phase shift~\cite{sherwood2010dissecting}. Numerically, it was found that a perturbation shifts the phase so that the next spike shifts temporally, which affects the value of $u_i$ after the $v_i$ reset, which in turn affects the inter-spike interval of the next cycle. The spikes afterwards are unaffected. Thus, $k=2$ was necessary and $k=3$ and beyond were not.

\begin{figure}[tbp]
    \centering
    \includegraphics[width=\linewidth]{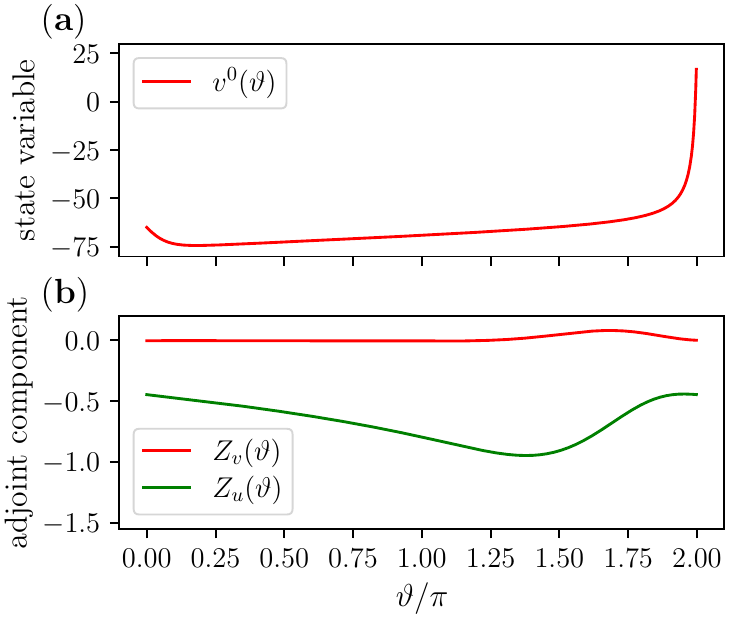}
    \caption{(a) Voltage waveform and (b) infinitesimal PRC for the Izhikevich neuron. The $Z_v$ component of the PRC is positive for nearly the entire cycle, while $Z_u$ plays no role in the coupled system.}
    \label{fig:izh prc voltage}
\end{figure}

\begin{figure*}
    \centering
    \includegraphics[width=1.0\linewidth]{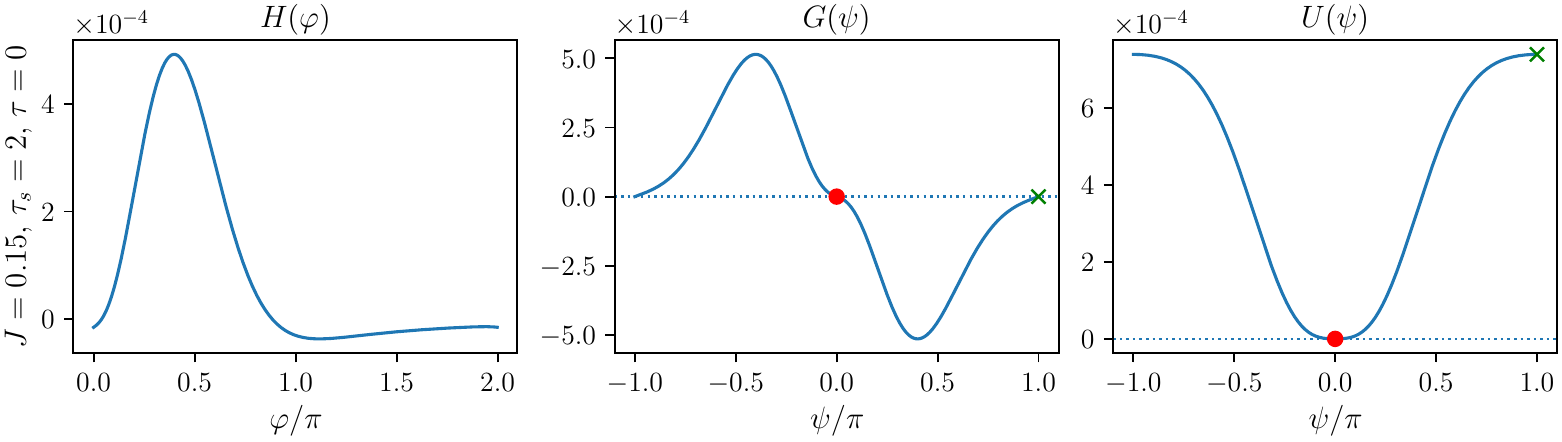}
    \caption{Example timing landscape for coupled Izhikevich neurons with $J=0.15$, $\tau_s=2$, $\tau=0$, the synchrony-selecting case. The construction is the same as the FHN neurons although the pair interaction $H$ was calculated with a direct construction of $\mb{Z}$ rather than the backwards integration of the adjoint equation.}
    \label{fig:izh_timing_landscape}
\end{figure*}

The resulting PRC and voltage waveforms are shown in Fig.~\ref{fig:izh prc voltage}. $Z_v$ is positive over nearly the entire cycle, so a depolarizing current advances the oscillator across the phase map. Moreover, $Z_u$ does not enter the coupled equations. From $\mb{Z}$, we form the effective interaction in the same way: as the cycle average of $\mb{Z}$ dotted into the perturbation. Taking $J$ to be a constant and using the delay-shifted gate $s^0(\vartheta+\varphi-\omega \tau)$,
\begin{equation}
    H(\varphi)=\frac{J}{2\pi}\int_0^{2\pi}Z_v(\vartheta)s^0(\vartheta+\varphi-\omega \tau)\dd{\vartheta}.
\end{equation}
From this, we can define $G(\psi)$ as before, where
\begin{equation}
    G(\psi)=H(-\psi)-H(\psi) = -2H_o(\psi),
\end{equation}
and $\dot\psi = G(\psi)$. The effective pair potential follows:
\begin{equation}
    U(\psi)=-\int G(\psi)\dd{\psi}.
\end{equation}
Shown in Fig.~\ref{fig:izh_timing_landscape} is an example of the three timing landscapes for $J=0.15$, $\tau_s=2$, $\tau=0$, which is the synchrony-selecting case.

\subsubsection{Two-oscillator calibration}\label{subsec:izh two-oscillator}

With this setup, the two-oscillator case can be approached in the same fashion as the FHN case. Again, the theory is built to first order in $J$, and a finite-$J$ correction needs to be implemented to shift the prediction of the stable lags. The basin boundaries and attractors behave as expected along the pair potential $U(\psi)$, and the even-$H$ corrections can also be largely carried over.

To begin, the phase can be extracted exactly, as we can linearly map the time between spikes to $(-\pi,\pi]$. For $t_i^{(n)}$ the time of the $n$th spike of the $i$th neuron,
\begin{equation}
    \psi_{ij}=\theta_i-\theta_j = \omega\left(t_j^{(n)}-t_i^{(n')}\right)
\end{equation}
where $t_i^{(n')}$ is the time of the spike of the $i$th neuron that is nearest in time to that of the $j$th neuron.

The finite coupling correction remains intact, although the correction is much smaller than for the FHN case. We have the coupling-independent coefficient $G^{(1)}=G/J$ so that
\begin{equation}
    \dot\psi = JG^{(1)}(\psi)+J^2G^{(2)}(\psi)+O(J^3).
\end{equation}
If $\psi_0^*$ is a stable root in the first-order theory, then it has a correction
\begin{equation}
    \psi_1^* = -\frac{G^{(2)}(\psi_0^*)}{G^{(1)'}(\psi_0^*)},
\end{equation}
which can be interpreted similarly: $-G^{(1)'}(\psi_0^*)$ is the restoring strength and $G^{(2)}(\psi_0^*)$ is the residual second-order drift. When conducting a $J$-sweep (as shown in Fig.~\ref{fig:phase lag correction} for the FHN case), we obtained similar results; however, the slope of the correction was $\sim0.005$, contrasted with the slope of $\sim0.5$ for the FHN case. The slope is proportional to the second-order correction $G^{(2)}$, which is itself proportional to the second-order drift from the limit cycle. This makes sense: the reset-based limit cycle is extremely stable because perturbations will be reset as soon as $v\ge v_{\rmn{peak}}$, so the second-order shift from the cycle is extremely small. It is expected, therefore, that the finite-coupling correction is small. Nonetheless, it is present and measurable.

Given that the finite-$J$ correction exists, we can define the set of first-order roots,
\begin{equation}
    \mathcal{S}_0 = \{\psi_0^*\in [-\pi,\pi): G^{(1)}(\psi_0^*)=0, JG^{(1)'}(\psi_0^*)<0\},
\end{equation}
and the set of calibrated roots,
\begin{equation}
    \mathcal{S}_J=\{\psi^*\in [-\pi,\pi):F_J(\psi^*)=0,F_j'(\psi^*)<0\},
\end{equation}
for
\begin{equation}
    F_J=JG^{(1)}+J^2G^{(2)}+\cdots.
\end{equation}
Bond frustration cost is then
\begin{equation}
    f_{ij}^{\mathcal{S}_J}=\min_{\psi^*\in\mathcal{S}_J}\frac{1}{2}[1-\cos(\psi_{ij}-\psi^*)].
\end{equation}
However, numerically, the set of first-order roots can be used because the deviation between $\mathcal{S}_0$ and $\mathcal{S}_J$ is sufficiently small. In the next section, we will simply refer to the set of stable roots as $\mathcal{S}$.

\subsubsection{Triangular motif}
\label{subsec:izh triangle}

On the triangle, the units again must satisfy
\begin{equation}
    \sum_{\ev{ij}}\psi_{ij} = (\theta_1-\theta_2)+(\theta_2-\theta_3)+(\theta_3-\theta_1) \equiv 0\pmod{2\pi}.
\end{equation}
Setting the remaining two degrees of freedom equal to $x=\psi_{31}$ and $y=\psi_{23}$ so $x+y=-\psi_{12}$, the energy landscape $E_\triangle(x,y)$ is built in the same way.

\begin{figure}[b]
    \centering
    \includegraphics[width=1.0\linewidth]{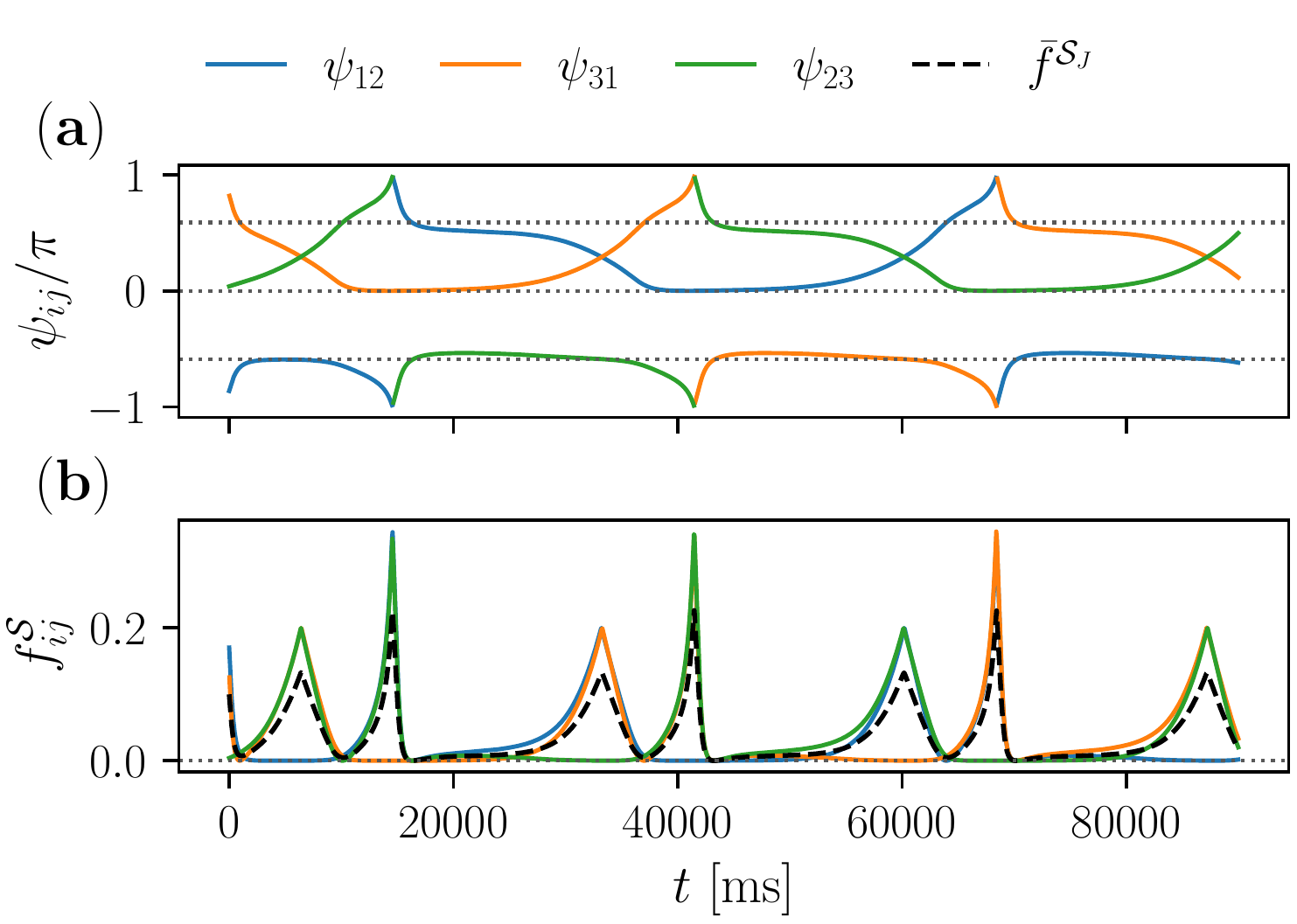}
    \caption{A rotational state for the coupled Izhikevich system for $(J,\tau_s,\tau)=(0.1,5.0,10.0)$. (a) shows the phase lags over time, while (b) shows the resulting frustration per bond and mean frustration. Evaluating $\rho$ by Eq.~\eqref{eq:rho}, this coupling has $\rho=4.72$, larger than $\rho$ for any of the FHN couplings.}
    \label{fig:izh rotational}
\end{figure}

The even-$H$ corrections transfer as well, and the values $\rho=\|H_e\|/\|H_o\|$, given in Table~\ref{tab:izh rho}, show that, for certain couplings, the Izhikevich neurons are even further from a gradient flow than the FHN neurons. Indeed, for nonzero delay $\tau$, we see an immediate increase in $\rho$ to values larger than those in any of the FHN cases. This allows us to anticipate the presence of a rotational state: for $(J,\tau_s,\tau)=(0.1,5.0,10.0)$, the coupling with the largest $\rho$ value in Table~\ref{tab:izh rho}, the frustration and phase lags do not settle, as shown in Fig.~\ref{fig:izh rotational}. It can be interpreted in the same way: geometrical frustration on the triangle pulls the lags towards their stable state, but in doing so $H_o\to 0$, allowing $H_e$ to exert its own force on the lag.

\begin{table}
    \centering
    \caption{\label{tab:izh rho} Approximate $\rho=\|H_e\|/\|H_o\|$ values for various coupling schemes in Izhikevich neurons. Large delays $\tau$ cause the even part of $H$ to dominate even more than in the FHN case, implying that the resulting interactions are even further from a gradient flow.}
    \begin{ruledtabular}
    \begin{tabular}{cc}
        $(J,\tau_s,\tau)$ & $\rho$ \\
        \hline
        $(0.1,2.0,0.0)$ & $0.63$ \\
        $(-0.1,2.0,0.0)$ & $0.63$ \\
        $(0.1,10.0,5.0)$ & $1.59$ \\
        $(-0.1,3.0,11.2)$ & $4.54$ \\
        $(0.1,5.0,10.0)$ & $4.72$ \\
    \end{tabular}
    \end{ruledtabular}
\end{table}

Since the construction of the energy landscape $E_\triangle$ is identical, so too is the predicted stability of the cluster state, where Eqs.~\eqref{eq:cluster state lyap exponents} and \eqref{eq:lambda perp with H'_e} still apply. Moreover, the cluster state still exhibits the broken symmetry predicted by Eq.~\eqref{eq:lambda perp with H'_e}, where a preferred chirality is selected. The odd-only criterion fails in exactly the same manner as before: when the introduction of $H_e'$ to the $\lambda_\perp$ equation flips its sign, the true behavior is opposite to the predicted stability.

In summary, the generalization of the theory to a reset-based model mainly involves the reassessment of the boundary conditions on the state $\mb{X}$ and the PRC $\mb{Z}$ to include a saltation matrix. The reset-based nature also means that a perturbation in the state $\mb{X}$ is immediately removed after $v>v_\mathrm{peak}$. This has two consequences: firstly, the second-order correction to the predicted lags is extremely small; secondly, backwards integration over many cycles is not feasible for calculation of $\mb{Z}$. The latter is addressed simply by direct calculation of $\mb{Z}$ as a gradient of the spike time. Once these deviations from the smooth FHN theory are established, the rest follows smoothly, including the construction of a pair potential, the even-$H$ corrections, and the predicted stability and chirality of the cluster state.

As a final extension to the theory, we consider its application to the Rulkov neuron, a discrete-time map. Many aspects of the smooth FHN and Izhikevich models do not transfer; however, one can still construct an accurate description of the dynamics with similar approaches.

\subsection{Discrete map dynamics: Rulkov}
\label{sec:rulkov}

The Rulkov model is
\begin{subequations}
\begin{align}
    x_i^{n+1} &= f(x_i^n,y_i^n+\beta_i^n;\alpha_i), \\
    y_i^{n+1} &= y_i^n - \mu_i(x_i^n - \sigma_i^n),
\end{align}
where $x_i^n$ is the fast voltage-like variable, $y_i^n$ is the slow recovery variable, and $0<\mu_i\ll 1$. The fast map is
\begin{equation}
    f(x,y;\alpha) = 
    \begin{cases}
        \alpha/(1-x) + y, & x\leq 0 \\
        \alpha + y, & 0 < x < \alpha + y \\
        -1, & x\geq \alpha + y
    \end{cases}. 
\end{equation}
\end{subequations}
We use electrical delayed diffusive coupling
\begin{subequations}
\begin{align}
    \beta_i^n &= \beta_i^0 + \sum_jA_{ij}D_{ij}^{(\beta)}(x_j^{n-d_{ij}} - x_i^n) \\
    \sigma_i^n &= \sigma_i^0 + \sum_jA_{ij}D_{ij}^{(\sigma)}(x_j^{n-d_{ij}} - x_i^n),
\end{align}
\end{subequations}
where $d_{ij}$ is an integer delay. For homogeneous neurons and coupling,
\begin{equation}
\begin{gathered}
    \alpha_i = \alpha,\quad \mu_i = \mu,\quad \beta_i^0 = \beta^0,\quad \sigma_i^0 = \sigma^0, \\
    D_{ij}^{(\beta)} = D^{(\beta)},\quad D_{ij}^{(\sigma)} = D^{(\sigma)},\quad d_{ij} = d.
\end{gathered}
\end{equation}
In this paper, we take
\begin{equation}
    \begin{gathered}
        \alpha=6,\quad \mu=10^{-3},\quad \sigma^0=-1.2, \\
        \beta^0=0,\quad D^{(\sigma)}=0.
    \end{gathered}
\end{equation}

This section is structured as follows. In Sec.~\ref{subsubsec:rulkov effective interaction}, we observe how the theory does not tranfer analytically from the continuous-time models to the discrete-time Rulkov map. Next, we consider a network of Rulkov neurons on a kagome lattice in Sec.~\ref{subsubsec:rulkov kagome}, where, even without an analytical theory, we consider the candidate locked lag fields over the lattice and observe that the system does not generally reach these locked states. 

\begin{figure}
    \centering
    \includegraphics[width=1.0\linewidth]{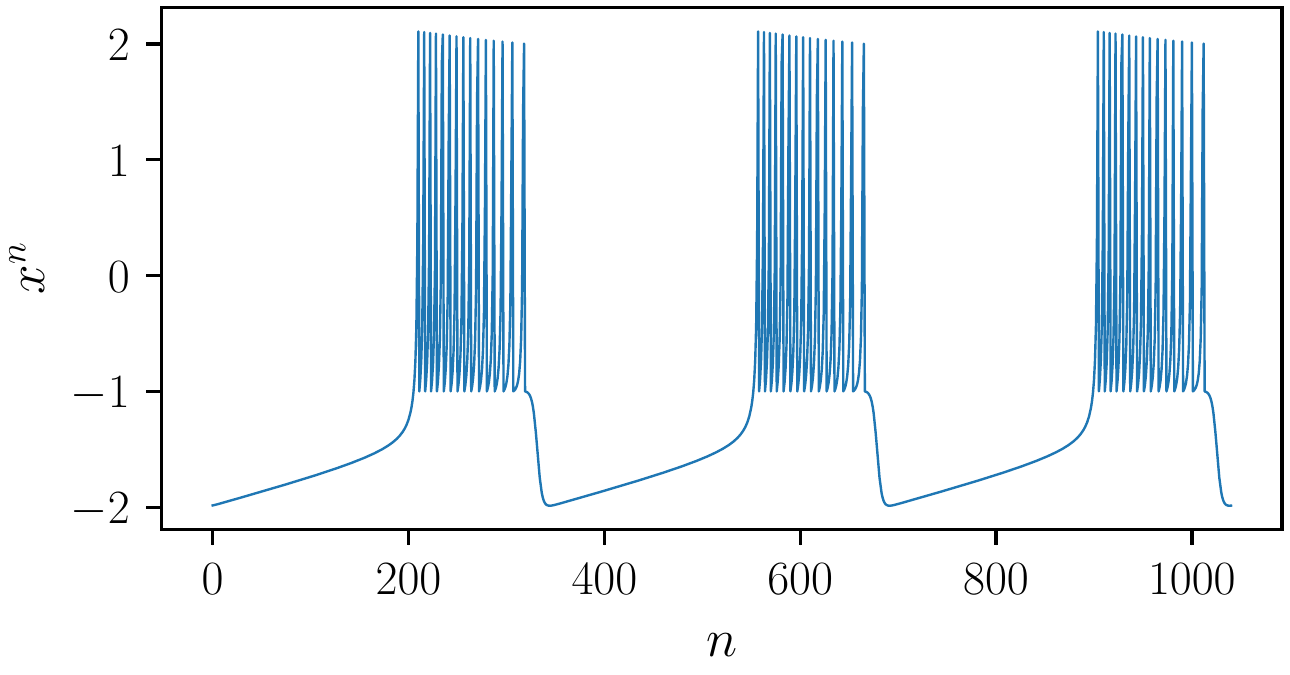}
    \caption{Spiking behavior of the uncoupled, nonchaotic Rulkov neuron. For the given parameters, the neuron displays a period of $T=347$ steps with $\omega=2\pi/T=0.018$ per step.}
    \label{fig:rulkov single}
\end{figure}

\subsubsection{Changes in the effective interactions}\label{subsubsec:rulkov effective interaction}

The behavior of the nonchaotic Rulkov neuron is shown in Fig.~\ref{fig:rulkov single}. It is periodic, with period $T=347$ steps and $\omega=2\pi/T=0.018$ per step. The discretization of the dynamics allows for the phase to be obtained easily: defining $n_T=n\pmod{T}$, the phase is
\begin{equation}
    \theta_n = \frac{2\pi n_T}{T} = \frac{2\pi n_T}{347}.
\end{equation}
Defining the state $\mb{X}^n=(x^n,y^n)$, and the map $\mb{F}(\mb{X}^n)=\mb{X}^{n+1}$, the Jacobian is
\begin{equation}
    D\mb{F}(x^n,y^n)=\begin{pmatrix}
        f_{x} & f_{y} \\
        -\mu & 1
    \end{pmatrix},
\end{equation}
where $f_{x}=\partial f/\partial x$ and $f_y=\partial f/\partial y$ so that
\begin{equation}
    (f_x,f_y)=\begin{cases}
        (\alpha/(1-x)^2,1) & x\le 0 \\
        (0,1) & 0<x<\alpha + y \\
        (0,0) & x\ge \alpha + y.
    \end{cases}
\end{equation}

Next, we will attempt to transfer the weak-coupling, minimal oscillator theory to the Rulkov neuron. We will observe that for weak coupling, the theory predicts no interaction between two neurons. Intuitively, when a discrete-time system is perturbed infinitesimally, the perturbed state returns to the limit cycle on the same time step as the original trajectory. That is, the perturbation has no lasting effect on timing. In order to provoke neuron interactions and observe the emergence of stable phase lags, we must move past the weak-coupling regime.

The following demonstrates our predictions for weak coupling. The infinitesimal phase response curve $\mb{Z}$ is given by the discrete adjoint equation,
\begin{equation}
    \mb{Z}^n = [D\mb{F}(\mb{X}^n)]^T\mb{Z}^{n+1}.
\end{equation}
Imposing the boundary condition $\mb{Z}^0=\mb{Z}^{T}$ for some arbitrary start point and iterating the equation once around an entire cycle, we obtain an eigenvalue problem,
\begin{equation}
    \mb{Z}^0=\mathsf M^T\mb{Z}^{0},
\end{equation}
for
\begin{equation}
    \mathsf M=\prod_{k=T-1}^0 D\mb{F}(\mb{X}^k),
\end{equation}
the monodromy matrix. It follows that $\mb{Z}^0$ is either an eigenvector of $\mathsf M^T$ with eigenvalue 1, or it is zero. On the reset branch, $(f_x,f_y)=(0,0)$, which sends its determinant to zero and therefore sends $\det \mathsf M=0$ as well. Since the determinant of a matrix is the product of its eigenvalues, it follows that one eigenvalue is zero. The trace gives the other. By simulation, $\mathrm{tr}(\mathsf M)=0.037$. Since $\mathrm{spec}(\mathsf M^T)=\mathrm{spec}(\mathsf M)=\{0,0.037\}\not\ni 1$, we obtain that $\mb{Z}^0=0$. However, $\mb{Z}^0$ involved an arbitrary choice of start point. Moving the start point to every possible $n$, we obtain that
\begin{equation}
    \mb{Z}\equiv 0.
\end{equation}

\begin{figure*}
    \centering
    \includegraphics[width=1.0\linewidth]{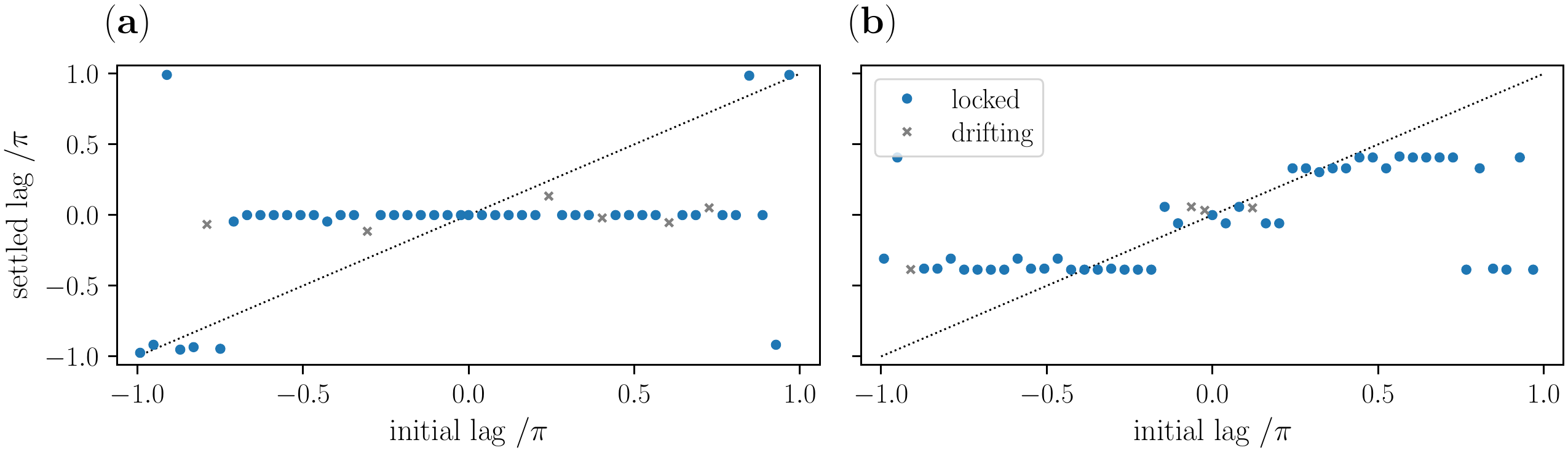}
    \caption{Rulkov phase lags for $D^{(\beta)}=2\times 10^{-3}$ and integer delay $d=0$ in (a) and $d=87$ in (b). The delay $d$ is a tunable parameter that generates two clusters of stable phase lags as initial states move away from zero.}
    \label{fig:rulkov phase lags}
\end{figure*}

With $\mb{Z}\equiv 0$, it immediately follows that $H(\psi)\equiv 0\equiv G(\psi)$, and $U(\psi)$ is a constant. The weak coupling theory predicts that the Rulkov neurons have no preferred phase lag. Indeed, this is observed in simulation.

Generating an analytical theory for the Rulkov model would therefore require moving beyond weak coupling~\cite{wilson2019}, and could be an area for future research on this model. For now, we will measure the phase lags directly. In this case, the question becomes less about how local timing preferences are generated; rather, we consider the geometric incompatibility of a particular stable lag set across the lattice, and whether that candidate locked pattern is reached by a generic initial condition.

Firstly, in order to obtain any stable phase lags, the coupling must be large enough that the interactions generate perturbations that advance or delay a neuron by one or more time steps. In simulation, two neurons were coupled with integer delay $d=0$ and varying strength $D^{(\beta)}$, and an initial phase lag sweep was conducted. Because the system is discrete, the phase sweep could be carried out simply by setting the lag between $0$ and $347$ in steps of $1$. We identified a mobility threshold of $D^{(\beta)}\sim 10^{-4}$, at which point the preferred phase lag begins to depend on the integer delay $d$. 

For the remainder of this section, we will set $D^{(\beta)}=2\times 10^{-3}$, as this is beyond the mobility threshold and allows stable lags to emerge, yet it is smaller than the strong coupling regime where synchrony is the only stable state. At this coupling, Fig.~\ref{fig:rulkov phase lags} shows how the phase lags depend on $d$: a larger integer delay causes the lags to cluster into two groups away from zero. We note that the dependence on delay also appears in chemically coupled pairs of chaotic Rulkov neurons~\cite{franovic2011effects}.

For the previous models, the stable lag set $\mathcal{S}$ was found by looking at the minima of the pair potential $U(\psi)$. Since we do not have a pair potential for the Rulkov neuron, $\mathcal{S}$ is found directly: for a given integer delay $d$, we conducted an initial phase lag sweep and read off the final states. For $D^{(\beta)}=2\times 10^{-3}$, each case was similar to Fig.~\ref{fig:rulkov phase lags}(b), where initial phase lags near zero stayed there, while the remainder split into two groups equidistant from zero. In simulation the phase lag set associated with each group had some nonzero width; however, to analyze the behavior on the kagome lattice it is convenient to take the idealized stable lag set
\begin{equation}\label{eq:idealized_Rulkov_S}
    \mathcal{S}^*=\{-\psi^*,0,\psi^*\}.
\end{equation}
Taking this form of $\mathcal{S}^*$ reduces the set of possible locked triangular states, which in turn lets us characterize locked states of the kagome lattice. In practice, $\mathcal{S}^*$ and the true $\mathcal{S}$ can be differentiated. Specifically, initializing the kagome lattice in a locked state as predicted by Eq.~\eqref{eq:idealized_Rulkov_S} keeps it locked. However, initializing on a generic initial condition does not reduce to a static state; instead, for some initial states the phase lag takes values near the predicted locked lag and jitters. This can be attributed to the stable lag groups having some finite width, and will be discussed further in the next section.

\subsubsection{Kagome lattice}\label{subsubsec:rulkov kagome}
We lastly consider a 27-site kagome lattice of Rulkov neurons. The base unit for the kagome lattice is a triangle, the dynamics of which we will consider first. After characterizing the allowed phase lags on the triangle, we move to propagating this preferred timing across the kagome lattice. 

Naturally, on the triangle the three phase lags are still under the constraint
\begin{equation}\label{eq:rulkov_phase_lag_constraint}
    \psi_{ij}+\psi_{jk}+\psi_{ki}\equiv 0\pmod{2\pi},
\end{equation}
where $i$, $j$, and $k$ label the three vertices of the triangle. Assuming our stable lag set is $\mathcal{S}^*$, as given by Eq.~\eqref{eq:idealized_Rulkov_S}, we have that $0\in \mathcal{S}^*$ for all integer lags $d$. The trivial state $(\psi_{ij},\psi_{jk},\psi_{ki})=(0,0,0)$ is therefore stable in this case, but we are interested in the nontrivial cases.

A pair at $\psi^*$ is frequency locked, but this does not necessarily extend to the triangle: lagged and synchronous bonds have different frequencies, so a neuron with one synchronous and one lagged neighbor has two competing frequency inputs. Under Eq.~\eqref{eq:rulkov_phase_lag_constraint}, the two options for nonsynchronous triangles are $(\phi,\phi,\phi)$ if and only if $\phi=\pm2\pi/3$, and some permutation of $(\phi,0,-\phi)$, for $\phi$ such that the frequency of a synchronous pair is the same as a pair at a phase lag $\phi$. This corresponds to the cluster state described in Sec.~\ref{subsec:fhn_triangle}. The state $(\pm2\pi/3,\pm2\pi/3,\pm2\pi/3)$ is ruled out by simulation: a triangle initiated near this state diverged. One possible explanation is that the period of the uncoupled neuron is $347$ steps, which is not divisible by $3$. Nevertheless, for the current consideration we suppose that the only phase-locked states on the triangle are $(0,0,0)$ and some permutation of $(-\phi,0,\phi)$.

Solely according to Eq.~\eqref{eq:rulkov_phase_lag_constraint}, any permutation of $(\phi,0,-\phi)$ is compatible on the triangle. However, only one is selected in simulation: the only stable states on the triangle are \textit{cyclic} permutations of $(\psi_{ij},\psi_{jk},\psi_{ki})=(\phi,0,-\phi)$. That is, the lone neuron must be ahead of the cluster. This constrains the candidate locked patterns on the kagome lattice and, moreover, allows us to establish a frequency locking condition, if we assume the existence of some interaction $H(\psi)$. Suppose that $H(\psi)$ is a pairwise effective phase interaction describing the perturbation to a neuron's intrinsic frequency so that $\dot\theta_i=\omega+\sum_{\ev{ij}} A_{ij}H(\theta_j-\theta_i)$ still holds. On a triangle with vertices $i$, $j$, and $k$, let $\phi$ be the phase by which the lone neuron leads the synchronized pair. The state $(\psi_{ij},\psi_{jk},\psi_{ki})=(\phi,0,-\phi)$ is stable in simulation, while $(\psi_{ij},\psi_{jk},\psi_{ki})=(-\phi,0,\phi)$ is unstable. Frequency locking requires that $\dot\theta$ of the lone neuron is equal to that of the cluster neurons, which means that $H(\psi)$ satisfies
\begin{equation}\label{eq:rulkov_freq_locking}
    2H(-\phi)=H(0)+H(\phi).
\end{equation}
We next examine whether this same frequency balance can be maintained across the kagome lattice.

\begin{figure}[tbp]
    \centering
    \includegraphics[width=1.0\linewidth]{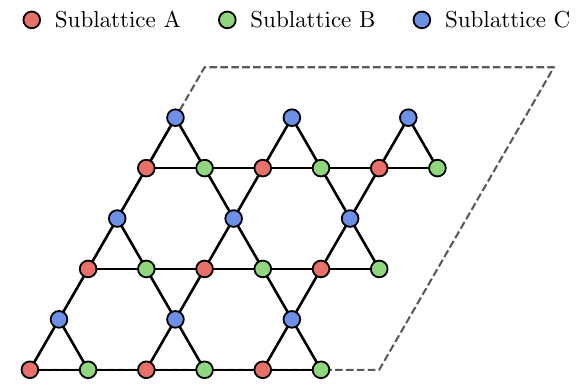}
    \caption{Separation of the kagome lattice into sublattices $A$, $B$, and $C$ so that each triangle has a node from each sublattice. The dashed lines indicate the periodic boundary conditions imposed on the lattice.}
    \label{fig:kagome_sublattices}
\end{figure}

Now we extend the Rulkov analysis to the kagome lattice. Again, because the weak coupling theory does not extend here, the question becomes mainly geometrical. As such, we will reduce the analysis to configurations on the lattice that contain zero synchronous triangles. A synchronous triangle transfers the lag from the previous triangle to its neighbor without imposing any structure, and thus allowing synchronous triangles would yield configurations in which the preferred timing appears only in isolated patches. We are interested in how local timing preferences propagate across the entire lattice.

Shown in Fig.~\ref{fig:kagome_sublattices} is how the kagome lattice is structured and how it is split into sublattices, with the dotted lines denoting the periodic boundary conditions imposed on the edge sites. Splitting the lattice this way ensures each constituent triangle contains one vertex from sublattices A, B, and C, which we will use to characterize locked patterns more generally in the following way. Assuming each triangle is in a locked state, for each neuron in the lattice its neighbors are at $-\phi$, $0$, or $\phi$ relative phase. Denote the number of lagging neurons as $n^-$, the number of synchronous neurons as $n^0$, and the number of leading neurons as $n^+$. Enforcing the frequency locking condition on adjacent sites $i$ and $j$ gives the condition
\begin{equation}\label{eq:rulkov_kagome_freq_locking}
\begin{split}
    n_i^-H(-\phi)&+n_i^0H(0)+n_i^+H(\phi) \\
    &=n_j^-H(-\phi)+n_j^0H(0)+n_j^+H(\phi),
\end{split}
\end{equation}
which, in locked states, should reduce to Eq.~\eqref{eq:rulkov_freq_locking}.

\begin{figure}[b]
    \centering
    \includegraphics[width=0.9\linewidth]{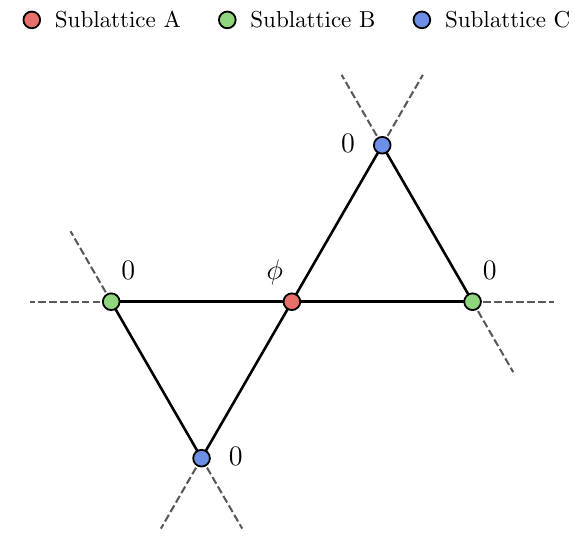}
    \caption{An example locked lag configuration on the kagome lattice of Rulkov neurons, and the only uniform locked lag configuration up to permutation of sublattices. The number above each neuron indicates its phase without the global $\Phi\in U(1)$. The $A$ site acts as the lone, leading neuron for both triangles, and their synchrony is never broken. This pattern can be extended indefinitely across a kagome lattice of Rulkov neurons.}
    \label{fig:kagome_uniform_lock}
\end{figure}

Next we will describe candidate locked patterns and whether they were realized in simulation. We will restrict ourselves to ``uniform'' locked lag configurations, which means that every neuron in each sublattice has the same number of lagging, synchronous, or leading neurons, so the pattern can be extended indefinitely across an arbitrarily large kagome lattice. We find that there is only one uniform locked pattern on the lattice, with the others being ruled out by simulation or periodic boundary conditions. The uniform locked pattern is the simplest one: set each $A$ site to $\phi$, and each $B$ and $C$ site to $0$, as shown in Fig.~\ref{fig:kagome_uniform_lock}. Each $A$ site has four neighbors at $-\phi$ relative phase, while the $B$ and $C$ sites have two at $0$ and two at $\phi$. Plugging this into Eq.~\eqref{eq:rulkov_kagome_freq_locking}, we have
\begin{equation}
    4H(-\phi)=2H(0)+2H(\phi).
\end{equation}
Each site receives twice the input it would receive in the corresponding triangle configuration, so the frequency-balance condition reduces to Eq.~\eqref{eq:rulkov_freq_locking}. This reduction by counting inputs from each phase group is closely related to graph-partition descriptions of cluster synchronization~\cite{schaub2016graph}. In simulation, a lattice initialized on this pattern stays locked.

Because each sublattice site has the same triplet $(n^-,n^0,n^+)$, we denote this state a uniform locked state. Every $A$ site has $(4,0,0)$, while each $B$ and $C$ site has $(0,2,2)$. This uniform state is also compatible if the $(4,0,0)$ state is placed on a $B$ or $C$ node. Other candidate uniform states, like $A$ and $C$ sites having $(2,1,1)$, with $B$ having $(0,2,2)$, are ruled out by boundary conditions. Along the left edge of the lattice, the phase lag increases by $\phi$ with each node, and the boundary conditions would therefore enforce $N\phi\equiv 0\pmod{2\pi}$, where $N$ is the number of neurons along the edge of the lattice, which is not true for arbitrary geometries. 

\begin{figure}[tbp]
    \centering
    \includegraphics[width=1.0\linewidth]{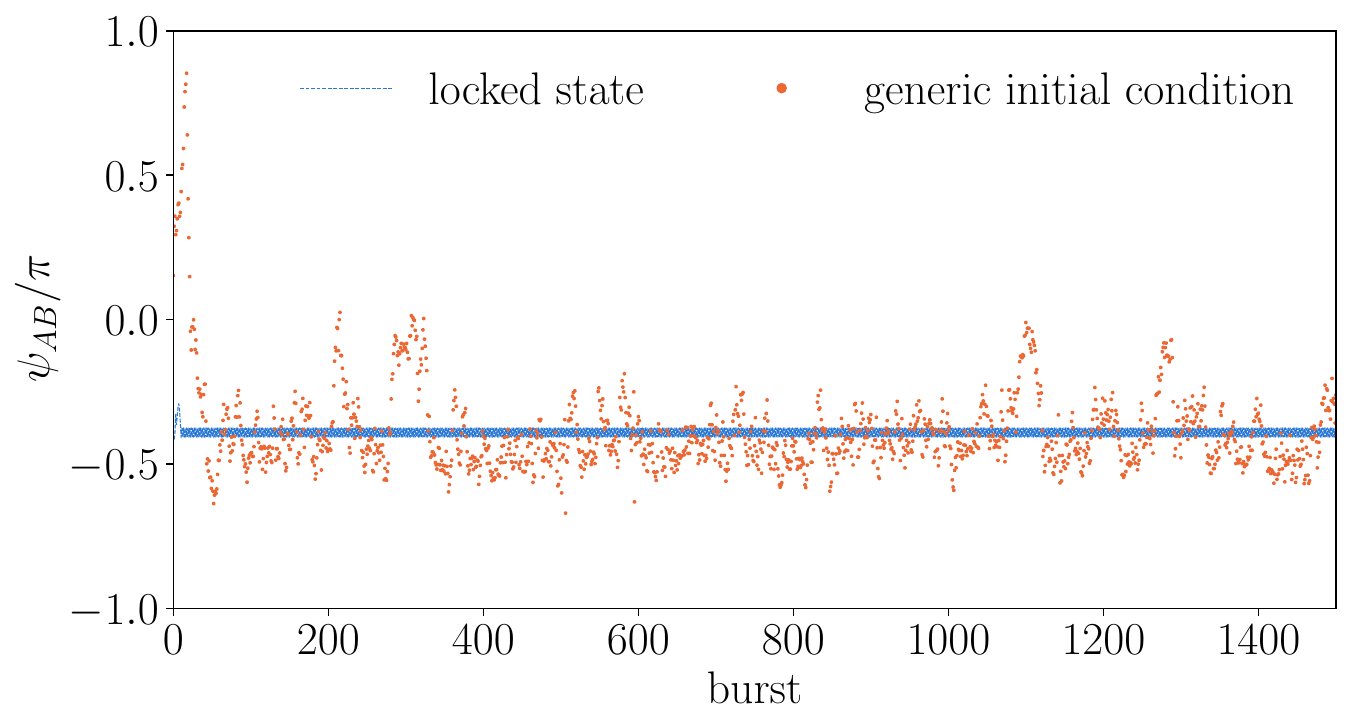}
    \caption{Lag across one $A$-$B$ bond in the kagome lattice of Rulkov neurons vs the burst number. When placed in a locked state, the neurons remain locked, and $\psi_{AB}$ is shown as a narrow blue band. Conversely, when starting from a generic initial condition, the phase lag jitters around the locked lag but does not settle.}
    \label{fig:rulkov_kagome_bond_lag}
\end{figure}

When the lattice is initialized on the candidate locked pattern in Fig.~\ref{fig:kagome_uniform_lock}, it stays locked. However, generic initial conditions do not reach the locked state. Paper~I described a similar phenomenon, where each site can be ascribed a torque, and generic initial conditions reach a torque-balancing state before a locked state. This case is similar: out of 300 random initial states, $\sim 2/3$ resolved into a disordered distribution of synchronous and nonsynchronous triangles, eventually reaching frequency-locking with no uniform pattern across the lattice. However, $\sim 1/3$ approached the uniform locked state, although, as shown in Fig.~\ref{fig:rulkov_kagome_bond_lag}, the phase lag jittered around the locked lag instead of settling. This may be attributed to the small width of the groups of stable phase lags from Fig.~\ref{fig:rulkov phase lags}(b), but may also be explained in more detail by a theory beyond weak coupling, which we leave to future work.

There are other non-uniform states that tile the infinite lattice, where the $(n^-,n^0,n^+)$ triplets differ from site to site. The case shown in Fig.~\ref{fig:kagome_uniform_lock} is the simplest uniform state, where the pattern repeats across each cell. A full characterization of the locked states is also left to future research; our goal is to demonstrate that, despite the failure of the minimal theory to transfer to the Rulkov model, geometrical frustration still manifests through drifting phase lags, and through the failure to settle into the uniform locked pattern shown in Fig.~\ref{fig:kagome_uniform_lock}. Future work might investigate a condition on the kagome lattice to induce a gradient flow towards the ground state, or the introduction of noise to overcome torque-balanced states.

\section{Comparisons across neuronal realizations}
\label{sec:comparisons}

Moving across neuronal models caused drastically different interactions between geometrical frustration and the predictions of the minimal phase oscillator theory. For the smooth, continuous limit cycle of the Fitzhugh--Nagumo model, the first-order theory defined in Sec.~\ref{sec:effective_interaction} required finite-coupling corrections to accurately characterize the pairwise preferred lag. Even after implementing this correction, the dynamics on the triangle, our minimal frustrated geometry, became a mix of the neurons' response to geometrical frustration and the failure of the odd-interaction landscape $E_\triangle$, where the even part of $H$ flipped the sign of the predicted transverse Lyapunov exponent. Even so, Paper~I's treatment transferred, largely intact, to this smooth limit cycle. 

On the reset-based Izhikevich model, the major portion of the limit cycle remains smooth, and the introduction of a saltation matrix eased the problems that might be associated with the discontinuity. In this model, the same interaction between geometrical frustration and dynamical failure remained: finite-coupling and even-$H$ corrections blurred the neurons' response to geometry with the insufficiency of $E_\triangle$ to characterize the phase lags' movement. Still, we were able to construct an effective phase interaction $H$, a pairwise flow $G$, and an effective potential $U$, which generally described the pairwise movement of the neurons.

While a saltation matrix reduced the difficulties associated with the discontinuity in the Izhikevich limit cycle, the Rulkov model provided a discontinuity at every step, and the minimal theory predicted that, in the weak coupling approximation, the infinitesimal phase response curve $\mb{Z}$ vanished. This is not a failure of the minimal theory; it is an accurate prediction. In the weak-coupling limit, pairs of Rulkov neurons do not display preferred phase lags, and it is only by moving beyond weak coupling that preferred phase lags emerge. Since we were working in the strong-coupling regime, the analysis of the Rulkov neuron on the triangle and kagome lattice is limited, but we still observe the emergence of timing preferences that yield a phase-locked triangle state, or that propagate across the kagome lattice; moreover, preferences like chirality on the triangle emerge again. To understand why one chirality is selected on the triangle, one could reconstruct the phase dynamics from trajectories initialized near both orderings~\cite{kralemann2011reconstructing} and test whether a single pairwise interaction $H$ accounts for their different dynamics. An analytical reduction valid at finite coupling could then explain how this effective interaction arises from the Rulkov map and its delayed electrical coupling.

\section{Conclusions and outlook}
\label{sec:conclusions}

Paper I~\cite{paper1} investigated oscillators whose intrinsic frequencies were the same and whose stable lags were always antiphase. Here, we investigated how neuronal dynamics and synaptic interactions generate preferred phase lags in biophysical neuron models, and how those preferences shape collective timing. For FitzHugh--Nagumo neurons, varying the synaptic reversal potential and transmission delay produced stable pair lags away from 0 and $\pi$, with several preferred lags coexisting at some parameter values. In these cases, it becomes important that the pair potential is constructed to first order in the coupling parameter; the preferred lag of the pair drifts slightly from the first-order prediction, and the distance between the true lag and the preferred lag is linear in the coupling strength. Knowing the precise location of the preferred lags is necessary to characterize bond frustration, which relies on a bond lag's distance from its nearest pairwise-preferred state. In practice, the preferred lags of a pair of neurons were found by simulation, and these simulated preferred lags formed the calibrated stable lag set that was used to calculate frustration.

In these neurons, lack of global synchrony does not indicate that collective activity has become disorganized. Instead, each bond has its own timing rule, and satisfying these timing rules locally can lead to global decoherence if the configuration is such that the bond preferences are not compatible across the entire geometry. Pairs of neurons that are synchrony-selecting are analogous to a trivial case; in a network of identical neurons, synchrony is compatible on any geometry and frustration does not arise. Antiphase-selecting pairs of neurons yield a theory similar to the oscillators from Paper~I. The landscape only contains one minimum, unaffected by the finite-coupling correction, so the frustrated geometries behave as expected. The triangle is the minimal motif where frustration can be defined: since the three phase lags must sum to $0$ modulo $2\pi$, there are three phase lags with two degrees of freedom, and all three pairwise preferences cannot always be established simultaneously. For antiphase-selecting pairs, the resulting compromise is a mutual $120^\circ$ configuration for a general initial state.

For more complicated pairwise timing preferences, there emerges an interaction between geometrical frustration and dynamical failure. For example, for Fitzhugh-Nagumo neurons with reversal potential and delay $(E_{\rmn{syn}},\tau)=(-0.5,10.0)$, there emerged a basin of attraction where phase lags did not follow the gradient flow defined by the energy landscape $E$, and never reached a stable state. This effect is due to the pair flow $G$ being defined as the odd part of $H$: since $\dot\theta$ is defined in terms of $H$, it contains a residual from the even part of $H$ that is not described by the odd interaction landscape. Each exhibits its own ``force'' on the phase lags, and these forces compete. We describe which effects are due to geometrical frustration, and which are the failure of the odd theory to fully describe the dynamics. Including the even-$H$ contributions to the transverse Lyapunov exponent corrected the sign of the growth rate in the full interaction, yet the calculated exponent did not agree precisely with the measured exponent. Natural next steps are to determine whether a formulation of the full interaction can determine which initial states keep circulating, and whether higher-order coupling corrections can account for the differences in measured versus calculated transverse growth rates.

The theory predicted no preferred states in the weak coupling regime on the Rulkov model, and this was observed in simulation. Analysis of strongly coupled Rulkov neurons on the triangle and on the kagome lattice therefore relied more strongly on simulation instead of analytical predictions, but assuming the existence of some effective phase interaction $H$ gave a frequency-locking condition that was transferrable to predicting locked states on the kagome lattice. Restricting our attention to uniform locked states with nonsynchronous triangles reduced the analysis significantly, but this may provide motivation for a theory beyond weak coupling to analytically define the effective phase interaction of the Rulkov model. The third paper in this series will build on the phase description of frustrated timing developed here to examine how noise and heterogeneity affect collective relaxation and the emergence of liquid-like and glassy timing dynamics in frustrated oscillator networks~\cite{paper3}.

\begin{acknowledgements}
    The authors acknowledge the use of Claude Code Opus 5.5 (Anthropic) to aid in figure generation and to improve code efficiency. Any altered code or figure was reviewed by the authors to ensure accuracy.
\end{acknowledgements}

\bibliography{refs}

\end{document}